\documentclass[aps,prl,reprint]{revtex4-2}
\usepackage{graphicx}
\usepackage{dcolumn}
\usepackage{bm}
\usepackage{multirow}
\usepackage{pifont}

\usepackage[normalem]{ulem}

\usepackage{amsmath}
\usepackage{amsthm}
\usepackage{amstext}
\usepackage{amssymb}
\usepackage{mathrsfs}
\usepackage{amsfonts}
\usepackage{amsbsy} 
\usepackage{scalerel}
\usepackage{tikz}
\usetikzlibrary{arrows.meta,decorations.markings,calc}

\usepackage{braket}

\usepackage[all,matrix,cmtip]{xy}
\usepackage{xcolor}
\definecolor{red}{rgb}{1,0,0}
\definecolor{blue}{rgb}{0,0,1}
\definecolor{dblue}{rgb}{0,0,0.4}
\definecolor{green}{rgb}{0,1,0}
\definecolor{black}{rgb}{0.11,0.11,0.11}
\definecolor{white}{rgb}{1,1,1}
\definecolor{pastelblue}{RGB}{20,93,160}

\definecolor{brn}{rgb}{.8,.4,.0}
\definecolor{redo}{rgb}{1,.5,.0}
\definecolor{ddgrn}{rgb}{0,0.4,0}
\definecolor{dgrn}{rgb}{0,0.55,0}
\definecolor{dbl}{rgb}{0,0,0.5}

\usepackage[colorlinks,citecolor=pastelblue,linkcolor=pastelblue,urlcolor=pastelblue]{hyperref}
\usepackage{cleveref}

\newcommand{\three}{\mathbf{3}}
\newcommand{\two}{\mathbf{2}}
\newcommand{\one}{\mathbf{1}}

\newcommand{\ZZ}{\mathbb{Z}}
\newcommand{\CC}{\mathbb{C}}

\newcommand{\MM}{\mathbb{M}}

\newcommand{\SO}{{\rm SO}}
\newcommand{\SU}{{\rm SU}}
\newcommand{\su}{{\mathfrak{su}}}

\newcommand{\ii}{\hspace{1pt}\mathrm{i}\hspace{1pt}}
\newcommand{\ee}{\hspace{1pt}\mathrm{e}}

\newcommand{\Rf}[1]{Ref.~\cite{#1}}
\newcommand{\Rfs}[1]{Refs.~\cite{#1}}

\newcommand{\Tr}{{\rm Tr}}

\newcommand{\bpm}{\begin{pmatrix}}
  \newcommand{\epm}{\end{pmatrix}}
\newcommand{\bmm}{\begin{matrix}}
  \newcommand{\emm}{\end{matrix}}
\newcommand{\bvm}{\begin{vmatrix}}
  \newcommand{\evm}{\end{vmatrix}}

\newcommand{\cA}{ {\cal A} }

\newcommand{\cO}{ {\cal O} }

\newcommand{\cX}{ {\cal X} } 
 
\newcommand{\cZ}{ {\cal Z} } 

\usepackage{euscript}

\newcommand\sD           {\mathsf{D}}
\newcommand\sE          {\mathsf{E}}
\newcommand\sF          {\mathsf{F}}
\newcommand\sG         {\mathcal{G}}
\newcommand\sH         {\mathsf{H}}

\newcommand\sJ           {\mathsf{J}}

\newcommand\sT         {\mathsf{T}}

\newcommand\sfp          {\mathsf{p}}

\newcommand{\al}{\alpha} 
\newcommand{\bt}{\beta}

\newcommand{\veps}{\varepsilon}

\newcommand{\La}{\Lambda}

\makeatletter
\newsavebox{\@brx}
\newcommand{\llangle}[1][]{\savebox{\@brx}{\(\m@th{#1\langle}\)}%
  \mathopen{\copy\@brx\kern-0.5\wd\@brx\usebox{\@brx}}}
\newcommand{\rrangle}[1][]{\savebox{\@brx}{\(\m@th{#1\rangle}\)}%
  \mathclose{\copy\@brx\kern-0.5\wd\@brx\usebox{\@brx}}}
\makeatother

\newcommand{\ie}{\begin{equation}\begin{aligned}[]}
    \newcommand{\fe}{\end{aligned}\end{equation}}

\renewcommand{\Vec}{{\rm Vec}}
\newcommand{\Rep}{{\rm Rep}}

\newcommand{\kket}[1]{\ket{#1}\!\rangle}
\newcommand{\bbra}[1]{\langle\!\bra{#1}}

\usepackage[]{todonotes}  % use 'disable' options to hide all TODOs in final version
\setuptodonotes{color=white, textcolor=red, linecolor=red}

\usepackage{tikz}
\usetikzlibrary{decorations.pathmorphing,arrows.meta,cd}
\makeatletter
\newlength{\squig@width}
\newdimen\squig@lw % must be a dimen, not \newlength (a skip): pgfmath reads a skip as 0 -> zero segment length -> infinite loop
\newcommand{\squig@arrow}{% squiggly arrow of width \squig@width, centred on the math axis
  \squig@lw=\fontdimen8\textfont3\relax
  \begin{tikzpicture}[baseline=-\the\dimexpr\fontdimen22\textfont2\relax]
    \draw[line width=\squig@lw, line join=round,
          -{Computer Modern Rightarrow[length=0pt 6.56, width=0pt 13.5]},
          decorate, decoration={zigzag, segment length=9.25\pgflinewidth, amplitude=1.9\pgflinewidth,
                                pre=lineto, pre length=6\pgflinewidth, post=lineto, post length=6\pgflinewidth}]
      (0,0) -- (\squig@width,0);
  \end{tikzpicture}}
\newcommand{\xrightsquigarrow}[2][]{%
  \mathrel{\mathop{%
    \setbox\tw@\vbox{\m@th
      \hbox{$\scriptstyle\mkern5mu{#1}\mkern9mu$}%
      \hbox{$\scriptstyle\mkern5mu{#2}\mkern9mu$}%
      \hbox{$\rightsquigarrow\mkern6mu$}% minimum width
    }%
    \setlength{\squig@width}{\wd\tw@}%
    \hbox{\squig@arrow}}%
  \limits
    \@ifnotempty{#2}{^{#2\mkern3mu}}%
    \@ifnotempty{#1}{_{#1\mkern3mu}}}%
}
\makeatother
\newcommand{\ketbra}[2]{\left|#1\right\rangle\hspace{-4.25pt}\left\langle#2\right|}

\newcommand{\Hqp}{{\sH}_{Q\text{-Potts}}}

\newcommand{\PSU}{{\rm PSU}}
\newcommand{\End}{{\rm End}}
\newcommand{\ev}{\operatorname{ev}}

\newcommand{\PP}{\mathbb P}
\newcommand{\Aut}{{\rm Aut}}
\newcommand{\Qut}{{\rm Qut}}

\begin{document}
\title{Continuous non-invertible symmetries in the Potts model}
\author{Arkya Chatterjee}
\affiliation{C. N. Yang Institute for Theoretical Physics, Stony Brook University, Stony Brook, NY 11794, USA}
\author{Nathanan Tantivasadakarn}
\affiliation{C. N. Yang Institute for Theoretical Physics, Stony Brook University, Stony Brook, NY 11794, USA}
\date{\today}
\begin{abstract}
We show that the 1+1$D$ $Q$-state Potts model for ${Q\ge 4}$ hosts continuous families of non-invertible symmetries. These symmetries commute with the Hamiltonian away from criticality and even in the presence of disorder. The symmetries are constructed from quantum permutation groups: the quantum generalization of classical permutation groups governing the corresponding invertible $S_Q$ symmetries. They resolve degeneracies of excited states that cannot be explained by the invertible symmetries alone, and can be used to show that the model exhibits Hilbert space fragmentation for ${Q\ge 5}$.
\end{abstract}
\maketitle

% ========================== MAIN TEXT ==========================

\textit{Introduction.---}
Symmetry has been a central organizing principle for understanding the phases, excitations, and dynamics of quantum many-body systems. Non-invertible symmetries
extend this principle by including symmetry operators whose fusion does not follow the laws of group multiplication~\cite{Gaiotto2015,McGreevy2023,SCHAFERNAMEKI2024,Shao2024TASI,Chen25}. 
They occur in familiar dualities and provide new ways to organize phase diagrams and constrain quantum states. In 1+1$D$, finite generalized symmetries are described by fusion categories in the continuum~\cite{PetkovaZuber2001Twists,Frohlich2007Defects,Bhardwaj:2017xup,Chang19,Thorngren2019iar,Thorngren:2021yso,Bhardwaj2025Gapped}, and corresponding operators in lattice models have also been constructed~\cite{Feiguin2007,aasen2016duality,Bhardwaj:2017xup,Chang19,Thorngren2019iar,Aasen:2020jwb,Thorngren:2021yso,Vanhove:2021nav,Tantivasadakarn2023Pivot,Inamura:2021wuo,lootens_dualities_2022,GarreRubio2023,Molnar:2022nmh,Tantivasadakarn2023Hierarchy,Lootens:2022avn,Inamura:2023qzl,Chen:2023qst,Seiberg:2023cdc,Sinha:2023hum,Fechisin25,shuheng2024KWlsm,Seifnashri:2024dsd,Chatterjee:2024ych,Bhardwaj2025,Lu:2024ytl,Gorantla2025TensorNetworks,Lyons2025Gauging,Pace:2024oys,Meng:2024nxx,Evans:2025msy,Tantivasadakarn:2025txn,Chung:2025ulc,Vancraeynest-DeCuiper:2025fpn,Lu:2026rhb,Jones:2026dcb,Wen:2026ncw,Chen2026Spontaneous}.

On the other hand, continuous families of non-invertible symmetries are much less
understood. They contain an uncountably infinite number of simple defects and fall
outside the finite framework of fusion categories. Examples include
orbifold defects in conformal field theories (CFTs)~\cite{Becker2017Orbifold,Chang:2020imq,Thorngren:2021yso}, cosine symmetries~\cite{Jacobson:2024muj,Seifnashri:2025fgd},
and their non-Abelian coset generalizations
\cite{Hsin:2024aqb,Hsin:2025ria,Delmastro:2025nlc}.
On the lattice, explicit constructions have largely relied on
gauging a finite subgroup of an invertible symmetry
\cite{EckFendley2024XXZ,Cao:2025qnc,Seifnashri:2025fgd}. A direct construction for
familiar Hamiltonians, including examples beyond finite-subgroup
gauging, would help establish their relation to many-body physics.

In this letter, we show that a continuous non-invertible symmetry is hiding in plain sight in one of the most well-studied quantum spin chains. The $Q$-state Potts model~\cite{Potts_1952} is known to have an $S_Q$ invertible symmetry permuting its $Q$ states into each other.  We show that in fact, using a generalization of these ``classical" permutations, called \emph{quantum permutations} \cite{Wang1998QuantumSymmetry,BanicaBichonCollins2007Survey}, one can construct continuous non-invertible symmetries for the Potts model. These symmetries exist for $Q\ge 4$ and commute with the Hamiltonian for arbitrary couplings, far beyond the usual integrable structure.

The importance of our work is threefold. First, we show that these new symmetries can be used to explain degeneracies in the spectrum which cannot be explained purely by the known invertible symmetry. We provide explicit instances of this in a disordered 4-state Potts model. 
Second, the number of independent conserved quantities from these non-invertible symmetries grows exponentially with the system size for $Q\ge 5$ and, therefore, is responsible for Hilbert space fragmentation (HSF)~\cite{Sala2020Fragmentation,Khemani2020Shattering,MoudgalyaMotrunich2022,Moudgalya2022Review}. Our contribution is therefore a reformulation of these constants of motion as proper topological symmetries of the system. 
Lastly, some of the symmetries we discuss provide instances of ``intrinsically" continuous non-invertible symmetries, in the sense that they cannot be obtained by gauging a finite subgroup of a Lie group.

\begin{figure*}[t]
    \centering
\begin{tikzpicture}[
  x=0.6cm,y=0.6cm,font=\small,
  gate/.style={draw=black,fill=white,line width=0.65pt,outer sep=0pt,
    minimum width=9mm,minimum height=6.5mm,inner sep=1pt},
  physical/.style={black,line width=0.65pt},
  virtualwire/.style={blue!75!black,line width=0.9pt,
    rounded corners=2pt,preaction={draw=white,line width=3.2pt}},
  index/.style={font=\scriptsize},
  heading/.style={font=\small\bfseries}
]
\def\PPedgearrow#1#2#3{%
  \coordinate (PPstart) at #2;
  \coordinate (PPend) at #3;
  \coordinate (PPmid) at ($(PPstart.center)!0.5!(PPend.center)$);
  \pgfmathanglebetweenpoints
    {\pgfpointanchor{PPstart}{center}}{\pgfpointanchor{PPend}{center}}
  \let\PPangle\pgfmathresult
  \begin{scope}[shift={(PPmid.center)},rotate=\PPangle]
    \draw[draw=#1,line width=0.65pt,
      -{Latex[length=1.2mm,width=0.9mm]}] (-0.6mm,0) -- (0.6mm,0);
  \end{scope}
}
\def\PPline#1#2#3#4{%
  \draw[#1] #3 -- #4;
  \PPedgearrow{#2}{#3}{#4}
}
\def\PPphysical#1#2{\PPline{physical}{black}{#1}{#2}}
\def\PPvirtual#1#2{\PPline{virtualwire}{blue!75!black}{#1}{#2}}
\def\PPconnector#1#2#3#4{%
  \draw[virtualwire] #1 -- #2 -- #3 -- #4;
  \PPedgearrow{blue!75!black}{#1}{#2}
  \PPedgearrow{blue!75!black}{#2}{#3}
  \PPedgearrow{blue!75!black}{#3}{#4}
}
\begin{scope}
  \node[heading] at (1.2,7.1) {(a) Magic unitary};
  \node[gate] (p) at (1.2,5.4) {$\PP$};
  \PPphysical{(0.8,4.15)}{([xshift=-2.4mm]p.south)}
  \PPphysical{([xshift=-2.4mm]p.north)}{(0.8,6.4)}
  \PPvirtual{(1.6,4.15)}{([xshift=2.4mm]p.south)}
  \PPvirtual{([xshift=2.4mm]p.north)}{(1.6,6.4)}
  \node[below,index] at (0.8,4.15) {$m$};
  \node[above,index] at (0.8,6.4) {$n$};
  \node[below,index,text=blue!75!black] at (1.6,4.15) {$w$};
  \node[above,index,text=blue!75!black] at (1.6,6.4) {$v$};
  \node[heading] at (1.2,3.30) {(b) MPO tensor};
  \node[gate] (mpo) at (1.2,1.45) {$\PP$};
  \PPphysical{(1.2,0.20)}{(mpo.south)}
  \PPphysical{(mpo.north)}{(1.2,2.60)}
  \PPvirtual{(2.8,1.45)}{(mpo.east)}
  \PPvirtual{(mpo.west)}{(-0.4,1.45)}
  \node[below,index] at (1.2,0.20) {$m$};
  \node[above,index] at (1.2,2.60) {$n$};
  \node[right,index,text=blue!75!black] at (2.8,1.45) {$w$};
  \node[left,index,text=blue!75!black] at (-0.4,1.45) {$v$};
\end{scope}
% (c) Right-to-left: time upward, sites visited in order 3,2,1.
\begin{scope}[xshift=3.1cm]
  \node[heading] at (3.1,7.1) {(c) Right-to-left sweep};
  \node[gate] (r1) at (0.5,5.4) {$\PP$};
  \node[gate] (r2) at (3.1,3.2) {$\PP$};
  \node[gate] (r3) at (5.7,1.0) {$\PP$};
  \foreach \j/\x in {1/0.5,2/3.1,3/5.7}{
    \coordinate (rin\j) at ([xshift=2.4mm]r\j.south);
    \coordinate (rout\j) at ([xshift=2.4mm]r\j.north);
    \PPphysical{({\x-0.4},0)}{([xshift=-2.4mm]r\j.south)}
    \PPphysical{([xshift=-2.4mm]r\j.north)}{({\x-0.4},6.4)}
  }
  \PPvirtual{(6.1,0)}{(rin3)}
  \PPconnector{(rout3)}{(6.1,2.1)}{(3.5,2.1)}{(rin2)}
  \PPconnector{(rout2)}{(3.5,4.3)}{(0.9,4.3)}{(rin1)}
  \PPvirtual{(rout1)}{(0.9,6.4)}
\end{scope}
% (d) Left-to-right: the same MPO, visited in order 1,2,3.
\begin{scope}[xshift=8.2cm]
  \node[heading] at (3.1,7.1) {(d) Left-to-right sweep};
  \node[gate] (l1) at (0.5,1.0) {$\PP^{{\mathsf T}_V}$};
  \node[gate] (l2) at (3.1,3.2) {$\PP^{{\mathsf T}_V}$};
  \node[gate] (l3) at (5.7,5.4) {$\PP^{{\mathsf T}_V}$};
  \foreach \j/\x in {1/0.5,2/3.1,3/5.7}{
    \coordinate (lin\j) at ([xshift=2.4mm]l\j.south);
    \coordinate (lout\j) at ([xshift=2.4mm]l\j.north);
    \PPphysical{({\x-0.4},0)}{([xshift=-2.4mm]l\j.south)}
    \PPphysical{([xshift=-2.4mm]l\j.north)}{({\x-0.4},6.4)}
  }
  \PPvirtual{(0.9,0)}{(lin1)}
  \PPconnector{(lout1)}{(0.9,2.1)}{(3.5,2.1)}{(lin2)}
  \PPconnector{(lout2)}{(3.5,4.3)}{(6.1,4.3)}{(lin3)}
  \PPvirtual{(lout3)}{(6.1,6.4)}
\end{scope}
\end{tikzpicture}
    \caption{ (a) The magic unitary as an operator on $\CC[\ZZ_Q] \otimes V$. (b) The rank-4 tensor used to construct the symmetry MPO $O_\PP$. (c) The magic unitary can be used to construct a sequential circuit for $O_\PP$ in the bulk sweeping right to left. (d) The sequential circuit going left to right instead uses the corresponding partial transpose in $V$.}
    \label{fig:seq}
\end{figure*}
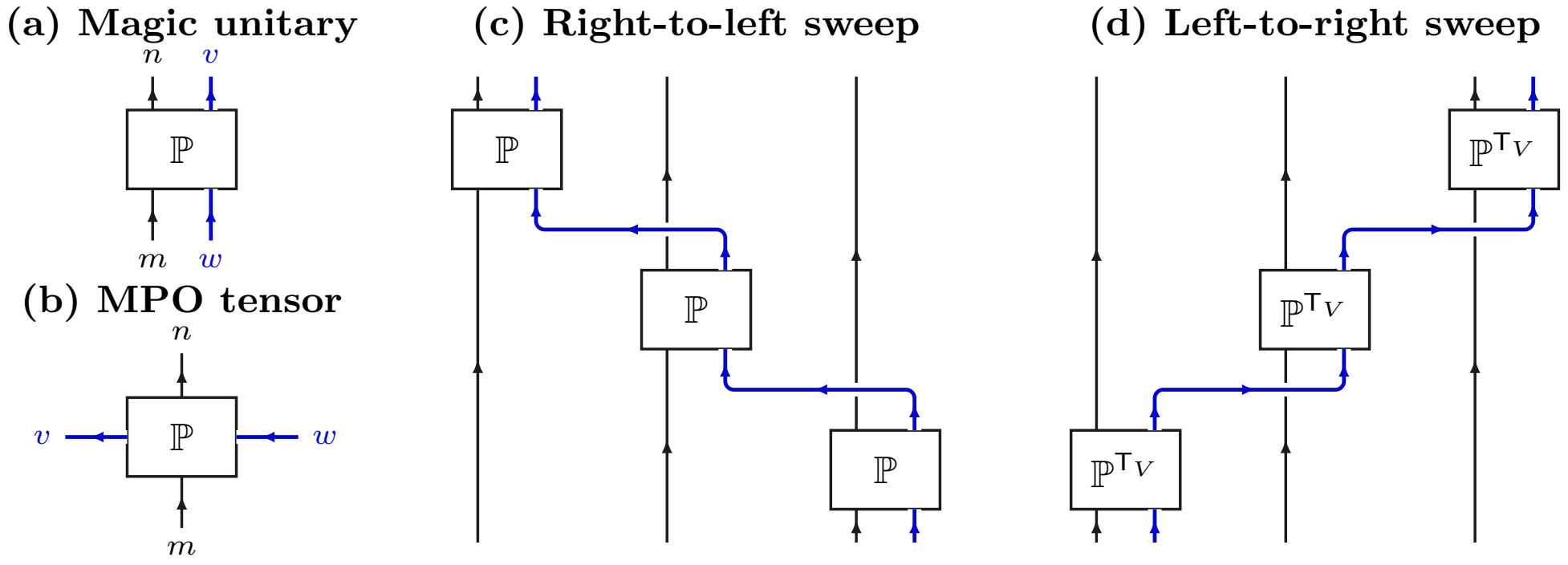

\textit{Quantum permutations.---}
Quantum permutation groups $S_Q^+$ are generalizations of classical permutation groups~\cite{Wang1998QuantumSymmetry}. They have been studied extensively in combinatorics, operator algebras and noncommutative geometry~\cite{Banica1999Generic,BanicaBichonCollins2007Survey}. In quantum information, quantum permutations and quantum graph isomorphisms provide an algebraic framework for entanglement-assisted strategies in nonlocal games and for zero-error communication~\cite{atserias2019quantum,MustoReutterVerdon2018,Lupini20}. In this letter, we provide yet a new application to statistical mechanics and quantum many-body systems.

Consider the adjacency matrix $A(K_Q)$ of the fully connected graph on $Q$ vertices, $K_Q$. A permutation matrix $u^g$ for ${g \in S_Q}$ is a ${Q\times Q}$ matrix whose matrix elements are ${u^g_{nm}=\delta_{n,g(m)}}$ where $g(m)$ is the action of $g$ on the basis ${m = 0, 1, \ldots,  Q-1}$. It is a symmetry of $K_Q$ because ${[u^g,A(K_Q)] = 0}$.
The above ``classical" permutation symmetry can be generalized to a ``quantum" permutation symmetry $S_Q^+$~\cite{Wang1998QuantumSymmetry} as follows.
 The defining properties of the entries of $u^g_{nm}$ is that they are binary numbers containing exactly one nonzero entry in each row and column.
One generalizes $u^g_{nm}$ to $Q^2$ projection operators  $\PP_{nm}$, each acting on a virtual space $V$ with ${\dim V\ge 1}$. They satisfy the condition that for each row or column of the block matrix $\PP = (\PP_{nm})$, the projectors are an orthogonal resolution of the identity $\one_V$:
\ie \label{eq:quantum-permutation-relations_main}
(\PP_{nm})^\dagger&=\PP_{nm},
&
\PP_{nm}\PP_{n m'}&=\delta_{m m'}\PP_{nm},
\\
\PP_{nm}\PP_{n' m}&=\delta_{n n'}\PP_{nm},
&
\sum_{m'}\PP_{n m'}&=\sum_{n'}\PP_{n' m}=\one_V \,.
\fe
One can show that  $\PP$ is a unitary matrix (called a \emph{magic unitary}); see Fig.~\ref{fig:seq}(a). It is a symmetry of the graph in the sense that it satisfies
    $[\PP,A(K_Q) \otimes \one_V] = 0 $
and it is ``quantum" in the sense that the projectors $\PP_{nm}$ might not commute with one another~\footnote{This should not be confused with various other uses of the term ``quantum symmetry'' in physics.}.

\textit{Symmetries of the Potts model.---}
Consider periodic spin chain of $L$ sites with basis $\ket n$, ${n=0,\ldots,Q-1}$ for each site. The $Q$-state Potts Hamiltonian is
\begin{align}
 \sH_{Q\text{-Potts}}&=-\sum_{j=1}^L
 \left(h_j\sfp_j+J_j\sE_{j,j+1}\right),  \label{eq:potts-short}
 \end{align}
 where
 \begin{align*}
  \sfp=\ketbra{+}{+} = \frac{1}{Q}\sJ_Q, \ \, & {\ket+=\frac{1}{\sqrt{Q}}\sum_n\ket n}, \ \, \sE=\sum_n\ketbra{nn}{nn}\notag,    
 \end{align*}
and $\sJ_Q$ is the $Q\times Q$ all-ones matrix. It has an invertible $S_Q$ symmetry given by ${U^g=(u^g)^{\otimes L}}$, for ${g\in S_Q}$. We now construct a non-invertible symmetry based on $S_Q^+$. Observe that ${\sJ_Q = A(K_Q) + \one_Q}$. Therefore, ${[\PP, \sfp \otimes \one_V]=0}$. For the interaction $\sE$, the relevant object is the product of two projectors $\PP_{nm}$ within the virtual space:
\begin{equation}
\scalebox{0.95}{$\displaystyle
 \delta_{n_1n_2}\PP_{n_1m_1}\PP_{n_2m_2}=\delta_{n_1n_2} \PP_{n_1m_1} \delta_{m_1m_2} = \PP_{n_1m_1} \PP_{n_2m_2} \delta_{m_1m_2}, 
 $}
 \notag
% \label{eq:Delta-short}
\end{equation}
where we used row and column orthogonality of the projectors, respectively. Thus
$[\PP_j\PP_{j+1},\sE_{j,j+1}\otimes\one_V]=0$. In order to commute with every $\sE_{j,j+1}$, the virtual Hilbert space must be contracted across all sites. Expressing $\PP$ as a rank-4 tensor~(Fig.~\ref{fig:seq}(b)), 
${\PP = \sum_{n,m =0}^{Q-1} \ketbra{n}{m}  \otimes \PP_{nm}}$,
we can use it to construct the following matrix-product operator (MPO)
\begin{equation}
\label{eq:MPO}
   O_\PP = \Tr_V\left(\PP_1 \PP_2 \cdots \PP_L\right) 
\end{equation}
which commutes with  $\sH_{Q\text{-Potts}}$.
For ${\dim V=1}$, Eq.~\eqref{eq:MPO} reduces to the invertible symmetry operators $U^g$. Higher-dimensional virtual spaces $V$ can give rise to non-invertible symmetries for ${Q\ge 4}$. For ${Q=4}$, a family of $\dim(V)=4$ magic unitaries is enough to produce all such symmetries~\cite{Banica08}.  Let ${\PP^{(U)}_{nm} = \ketbra{\psi^{(U)}_{nm}}{\psi^{(U)}_{nm}}}$ where
\begin{align}
\label{eq:Pauli}
    \ket{\psi^{(U)}_{nm}} = (\sigma^{(n)} U \sigma^{(m)} \otimes \one )  \frac{\ket{00}+ \ket{11}}{\sqrt{2}}
\end{align}
for any $U \in SU(2)$ and $\sigma^{(n)} \in \{\one,X,Y,Z\}$. Since $\PP_{nm}$ is invariant under $U \rightarrow -U$, it defines a $\SU(2)/\ZZ_2 = \SO(3)$ family of symmetries. In fact, this can be shown to be an $ \SO(3)$ coset non-invertible symmetry~\cite{longpaper}. The fusion rules are
\begin{align}
    O_{\PP^U} \times O_{\PP^{U'}} = \sum_{n=0}^3   O_{\PP^{U\sigma^{(n)}U'}}
\end{align}
The invertible symmetry is included as a special case when $U$ is Clifford, which is indeed the double cover of $S_4$.

Let us show that $O_\PP$ can also be implemented by a sequential circuit with an extra ancilla defined on the virtual space $V$ followed by projection, as constructed in Ref.~\cite{Tantivasadakarn:2025txn}. This establishes that the non-invertible symmetry is in fact topological~\cite{ShortSupplement}. The sequential circuit for $O_\PP$ can be constructed exactly from the corresponding magic unitary as shown from a right-to-left sweep in Fig.~\ref{fig:seq}. To obtain the sequential circuit from a left to right sweep, we instead use the partial transpose over the virtual space $V$. Note that $\PP^{{\mathsf T}_V}$ is also a magic unitary.

The above non-invertible symmetry is known to exist in the continuum 4-state Potts CFT~\cite{Thorngren:2021yso}. Relatedly, Ref.~\cite{Read:2007ti} studied
the commutant algebra of the Potts model with open boundary conditions, but not as a non-invertible symmetry. Here, our contribution is to show an explicit form of the non-invertible symmetry on the lattice, and its topological property.

\textit{Degeneracy.---}
We emphasize that the MPO symmetries $O_\PP$ commute with any local Hamiltonian made of arbitrary combinations of the projectors $\sfp$ and $\sE$. In particular, this implies that the symmetry is present even for a disordered Hamiltonian with random couplings $h_j$ and $J_j$ where all lattice symmetries and time-reversal are explicitly broken. Here, we show that these non-invertible symmetries can be used to explain the degeneracies of excited states that cannot be explained by the irreps of $S_4$ alone.

\begin{figure}[t]
  \begin{center}
    \includegraphics[width=0.45\textwidth]{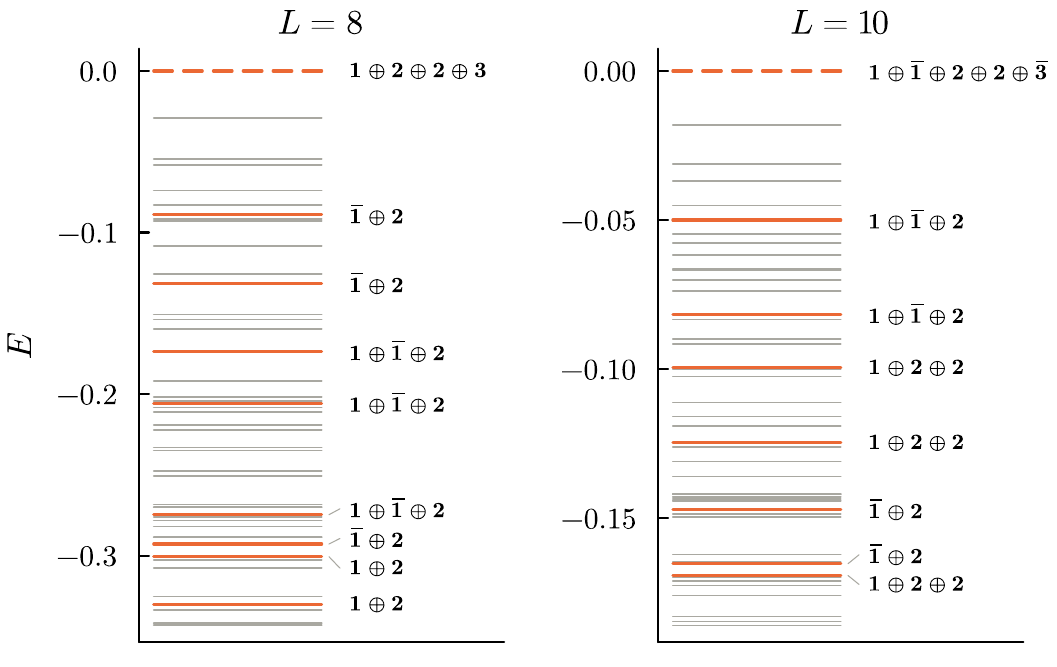}
    \caption{The 50 energy levels of $\sH_{4\text{-Potts}}$ nearest the top of the spectrum, for ${L = 8, 10}$, with $J_j$ and $h_j$ drawn independently and uniformly from $(0,1)$ (one realization per $L$). Red lines are degenerate levels containing several $S_4$ multiplets, each labeled by its decomposition into $S_4$ irreps. The dashed top level, at ${E = 0}$, is the common kernel of all local terms of $\sH_{4\text{-Potts}}$ and is degenerate for any positive couplings.}
    \label{fig:S4-multiplets}
  \end{center}
\end{figure}

We numerically compute the spectrum of $\sH_{4\text{-Potts}}$ for ${L=8,10}$ and find several examples of degenerate multiplets which mix different irreps of $S_4$.
The energy levels near the top of the spectrum are shown in \cref{fig:S4-multiplets} with the degenerate multiplets mixing different $S_4$ irreps bolded and colored in red. There are five irreps of $S_4$ labeled by their dimensions as $\one$, $\overline\one$, $\two$, $\three$ and $\overline\three$.
The top level in the spectrum has fixed energy ${E=0}$ and is degenerate because each term of $\sH_{4\text{-Potts}}$ annihilates it. 
All the other degeneracies are explained by the quantum permutation symmetries. Apart from the level at ${E=0}$, the degenerate levels in \cref{fig:S4-multiplets} that contain several $S_4$ multiplets are of four types: (1) $\one \oplus \two$, (2) $\one \oplus \overline\one \oplus \two$, (3) $\overline\one \oplus \two$, and (4) $\one \oplus \two \oplus \two$. In general, other types of degeneracy also appear for larger system sizes and other energy windows. These examples simply illustrate the idea.

For ${Q=4}$, the choice ${U_\Lambda = \ee^{\ii\frac{\pi}{4}\frac{X-Z}{\sqrt2}}}$ in Eq.~\eqref{eq:Pauli} gives a non-invertible symmetry ${\Lambda = O_{\PP^{(U_\Lambda)}}}$ with fusion rules
\begin{equation*}
  U^g\Lambda = \Lambda U^g = \Lambda \ \ (g\in D_8) \,, \quad
  \Lambda^2 = \sum_{g\in D_8} U^g + 2\Lambda \,,
\end{equation*}
where ${D_8 = \langle (0,1,2,3),(1,3) \rangle \subset S_4}$. 
On a level of type (1) in the basis of the $\one$ state and the $\two$ doublet (with its $D_8$-invariant state first), we find that $\Lambda$ acts as
\begin{equation*}
  \frac{1}{6}
  \begin{pmatrix}
    -11 & \sqrt{35} & 0 \\
    \sqrt{35} & 23 & 0 \\
    0 & 0 & 0
  \end{pmatrix} ,
\end{equation*}
mixing $\one$ with $\two$, thus explaining the degeneracy.
The degenerate levels of types (2)--(4), which also contain the sign irrep $\overline\one$ or a second $\two$, require one more symmetry, labeled by ${U_2 = \ee^{\ii\frac{\pi}{3}\frac{X-2Y+Z}{\sqrt6}}}$.
We verified numerically that $S_4$, $\Lambda$ and $O_{\PP^{(U_2)}}$ act irreducibly on all of the degenerate levels in \cref{fig:S4-multiplets} (except for the $E=0$ level)~\cite{ShortSupplement}. 

Relatedly, \Rf{Jacobsen:2022nxs} studied degeneracies of periodic Potts chains beyond those explained by $S_Q$ symmetry, organizing the spectrum using the commutant of the Potts-Temperley-Lieb algebra formed by the local terms in $\Hqp$. They argued that the commutant cannot be identified as a symmetry algebra since its irreducible representations do not close under the tensor product of $S_Q$ representations.
Our analysis emphasizes that this is a feature and not a bug; non-invertible symmetries, such as $O_\PP$, do not act on tensor products of local Hilbert spaces via a tensor product action.

\textit{$Q\ge 5$: unbounded bond dimensions.---}
The symmetries for $Q \ge 5$ are also continuous and non-invertible, since they contain $S_4^+$ acting on the first four states. In fact, together with the $S_Q$ invertible subgroup, $S_4^+$ and $S_Q$ topologically generate the entire $S_Q^+$~\cite{BrannanChirvasituFreslon2020TopologicalGeneration}. A new feature beyond $S_4^+$, which we demonstrate, is that there are simple symmetries which have unbounded bond dimension. This implies that the full non-invertible symmetry cannot come from a finite subgroup gauging of a Lie group. We show this explicitly for ${Q=5}$ as a demonstration. We note that although the corresponding transition of \eqref{eq:potts-short} for uniform couplings is first order, it is still relevant to a closely related non-Hermitian Hamiltonian which hosts a complex CFT~\cite{Gorbenko18_1,Gorbenko18_2,MaHe19,Tang:2024blm}. 

Consider unitaries $\alpha,\beta$ in $V$ which satisfy ${\alpha^2 = \beta^3=\one_V}$ and need not commute. Their Fourier transforms $p_j=\frac{1}{2}\sum_k (-1)^{jk}\alpha^k$ and ${p'_j = \frac{1}{3}\sum_k e^{\frac{2\pi i}{3}jk}\beta^k}$ are projectors, which can be used to construct the following class of magic unitaries:
\begin{align*}
\PP^{(2\oplus3)} = \begin{pmatrix}
p_0&p_1\\
p_1&p_0
\end{pmatrix} \oplus
\begin{pmatrix}
p'_0&p'_1&p'_2\\
p'_2&p'_0&p'_1\\
p'_1&p'_2&p'_0
\end{pmatrix}
\end{align*}
Let ${\mathsf F=\mathsf F_2\oplus \mathsf F_3}$, with
$(\mathsf F_q)_{nm}=\tfrac{1}{\sqrt     q} e^{\frac{2\pi i}{q} nm}$ for ${n,m\in\ZZ_q}$.
Conjugating by $\mathsf F$ diagonalizes the physical indices back to
\begin{align*}
\mathsf F \PP^{(2\oplus3)} \mathsf F^\dagger = \text{diag}(\one_V,\alpha,\one_V,\beta,\beta^2)
\end{align*}
Since $\alpha,\beta$ are representations of the generators $a,b$ of the free product ${\ZZ_2 * \ZZ_3  = \langle a,b | a^2=b^3=1 \rangle}$, the possible simple MPOs $O_{\PP^{(2\oplus3)}}$ (up to the basis transformation $\mathsf F$) exactly correspond to the simple objects of its representation category $\Rep(\ZZ_2 * \ZZ_3)$. Notably, $ \ZZ_2 * \ZZ_3$ is known to have irreps of arbitrarily large dimensions.

\textit{Hilbert space fragmentation.---}
It is also insightful to write down the resulting projectors of the Potts Hamiltonian after applying the Fourier-transform to each block. We suggestively rename the basis states $\ket n$ for $n=0,\ldots, 4$ as $\ket{e_a}$, $\ket{a}$, $\ket{e_b}$, $\ket{b}$, $\ket{b^2}$, respectively. Then
\begin{align}
    \mathsf F\ket{+} &= \frac{\sqrt{2}\ket{e_a} + \sqrt{3}\ket{e_b}}{\sqrt{5}}, \notag\\
    \mathsf F^{\otimes 2}\sE(\mathsf F^\dagger)^{\otimes 2}
&=\tfrac12 P_2\otimes P_2+\tfrac13 P_3\otimes P_3 \notag
  +(T_2+T_3+{\rm h.c.}), 
   %\label{eq:block-fourier-bond}
  \end{align}
  where $P_r$ is the projector onto the block of size $r$ and
  \begin{align}
T_2&=\tfrac12\bigl(\ketbra{aa}{e_ae_a}+\ketbra{ae_a}{e_aa}\bigr),\notag\\
T_3&=\tfrac13\Bigl[
   \bigl(\ket{bb^2}+\ket{b^2b}\bigr)\bra{e_be_b}
   +\ketbra{bb^2}{b^2b} \notag\\
&\qquad+\sum_{s=1}^2\Bigl(
   \bigl(\ket{e_bb^s}+\ket{b^se_b}\bigr)
      \bra{b^{3-s}b^{3-s}} +\ketbra{b^se_b}{e_bb^s}\Bigr)\Bigr] \nonumber
\end{align}
This is a group word model~\cite{GlassyWords2024,Khudorozhkov2025GroupValuedLoops} with presentation $\ZZ_2 * \ZZ_3 = \langle e_a,a,e_b,b| a^2 =e_a,b^3=e_b, e_a=e_b= 1 \rangle$. The two vacant states $e_a$ and $e_b$ are interconverted by the transverse field, and all allowed processes preserve the ordered products of $a$ and $b$. In this basis, HSF is transparent. For example, when  $L = 2\ell$, the Hamiltonian generates exponentially many one-dimensional Krylov sectors labeled by group words of the form ${g= ab^{\epsilon_1}\cdots ab^{\epsilon_\ell}}$ for
${\epsilon_j\in\{1,2\}}$, all degenerate at zero energy. 

The exponential number of conserved quantities used to explain HSF are usually denoted as projectors into Krylov sectors, ${P_g = \ketbra{g}{g}}$ in the literature~\cite{MoudgalyaMotrunich2022}\footnote{More generally, they are projectors into conjugacy classes when they are larger than one dimension}. However, they should not be considered symmetries because despite commuting with the Hamiltonian, there are no corresponding topological defects. Nevertheless, their character-weighted sums $\sum_{g}\chi_R(g)P_{g}$ are precisely our MPOs~\eqref{eq:MPO}. 
Moreover, for $\ZZ_2 * \ZZ_3$, the number of characters that distinguish different conjugacy classes also scale exponentially with the system size~\cite{ShortSupplement}. Thus, these non-invertible symmetries alone provide a symmetry-based explanation for HSF, without the need of additional local conserved quantities studied previously~\cite{Budde26}.

\textit{Subgroups, subgraphs, and reduced symmetries.---} 
Our study is not limited to just the Potts model. Certain interactions that explicitly break the $S_Q$ symmetry down to a subgroup can still leave interesting unbroken non-invertible symmetries. For example, consider adding the following term to the Hamiltonian~\eqref{eq:potts-short} (a more general family is discussed in the End Matter)
\begin{align}
 \sH^\sG &=  -\frac1Q\sum_j h^A_j A_j - \sum_j J^A_j \sE^A_{j,j+1} 
 % \label{eq:graphHam} 
 \nonumber\\
 \sE^A&=\sum_{n,n'}(1-A_{nn'})\ketbra{n,n'}{n,n'} \nonumber
\end{align}
where $A$ is the adjacency matrix of a graph $\sG$ on $Q$ vertices. Note that $\sH^{K_Q}=  \sH_{Q\text{-Potts}}$ up to a constant. This deformation explicitly breaks the invertible symmetry from $S_Q$ to the graph automorphism group $\Aut(\sG)$. Similarly, $S_Q^+$ is also restricted to magic unitaries that satisfy ${[\PP,A \otimes \one_V]=0}$. Such ``quantum" automorphisms are denoted $\Qut(\sG)$~\cite{Lupini20}; examples are given in Table~\ref{tab:graphs} (see also \Rf{BanicaBichonCollins2007Survey}).

\begin{table}[t]
\begingroup
\footnotesize
\setlength{\tabcolsep}{3pt}
\newcommand{\rowrule}{\noalign{\hrule height 0.2pt\vskip 2pt}}
\begin{ruledtabular}
\begin{tabular}{lllccc}
$Q$&$\sG$
 & Hamiltonian
 & Aut($\sG$)
 & Qut($\sG$)
 & HSF?
\\[2pt] \colrule \noalign{\vskip 2pt}
$2$&$K_2$ & Ising & $\ZZ_2$ & $\ZZ_2$ & \ding{55} \\[2pt] \rowrule
$3$&$K_3$ & 3-state Potts & $S_3$ & $S_3$ & \ding{55} \\[2pt] \rowrule
$4$&$K_4$ & 4-state Potts & $S_4$ & $S_4^+$ & \ding{55} \\[3pt] \rowrule
$Q$&$K_{Q\ge 5}$ & $Q$-state Potts & $S_Q$ & $S_Q^+$ & $\checkmark$ \\[3pt] \rowrule
$4$&$Q_2$ & Ashkin--Teller & $H_2 =D_8$ & $H_2^+$ & \ding{55} \\[3pt] \rowrule
$Q$&$C_{Q\ge 5}$ & $Q$-state clock & $D_{2Q}$ & $D_{2Q}$  & \ding{55} \\[3pt] \rowrule
$2^N$&$Q_{N\ge 3}$
 & \begin{tabular}[t]{@{}l@{}}$N$ coupled\\Ising chains\end{tabular}
 & $H_N$ & ${\rm O}_{-1}(N)$ & \ding{55} \\[3pt] \rowrule
$2N$&\begin{tabular}[t]{@{}l@{}}$NK_2$\\ ($N \ge 3$)\end{tabular}  & \begin{tabular}[t]{@{}l@{}}$N$-component\\ cubic model\end{tabular} & $H_N$ & $H_N^+$ & $\checkmark$
\end{tabular}
\end{ruledtabular}
\endgroup
\caption{Graphs $\sG$, the corresponding Hamiltonians
\eqref{eq:graph-distance}, and their classical and ``quantum'' automorphism groups, $\Aut(\sG)$ and $\Qut(\sG)$, which lead to invertible and noninvertible symmetries of the Hamiltonian, respectively.}
\label{tab:graphs}
\end{table}

As a simple example, let us discuss how the Ashkin--Teller Hamiltonian can be obtained from the square graph, $C_4$, on ${Q=4}$ vertices. We label its vertices by the eigenvalues of two Pauli matrices $(\sigma^z,\tau^z)$, with adjacent vertices differing in exactly one spin. The adjacency matrix is then ${A=\sigma^x+\tau^x}$. The classical automorphism is the hyperoctahedral group ${\Aut(C_4) \cong H_2 }$~\footnote{The hyperoctahedral group ${H_N = \ZZ_2^{N}\rtimes S_N}$ coincides with the dihedral group $D_8$ with 8 elements for ${N=2}$.} 
and its corresponding quantum automorphism is denoted ${\Qut(C_4) \cong H_2^+}$~\cite{BanicaBichonCollins2007Survey,BanicaBichonCollins2007Hyperoctahedral}. For the interaction term, two vertices are nonadjacent precisely when they have the same value of $\sigma^z\tau^z$. Therefore, ${\sE^A_{j,j+1}=\tfrac12(\one+\sigma_j^z\tau_j^z\sigma_{j+1}^z\tau_{j+1}^z)}$.
Adding $\sH^{\sG}$ to the 4-state Potts Hamiltonian \eqref{eq:potts-short} gives the Ashkin--Teller Hamiltonian~\cite{kohmoto1981hamiltonian}, up to a constant~\footnote{A reparameterization of the same family of Ashkin--Teller Hamiltonians can be obtained from the complementary graph, $2K_2$, which is the graph on $4$ vertices with two disjoint edges. Its adjacency matrix is ${A(K_4)-A=\sigma^x\tau^x}$. The two graphs have the same classical and quantum automorphism groups by construction.}:
\begin{align}
\begin{aligned}
  \sH_{\mathrm{AT}} & = -\frac{1}{4}\sum_j\Big[
 \big(h_j+h^A_j\big)(\sigma_j^x+\tau_j^x)
 +h_j\sigma_j^x\tau_j^x 
 \\
 & \hspace{-15pt} +J_j
   (\sigma_j^z\sigma_{j+1}^z+\tau_j^z\tau_{j+1}^z) +\big(J_j+ 2J^A_j\big)
   \sigma_j^z\tau_j^z\sigma_{j+1}^z\tau_{j+1}^z\Big].  
    \label{eq:AT-short}
\end{aligned}
\end{align}
The $H_2^+$ MPOs commute with each of the four terms separately. These MPOs organize into an ${\rm O}(2)$ coset symmetry (see \Rfs{Eck:2023fqo,Cao:2025qnc} for related discussions).
At ${h^A_j=J^A_j=0}$, this is enhanced to the $\SO(3)$ coset symmetry, related to the quantum permutation group ${S_4^+}$, as discussed before.
% At ${h_j=0}$ and ${J^A_j=- J_j/2}$, the two Ising chains decouple.

We close by noting two generalizations of the Ashkin-Teller model, both with invertible hyperoctahedral symmetry ${H_N = \ZZ_2^N \rtimes S_N}$, but with different non-invertible symmetries. 
The first is a model with $N$ coupled Ising chains with $S_N$-symmetric nearest-neighbor and inter-flavor interactions.   
The corresponding graph is the hypercube graph $Q_N$ with quantum automorphism group O$_{-1}(N)$~\cite{BanicaBichonCollins2007Hyperoctahedral}. The second is the $N$-component cubic model~\cite{Igloi1986Cubic}, with quantum automorphism group $H_N^+$. Only the latter exhibits HSF for $N\ge 3$~\cite{ShortSupplement}.

\textit{Outlook.---}
Quantum permutation and automorphism groups provide a unifying framework for describing continuous non-invertible symmetries in the Potts and related models. Moreover, we have shown that these symmetries can in many cases resolve exponentially many conserved sectors, such as those in the ${Q\geq5}$-state Potts model. This raises the question of which other forms of HSF admit a similar symmetry-based explanation. At the complex critical point of the 5-state Potts model, the symmetry action on the low-lying conformal towers could reveal how much of the symmetry survives in the infrared limit. A related challenge is to construct a gapless Hermitian Hamiltonian in which these symmetries act faithfully on the low-energy states. Classifying the simple symmetry MPOs for $Q \ge 5$ remains challenging. Already at ${Q=5}$, it includes every finite-dimensional irreducible unitary representation of $\mathbb Z_2*\mathbb Z_3$, whose classification is of wild type~\cite{OstrovskyiSamoilenko1999}. Lastly, it would be interesting to see if similar non-invertible symmetries hold for the Potts and related models in higher dimensions.

\textit{Acknowledgments.---} We thank Shankar Balasubramanian, Paul Fendley, Ho Tat Lam, Sergej Moroz, Hubert Saleur, Sahand Seifnashri and Shu-Heng Shao for helpful conversations. We also acknowledge the hospitality of the Galileo Galilei Institute for Theoretical Physics (GGI) where part of this work was completed, during the GGI Workshop ``Defects and Extended Excitations in Quantum Field Theory, Quantum Matter and Statistical Models''.

\textit{Use of AI.---} We acknowledge the use of Claude (Fable 5.2, Opus 5.5) and ChatGPT (Astra 6.2, Sol 6.2) for improvement of arguments and writing assistance, as well as help with writing code and drawing figures. The authors verified all AI-generated output, and take full responsibility for all results in the manuscript.

\bibliographystyle{apsrev4-2}
\let\savedaddtocontents\addtocontents
\renewcommand{\addtocontents}[2]{}
\bibliography{refs}

\begin{thebibliography}{111}%
\makeatletter
\providecommand \@ifxundefined [1]{%
 \@ifx{#1\undefined}
}%
\providecommand \@ifnum [1]{%
 \ifnum #1\expandafter \@firstoftwo
 \else \expandafter \@secondoftwo
 \fi
}%
\providecommand \@ifx [1]{%
 \ifx #1\expandafter \@firstoftwo
 \else \expandafter \@secondoftwo
 \fi
}%
\providecommand \natexlab [1]{#1}%
\providecommand \enquote  [1]{``#1''}%
\providecommand \bibnamefont  [1]{#1}%
\providecommand \bibfnamefont [1]{#1}%
\providecommand \citenamefont [1]{#1}%
\providecommand \href@noop [0]{\@secondoftwo}%
\providecommand \href [0]{\begingroup \@sanitize@url \@href}%
\providecommand \@href[1]{\@@startlink{#1}\@@href}%
\providecommand \@@href[1]{\endgroup#1\@@endlink}%
\providecommand \@sanitize@url [0]{\catcode `\\12\catcode `\$12\catcode
  `\&12\catcode `\#12\catcode `\^12\catcode `\_12\catcode `\%12\relax}%
\providecommand \@@startlink[1]{}%
\providecommand \@@endlink[0]{}%
\providecommand \url  [0]{\begingroup\@sanitize@url \@url }%
\providecommand \@url [1]{\endgroup\@href {#1}{\urlprefix }}%
\providecommand \urlprefix  [0]{URL }%
\providecommand \Eprint [0]{\href }%
\providecommand \doibase [0]{https://doi.org/}%
\providecommand \selectlanguage [0]{\@gobble}%
\providecommand \bibinfo  [0]{\@secondoftwo}%
\providecommand \bibfield  [0]{\@secondoftwo}%
\providecommand \translation [1]{[#1]}%
\providecommand \BibitemOpen [0]{}%
\providecommand \bibitemStop [0]{}%
\providecommand \bibitemNoStop [0]{.\EOS\space}%
\providecommand \EOS [0]{\spacefactor3000\relax}%
\providecommand \BibitemShut  [1]{\csname bibitem#1\endcsname}%
\let\auto@bib@innerbib\@empty
%</preamble>
\bibitem [{\citenamefont {Gaiotto}\ \emph {et~al.}(2015)\citenamefont
  {Gaiotto}, \citenamefont {Kapustin}, \citenamefont {Seiberg},\ and\
  \citenamefont {Willett}}]{Gaiotto2015}%
  \BibitemOpen
  \bibfield  {author} {\bibinfo {author} {\bibfnamefont {D.}~\bibnamefont
  {Gaiotto}}, \bibinfo {author} {\bibfnamefont {A.}~\bibnamefont {Kapustin}},
  \bibinfo {author} {\bibfnamefont {N.}~\bibnamefont {Seiberg}},\ and\ \bibinfo
  {author} {\bibfnamefont {B.}~\bibnamefont {Willett}},\ }\href
  {https://doi.org/10.1007/JHEP02(2015)172} {\bibfield  {journal} {\bibinfo
  {journal} {Journal of High Energy Physics}\ }\textbf {\bibinfo {volume}
  {2015}},\ \bibinfo {pages} {172} (\bibinfo {year} {2015})}\BibitemShut
  {NoStop}%
\bibitem [{\citenamefont {McGreevy}(2023)}]{McGreevy2023}%
  \BibitemOpen
  \bibfield  {author} {\bibinfo {author} {\bibfnamefont {J.}~\bibnamefont
  {McGreevy}},\ }\href
  {https://doi.org/10.1146/annurev-conmatphys-040721-021029} {\bibfield
  {journal} {\bibinfo  {journal} {Annual Review of Condensed Matter Physics}\
  }\textbf {\bibinfo {volume} {14}},\ \bibinfo {pages} {57} (\bibinfo {year}
  {2023})}\BibitemShut {NoStop}%
\bibitem [{\citenamefont {Schafer-Nameki}(2024)}]{SCHAFERNAMEKI2024}%
  \BibitemOpen
  \bibfield  {author} {\bibinfo {author} {\bibfnamefont {S.}~\bibnamefont
  {Schafer-Nameki}},\ }\href {https://doi.org/10.1016/j.physrep.2024.01.007}
  {\bibfield  {journal} {\bibinfo  {journal} {Phys. Rept.}\ }\textbf {\bibinfo
  {volume} {1063}},\ \bibinfo {pages} {1} (\bibinfo {year} {2024})}\BibitemShut
  {NoStop}%
\bibitem [{\citenamefont {Shao}(2024)}]{Shao2024TASI}%
  \BibitemOpen
  \bibfield  {author} {\bibinfo {author} {\bibfnamefont {S.-H.}\ \bibnamefont
  {Shao}},\ }\href {https://doi.org/10.48550/arXiv.2308.00747} {\bibinfo
  {title} {What's done cannot be undone: {TASI} lectures on non-invertible
  symmetries}} (\bibinfo {year} {2024})\BibitemShut {NoStop}%
\bibitem [{\citenamefont {Chen}(2025)}]{Chen25}%
  \BibitemOpen
  \bibfield  {author} {\bibinfo {author} {\bibfnamefont {X.}~\bibnamefont
  {Chen}},\ }\href {https://doi.org/10.1103/tmvy-vsqd} {\bibfield  {journal}
  {\bibinfo  {journal} {Phys. Rev. Lett.}\ }\textbf {\bibinfo {volume} {135}},\
  \bibinfo {pages} {250001} (\bibinfo {year} {2025})}\BibitemShut {NoStop}%
\bibitem [{\citenamefont {Petkova}\ and\ \citenamefont
  {Zuber}(2001)}]{PetkovaZuber2001Twists}%
  \BibitemOpen
  \bibfield  {author} {\bibinfo {author} {\bibfnamefont {V.~B.}\ \bibnamefont
  {Petkova}}\ and\ \bibinfo {author} {\bibfnamefont {J.-B.}\ \bibnamefont
  {Zuber}},\ }\href {https://doi.org/10.1016/S0370-2693(01)00276-3} {\bibfield
  {journal} {\bibinfo  {journal} {Phys. Lett. B}\ }\textbf {\bibinfo {volume}
  {504}},\ \bibinfo {pages} {157} (\bibinfo {year} {2001})}\BibitemShut
  {NoStop}%
\bibitem [{\citenamefont {Fr{\"o}hlich}\ \emph {et~al.}(2007)\citenamefont
  {Fr{\"o}hlich}, \citenamefont {Fuchs}, \citenamefont {Runkel},\ and\
  \citenamefont {Schweigert}}]{Frohlich2007Defects}%
  \BibitemOpen
  \bibfield  {author} {\bibinfo {author} {\bibfnamefont {J.}~\bibnamefont
  {Fr{\"o}hlich}}, \bibinfo {author} {\bibfnamefont {J.}~\bibnamefont {Fuchs}},
  \bibinfo {author} {\bibfnamefont {I.}~\bibnamefont {Runkel}},\ and\ \bibinfo
  {author} {\bibfnamefont {C.}~\bibnamefont {Schweigert}},\ }\href
  {https://doi.org/10.1016/j.nuclphysb.2006.11.017} {\bibfield  {journal}
  {\bibinfo  {journal} {Nucl. Phys. B}\ }\textbf {\bibinfo {volume} {763}},\
  \bibinfo {pages} {354} (\bibinfo {year} {2007})}\BibitemShut {NoStop}%
\bibitem [{\citenamefont {Bhardwaj}\ and\ \citenamefont
  {Tachikawa}(2018)}]{Bhardwaj:2017xup}%
  \BibitemOpen
  \bibfield  {author} {\bibinfo {author} {\bibfnamefont {L.}~\bibnamefont
  {Bhardwaj}}\ and\ \bibinfo {author} {\bibfnamefont {Y.}~\bibnamefont
  {Tachikawa}},\ }\href {https://doi.org/10.1007/JHEP03(2018)189} {\bibfield
  {journal} {\bibinfo  {journal} {JHEP}\ }\textbf {\bibinfo {volume}
  {2018}}\bibinfo  {number} { (03)},\ \bibinfo {pages} {189}}\BibitemShut
  {NoStop}%
\bibitem [{\citenamefont {Chang}\ \emph {et~al.}(2019)\citenamefont {Chang},
  \citenamefont {Lin}, \citenamefont {Shao}, \citenamefont {Wang},\ and\
  \citenamefont {Yin}}]{Chang19}%
  \BibitemOpen
\bibfield  {number} {  }\bibfield  {author} {\bibinfo {author} {\bibfnamefont
  {C.-M.}\ \bibnamefont {Chang}}, \bibinfo {author} {\bibfnamefont {Y.-H.}\
  \bibnamefont {Lin}}, \bibinfo {author} {\bibfnamefont {S.-H.}\ \bibnamefont
  {Shao}}, \bibinfo {author} {\bibfnamefont {Y.}~\bibnamefont {Wang}},\ and\
  \bibinfo {author} {\bibfnamefont {X.}~\bibnamefont {Yin}},\ }\href
  {https://doi.org/10.1007/JHEP01(2019)026} {\bibfield  {journal} {\bibinfo
  {journal} {JHEP}\ }\textbf {\bibinfo {volume} {2019}}\bibinfo  {number} {
  (01)},\ \bibinfo {pages} {026}}\BibitemShut {NoStop}%
\bibitem [{\citenamefont {Thorngren}\ and\ \citenamefont
  {Wang}(2024{\natexlab{a}})}]{Thorngren2019iar}%
  \BibitemOpen
\bibfield  {number} {  }\bibfield  {author} {\bibinfo {author} {\bibfnamefont
  {R.}~\bibnamefont {Thorngren}}\ and\ \bibinfo {author} {\bibfnamefont
  {Y.}~\bibnamefont {Wang}},\ }\href {https://doi.org/10.1007/JHEP04(2024)132}
  {\bibfield  {journal} {\bibinfo  {journal} {JHEP}\ }\textbf {\bibinfo
  {volume} {2024}}\bibinfo  {number} { (04)},\ \bibinfo {pages}
  {132}}\BibitemShut {NoStop}%
\bibitem [{\citenamefont {Thorngren}\ and\ \citenamefont
  {Wang}(2024{\natexlab{b}})}]{Thorngren:2021yso}%
  \BibitemOpen
\bibfield  {number} {  }\bibfield  {author} {\bibinfo {author} {\bibfnamefont
  {R.}~\bibnamefont {Thorngren}}\ and\ \bibinfo {author} {\bibfnamefont
  {Y.}~\bibnamefont {Wang}},\ }\href {https://doi.org/10.1007/JHEP07(2024)051}
  {\bibfield  {journal} {\bibinfo  {journal} {JHEP}\ }\textbf {\bibinfo
  {volume} {2024}}\bibinfo  {number} { (07)},\ \bibinfo {pages}
  {051}}\BibitemShut {NoStop}%
\bibitem [{\citenamefont {Bhardwaj}\ \emph {et~al.}(2025)\citenamefont
  {Bhardwaj}, \citenamefont {Bottini}, \citenamefont {Pajer},\ and\
  \citenamefont {Sch{\"a}fer-Nameki}}]{Bhardwaj2025Gapped}%
  \BibitemOpen
\bibfield  {number} {  }\bibfield  {author} {\bibinfo {author} {\bibfnamefont
  {L.}~\bibnamefont {Bhardwaj}}, \bibinfo {author} {\bibfnamefont {L.~E.}\
  \bibnamefont {Bottini}}, \bibinfo {author} {\bibfnamefont {D.}~\bibnamefont
  {Pajer}},\ and\ \bibinfo {author} {\bibfnamefont {S.}~\bibnamefont
  {Sch{\"a}fer-Nameki}},\ }\href
  {https://doi.org/10.21468/SciPostPhys.18.1.032} {\bibfield  {journal}
  {\bibinfo  {journal} {SciPost Phys.}\ }\textbf {\bibinfo {volume} {18}},\
  \bibinfo {pages} {032} (\bibinfo {year} {2025})}\BibitemShut {NoStop}%
\bibitem [{\citenamefont {Feiguin}\ \emph {et~al.}(2007)\citenamefont
  {Feiguin}, \citenamefont {Trebst}, \citenamefont {Ludwig}, \citenamefont
  {Troyer}, \citenamefont {Kitaev}, \citenamefont {Wang},\ and\ \citenamefont
  {Freedman}}]{Feiguin2007}%
  \BibitemOpen
  \bibfield  {author} {\bibinfo {author} {\bibfnamefont {A.}~\bibnamefont
  {Feiguin}}, \bibinfo {author} {\bibfnamefont {S.}~\bibnamefont {Trebst}},
  \bibinfo {author} {\bibfnamefont {A.~W.~W.}\ \bibnamefont {Ludwig}}, \bibinfo
  {author} {\bibfnamefont {M.}~\bibnamefont {Troyer}}, \bibinfo {author}
  {\bibfnamefont {A.}~\bibnamefont {Kitaev}}, \bibinfo {author} {\bibfnamefont
  {Z.}~\bibnamefont {Wang}},\ and\ \bibinfo {author} {\bibfnamefont {M.~H.}\
  \bibnamefont {Freedman}},\ }\href
  {https://doi.org/10.1103/PhysRevLett.98.160409} {\bibfield  {journal}
  {\bibinfo  {journal} {Phys. Rev. Lett.}\ }\textbf {\bibinfo {volume} {98}},\
  \bibinfo {pages} {160409} (\bibinfo {year} {2007})}\BibitemShut {NoStop}%
\bibitem [{\citenamefont {Aasen}\ \emph {et~al.}(2016)\citenamefont {Aasen},
  \citenamefont {Mong},\ and\ \citenamefont {Fendley}}]{aasen2016duality}%
  \BibitemOpen
  \bibfield  {author} {\bibinfo {author} {\bibfnamefont {D.}~\bibnamefont
  {Aasen}}, \bibinfo {author} {\bibfnamefont {R.~S.~K.}\ \bibnamefont {Mong}},\
  and\ \bibinfo {author} {\bibfnamefont {P.}~\bibnamefont {Fendley}},\ }\href
  {https://doi.org/10.1088/1751-8113/49/35/354001} {\bibfield  {journal}
  {\bibinfo  {journal} {J. Phys. A: Math. Theor.}\ }\textbf {\bibinfo {volume}
  {49}},\ \bibinfo {pages} {354001} (\bibinfo {year} {2016})}\BibitemShut
  {NoStop}%
\bibitem [{\citenamefont {Aasen}\ \emph {et~al.}(2020)\citenamefont {Aasen},
  \citenamefont {Fendley},\ and\ \citenamefont {Mong}}]{Aasen:2020jwb}%
  \BibitemOpen
  \bibfield  {author} {\bibinfo {author} {\bibfnamefont {D.}~\bibnamefont
  {Aasen}}, \bibinfo {author} {\bibfnamefont {P.}~\bibnamefont {Fendley}},\
  and\ \bibinfo {author} {\bibfnamefont {R.~S.~K.}\ \bibnamefont {Mong}},\
  }\href {https://doi.org/10.48550/arXiv.2008.08598} {\bibinfo {title}
  {Topological defects on the lattice: Dualities and degeneracies}} (\bibinfo
  {year} {2020})\BibitemShut {NoStop}%
\bibitem [{\citenamefont {Vanhove}\ \emph {et~al.}(2022)\citenamefont
  {Vanhove}, \citenamefont {Lootens}, \citenamefont {Tu},\ and\ \citenamefont
  {Verstraete}}]{Vanhove:2021nav}%
  \BibitemOpen
  \bibfield  {author} {\bibinfo {author} {\bibfnamefont {R.}~\bibnamefont
  {Vanhove}}, \bibinfo {author} {\bibfnamefont {L.}~\bibnamefont {Lootens}},
  \bibinfo {author} {\bibfnamefont {H.-H.}\ \bibnamefont {Tu}},\ and\ \bibinfo
  {author} {\bibfnamefont {F.}~\bibnamefont {Verstraete}},\ }\href
  {https://doi.org/10.1088/1751-8121/ac68b1} {\bibfield  {journal} {\bibinfo
  {journal} {J. Phys. A: Math. Theor.}\ }\textbf {\bibinfo {volume} {55}},\
  \bibinfo {pages} {235002} (\bibinfo {year} {2022})}\BibitemShut {NoStop}%
\bibitem [{\citenamefont {Tantivasadakarn}\ \emph
  {et~al.}(2023{\natexlab{a}})\citenamefont {Tantivasadakarn}, \citenamefont
  {Thorngren}, \citenamefont {Vishwanath},\ and\ \citenamefont
  {Verresen}}]{Tantivasadakarn2023Pivot}%
  \BibitemOpen
  \bibfield  {author} {\bibinfo {author} {\bibfnamefont {N.}~\bibnamefont
  {Tantivasadakarn}}, \bibinfo {author} {\bibfnamefont {R.}~\bibnamefont
  {Thorngren}}, \bibinfo {author} {\bibfnamefont {A.}~\bibnamefont
  {Vishwanath}},\ and\ \bibinfo {author} {\bibfnamefont {R.}~\bibnamefont
  {Verresen}},\ }\href {https://doi.org/10.21468/SciPostPhys.14.2.012}
  {\bibfield  {journal} {\bibinfo  {journal} {SciPost Phys.}\ }\textbf
  {\bibinfo {volume} {14}},\ \bibinfo {pages} {012} (\bibinfo {year}
  {2023}{\natexlab{a}})}\BibitemShut {NoStop}%
\bibitem [{\citenamefont {Inamura}(2022)}]{Inamura:2021wuo}%
  \BibitemOpen
  \bibfield  {author} {\bibinfo {author} {\bibfnamefont {K.}~\bibnamefont
  {Inamura}},\ }\href {https://doi.org/10.1007/JHEP03(2022)036} {\bibfield
  {journal} {\bibinfo  {journal} {JHEP}\ }\textbf {\bibinfo {volume}
  {2022}}\bibinfo  {number} { (03)},\ \bibinfo {pages} {036}}\BibitemShut
  {NoStop}%
\bibitem [{\citenamefont {Lootens}\ \emph {et~al.}(2023)\citenamefont
  {Lootens}, \citenamefont {Delcamp}, \citenamefont {Ortiz},\ and\
  \citenamefont {Verstraete}}]{lootens_dualities_2022}%
  \BibitemOpen
\bibfield  {number} {  }\bibfield  {author} {\bibinfo {author} {\bibfnamefont
  {L.}~\bibnamefont {Lootens}}, \bibinfo {author} {\bibfnamefont
  {C.}~\bibnamefont {Delcamp}}, \bibinfo {author} {\bibfnamefont
  {G.}~\bibnamefont {Ortiz}},\ and\ \bibinfo {author} {\bibfnamefont
  {F.}~\bibnamefont {Verstraete}},\ }\href
  {https://doi.org/10.1103/PRXQuantum.4.020357} {\bibfield  {journal} {\bibinfo
   {journal} {PRX Quantum}\ }\textbf {\bibinfo {volume} {4}},\ \bibinfo {pages}
  {020357} (\bibinfo {year} {2023})}\BibitemShut {NoStop}%
\bibitem [{\citenamefont {Garre-Rubio}\ \emph {et~al.}(2023)\citenamefont
  {Garre-Rubio}, \citenamefont {Lootens},\ and\ \citenamefont
  {Moln{\'a}r}}]{GarreRubio2023}%
  \BibitemOpen
  \bibfield  {author} {\bibinfo {author} {\bibfnamefont {J.}~\bibnamefont
  {Garre-Rubio}}, \bibinfo {author} {\bibfnamefont {L.}~\bibnamefont
  {Lootens}},\ and\ \bibinfo {author} {\bibfnamefont {A.}~\bibnamefont
  {Moln{\'a}r}},\ }\href {https://doi.org/10.22331/q-2023-02-21-927} {\bibfield
   {journal} {\bibinfo  {journal} {Quantum}\ }\textbf {\bibinfo {volume} {7}},\
  \bibinfo {pages} {927} (\bibinfo {year} {2023})}\BibitemShut {NoStop}%
\bibitem [{\citenamefont {Molnar}\ \emph {et~al.}(2026)\citenamefont {Molnar},
  \citenamefont {de~Alarc{\'o}n}, \citenamefont {Garre-Rubio}, \citenamefont
  {Schuch}, \citenamefont {Cirac},\ and\ \citenamefont
  {P{\'e}rez-Garc{\'\i}a}}]{Molnar:2022nmh}%
  \BibitemOpen
  \bibfield  {author} {\bibinfo {author} {\bibfnamefont {A.}~\bibnamefont
  {Molnar}}, \bibinfo {author} {\bibfnamefont {A.~R.}\ \bibnamefont
  {de~Alarc{\'o}n}}, \bibinfo {author} {\bibfnamefont {J.}~\bibnamefont
  {Garre-Rubio}}, \bibinfo {author} {\bibfnamefont {N.}~\bibnamefont {Schuch}},
  \bibinfo {author} {\bibfnamefont {J.~I.}\ \bibnamefont {Cirac}},\ and\
  \bibinfo {author} {\bibfnamefont {D.}~\bibnamefont {P{\'e}rez-Garc{\'\i}a}},\
  }\href {https://doi.org/10.1007/s00220-026-05670-w} {\bibfield  {journal}
  {\bibinfo  {journal} {Commun. Math. Phys.}\ }\textbf {\bibinfo {volume}
  {407}},\ \bibinfo {pages} {203} (\bibinfo {year} {2026})}\BibitemShut
  {NoStop}%
\bibitem [{\citenamefont {Tantivasadakarn}\ \emph
  {et~al.}(2023{\natexlab{b}})\citenamefont {Tantivasadakarn}, \citenamefont
  {Vishwanath},\ and\ \citenamefont {Verresen}}]{Tantivasadakarn2023Hierarchy}%
  \BibitemOpen
  \bibfield  {author} {\bibinfo {author} {\bibfnamefont {N.}~\bibnamefont
  {Tantivasadakarn}}, \bibinfo {author} {\bibfnamefont {A.}~\bibnamefont
  {Vishwanath}},\ and\ \bibinfo {author} {\bibfnamefont {R.}~\bibnamefont
  {Verresen}},\ }\href {https://doi.org/10.1103/PRXQuantum.4.020339} {\bibfield
   {journal} {\bibinfo  {journal} {PRX Quantum}\ }\textbf {\bibinfo {volume}
  {4}},\ \bibinfo {pages} {020339} (\bibinfo {year}
  {2023}{\natexlab{b}})}\BibitemShut {NoStop}%
\bibitem [{\citenamefont {Lootens}\ \emph {et~al.}(2024)\citenamefont
  {Lootens}, \citenamefont {Delcamp},\ and\ \citenamefont
  {Verstraete}}]{Lootens:2022avn}%
  \BibitemOpen
  \bibfield  {author} {\bibinfo {author} {\bibfnamefont {L.}~\bibnamefont
  {Lootens}}, \bibinfo {author} {\bibfnamefont {C.}~\bibnamefont {Delcamp}},\
  and\ \bibinfo {author} {\bibfnamefont {F.}~\bibnamefont {Verstraete}},\
  }\href {https://doi.org/10.1103/PRXQuantum.5.010338} {\bibfield  {journal}
  {\bibinfo  {journal} {PRX Quantum}\ }\textbf {\bibinfo {volume} {5}},\
  \bibinfo {pages} {010338} (\bibinfo {year} {2024})}\BibitemShut {NoStop}%
\bibitem [{\citenamefont {Inamura}\ and\ \citenamefont
  {Ohmori}(2024)}]{Inamura:2023qzl}%
  \BibitemOpen
  \bibfield  {author} {\bibinfo {author} {\bibfnamefont {K.}~\bibnamefont
  {Inamura}}\ and\ \bibinfo {author} {\bibfnamefont {K.}~\bibnamefont
  {Ohmori}},\ }\href {https://doi.org/10.21468/SciPostPhys.16.6.143} {\bibfield
   {journal} {\bibinfo  {journal} {SciPost Phys.}\ }\textbf {\bibinfo {volume}
  {16}},\ \bibinfo {pages} {143} (\bibinfo {year} {2024})}\BibitemShut
  {NoStop}%
\bibitem [{\citenamefont {Chen}\ \emph {et~al.}(2024)\citenamefont {Chen},
  \citenamefont {Dua}, \citenamefont {Hermele}, \citenamefont {Stephen},
  \citenamefont {Tantivasadakarn}, \citenamefont {Vanhove},\ and\ \citenamefont
  {Zhao}}]{Chen:2023qst}%
  \BibitemOpen
  \bibfield  {author} {\bibinfo {author} {\bibfnamefont {X.}~\bibnamefont
  {Chen}}, \bibinfo {author} {\bibfnamefont {A.}~\bibnamefont {Dua}}, \bibinfo
  {author} {\bibfnamefont {M.}~\bibnamefont {Hermele}}, \bibinfo {author}
  {\bibfnamefont {D.~T.}\ \bibnamefont {Stephen}}, \bibinfo {author}
  {\bibfnamefont {N.}~\bibnamefont {Tantivasadakarn}}, \bibinfo {author}
  {\bibfnamefont {R.}~\bibnamefont {Vanhove}},\ and\ \bibinfo {author}
  {\bibfnamefont {J.-Y.}\ \bibnamefont {Zhao}},\ }\href
  {https://doi.org/10.1103/PhysRevB.109.075116} {\bibfield  {journal} {\bibinfo
   {journal} {Phys. Rev. B}\ }\textbf {\bibinfo {volume} {109}},\ \bibinfo
  {pages} {075116} (\bibinfo {year} {2024})}\BibitemShut {NoStop}%
\bibitem [{\citenamefont {Seiberg}\ and\ \citenamefont
  {Shao}(2024)}]{Seiberg:2023cdc}%
  \BibitemOpen
  \bibfield  {author} {\bibinfo {author} {\bibfnamefont {N.}~\bibnamefont
  {Seiberg}}\ and\ \bibinfo {author} {\bibfnamefont {S.-H.}\ \bibnamefont
  {Shao}},\ }\href {https://doi.org/10.21468/SciPostPhys.16.3.064} {\bibfield
  {journal} {\bibinfo  {journal} {SciPost Phys.}\ }\textbf {\bibinfo {volume}
  {16}},\ \bibinfo {pages} {064} (\bibinfo {year} {2024})}\BibitemShut
  {NoStop}%
\bibitem [{\citenamefont {Sinha}\ \emph {et~al.}(2024)\citenamefont {Sinha},
  \citenamefont {Yan}, \citenamefont {Grans-Samuelsson}, \citenamefont {Roy},\
  and\ \citenamefont {Saleur}}]{Sinha:2023hum}%
  \BibitemOpen
  \bibfield  {author} {\bibinfo {author} {\bibfnamefont {M.}~\bibnamefont
  {Sinha}}, \bibinfo {author} {\bibfnamefont {F.}~\bibnamefont {Yan}}, \bibinfo
  {author} {\bibfnamefont {L.}~\bibnamefont {Grans-Samuelsson}}, \bibinfo
  {author} {\bibfnamefont {A.}~\bibnamefont {Roy}},\ and\ \bibinfo {author}
  {\bibfnamefont {H.}~\bibnamefont {Saleur}},\ }\href
  {https://doi.org/10.1007/JHEP07(2024)225} {\bibfield  {journal} {\bibinfo
  {journal} {JHEP}\ }\textbf {\bibinfo {volume} {2024}}\bibinfo  {number} {
  (07)},\ \bibinfo {pages} {225}}\BibitemShut {NoStop}%
\bibitem [{\citenamefont {Fechisin}\ \emph {et~al.}(2025)\citenamefont
  {Fechisin}, \citenamefont {Tantivasadakarn},\ and\ \citenamefont
  {Albert}}]{Fechisin25}%
  \BibitemOpen
\bibfield  {number} {  }\bibfield  {author} {\bibinfo {author} {\bibfnamefont
  {C.}~\bibnamefont {Fechisin}}, \bibinfo {author} {\bibfnamefont
  {N.}~\bibnamefont {Tantivasadakarn}},\ and\ \bibinfo {author} {\bibfnamefont
  {V.~V.}\ \bibnamefont {Albert}},\ }\href
  {https://doi.org/10.1103/PhysRevX.15.011058} {\bibfield  {journal} {\bibinfo
  {journal} {Phys. Rev. X}\ }\textbf {\bibinfo {volume} {15}},\ \bibinfo
  {pages} {011058} (\bibinfo {year} {2025})}\BibitemShut {NoStop}%
\bibitem [{\citenamefont {Seiberg}\ \emph {et~al.}(2024)\citenamefont
  {Seiberg}, \citenamefont {Seifnashri},\ and\ \citenamefont
  {Shao}}]{shuheng2024KWlsm}%
  \BibitemOpen
  \bibfield  {author} {\bibinfo {author} {\bibfnamefont {N.}~\bibnamefont
  {Seiberg}}, \bibinfo {author} {\bibfnamefont {S.}~\bibnamefont
  {Seifnashri}},\ and\ \bibinfo {author} {\bibfnamefont {S.-H.}\ \bibnamefont
  {Shao}},\ }\href {https://doi.org/10.21468/SciPostPhys.16.6.154} {\bibfield
  {journal} {\bibinfo  {journal} {SciPost Phys.}\ }\textbf {\bibinfo {volume}
  {16}},\ \bibinfo {pages} {154} (\bibinfo {year} {2024})}\BibitemShut
  {NoStop}%
\bibitem [{\citenamefont {Seifnashri}\ and\ \citenamefont
  {Shao}(2024)}]{Seifnashri:2024dsd}%
  \BibitemOpen
  \bibfield  {author} {\bibinfo {author} {\bibfnamefont {S.}~\bibnamefont
  {Seifnashri}}\ and\ \bibinfo {author} {\bibfnamefont {S.-H.}\ \bibnamefont
  {Shao}},\ }\href {https://doi.org/10.1103/PhysRevLett.133.116601} {\bibfield
  {journal} {\bibinfo  {journal} {Phys. Rev. Lett.}\ }\textbf {\bibinfo
  {volume} {133}},\ \bibinfo {pages} {116601} (\bibinfo {year}
  {2024})}\BibitemShut {NoStop}%
\bibitem [{\citenamefont {Chatterjee}\ \emph {et~al.}(2024)\citenamefont
  {Chatterjee}, \citenamefont {Aksoy},\ and\ \citenamefont
  {Wen}}]{Chatterjee:2024ych}%
  \BibitemOpen
  \bibfield  {author} {\bibinfo {author} {\bibfnamefont {A.}~\bibnamefont
  {Chatterjee}}, \bibinfo {author} {\bibfnamefont {{\"O}.~M.}\ \bibnamefont
  {Aksoy}},\ and\ \bibinfo {author} {\bibfnamefont {X.-G.}\ \bibnamefont
  {Wen}},\ }\href {https://doi.org/10.21468/SciPostPhys.17.4.115} {\bibfield
  {journal} {\bibinfo  {journal} {SciPost Phys.}\ }\textbf {\bibinfo {volume}
  {17}},\ \bibinfo {pages} {115} (\bibinfo {year} {2024})}\BibitemShut
  {NoStop}%
\bibitem [{\citenamefont {Bhardwaj}\ \emph {et~al.}(2026)\citenamefont
  {Bhardwaj}, \citenamefont {Bottini}, \citenamefont {Sch{\"a}fer-Nameki},\
  and\ \citenamefont {Tiwari}}]{Bhardwaj2025}%
  \BibitemOpen
  \bibfield  {author} {\bibinfo {author} {\bibfnamefont {L.}~\bibnamefont
  {Bhardwaj}}, \bibinfo {author} {\bibfnamefont {L.~E.}\ \bibnamefont
  {Bottini}}, \bibinfo {author} {\bibfnamefont {S.}~\bibnamefont
  {Sch{\"a}fer-Nameki}},\ and\ \bibinfo {author} {\bibfnamefont
  {A.}~\bibnamefont {Tiwari}},\ }\href
  {https://doi.org/10.21468/SciPostPhys.20.5.134} {\bibfield  {journal}
  {\bibinfo  {journal} {SciPost Phys.}\ }\textbf {\bibinfo {volume} {20}},\
  \bibinfo {pages} {134} (\bibinfo {year} {2026})}\BibitemShut {NoStop}%
\bibitem [{\citenamefont {Lu}\ \emph {et~al.}(2024)\citenamefont {Lu},
  \citenamefont {Sun},\ and\ \citenamefont {You}}]{Lu:2024ytl}%
  \BibitemOpen
  \bibfield  {author} {\bibinfo {author} {\bibfnamefont {D.-C.}\ \bibnamefont
  {Lu}}, \bibinfo {author} {\bibfnamefont {Z.}~\bibnamefont {Sun}},\ and\
  \bibinfo {author} {\bibfnamefont {Y.-Z.}\ \bibnamefont {You}},\ }\href
  {https://doi.org/10.21468/SciPostPhys.17.5.136} {\bibfield  {journal}
  {\bibinfo  {journal} {SciPost Phys.}\ }\textbf {\bibinfo {volume} {17}},\
  \bibinfo {pages} {136} (\bibinfo {year} {2024})}\BibitemShut {NoStop}%
\bibitem [{\citenamefont {Gorantla}\ \emph {et~al.}(2025)\citenamefont
  {Gorantla}, \citenamefont {Shao},\ and\ \citenamefont
  {Tantivasadakarn}}]{Gorantla2025TensorNetworks}%
  \BibitemOpen
  \bibfield  {author} {\bibinfo {author} {\bibfnamefont {P.}~\bibnamefont
  {Gorantla}}, \bibinfo {author} {\bibfnamefont {S.-H.}\ \bibnamefont {Shao}},\
  and\ \bibinfo {author} {\bibfnamefont {N.}~\bibnamefont {Tantivasadakarn}},\
  }\href {https://doi.org/10.1103/p32z-v884} {\bibfield  {journal} {\bibinfo
  {journal} {Phys. Rev. X}\ }\textbf {\bibinfo {volume} {15}},\ \bibinfo
  {pages} {041006} (\bibinfo {year} {2025})}\BibitemShut {NoStop}%
\bibitem [{\citenamefont {Lyons}\ \emph {et~al.}(2025)\citenamefont {Lyons},
  \citenamefont {Lo}, \citenamefont {Tantivasadakarn}, \citenamefont
  {Vishwanath},\ and\ \citenamefont {Verresen}}]{Lyons2025Gauging}%
  \BibitemOpen
  \bibfield  {author} {\bibinfo {author} {\bibfnamefont {A.}~\bibnamefont
  {Lyons}}, \bibinfo {author} {\bibfnamefont {C.~F.~B.}\ \bibnamefont {Lo}},
  \bibinfo {author} {\bibfnamefont {N.}~\bibnamefont {Tantivasadakarn}},
  \bibinfo {author} {\bibfnamefont {A.}~\bibnamefont {Vishwanath}},\ and\
  \bibinfo {author} {\bibfnamefont {R.}~\bibnamefont {Verresen}},\ }\href
  {https://doi.org/10.1103/q2c6-nd6r} {\bibfield  {journal} {\bibinfo
  {journal} {Phys. Rev. Lett.}\ }\textbf {\bibinfo {volume} {135}},\ \bibinfo
  {pages} {200405} (\bibinfo {year} {2025})}\BibitemShut {NoStop}%
\bibitem [{\citenamefont {Pace}\ \emph {et~al.}(2025)\citenamefont {Pace},
  \citenamefont {Chatterjee},\ and\ \citenamefont {Shao}}]{Pace:2024oys}%
  \BibitemOpen
  \bibfield  {author} {\bibinfo {author} {\bibfnamefont {S.~D.}\ \bibnamefont
  {Pace}}, \bibinfo {author} {\bibfnamefont {A.}~\bibnamefont {Chatterjee}},\
  and\ \bibinfo {author} {\bibfnamefont {S.-H.}\ \bibnamefont {Shao}},\ }\href
  {https://doi.org/10.21468/SciPostPhys.18.4.121} {\bibfield  {journal}
  {\bibinfo  {journal} {SciPost Phys.}\ }\textbf {\bibinfo {volume} {18}},\
  \bibinfo {pages} {121} (\bibinfo {year} {2025})}\BibitemShut {NoStop}%
\bibitem [{\citenamefont {Meng}\ \emph {et~al.}(2024)\citenamefont {Meng},
  \citenamefont {Yang}, \citenamefont {Lan},\ and\ \citenamefont
  {Gu}}]{Meng:2024nxx}%
  \BibitemOpen
  \bibfield  {author} {\bibinfo {author} {\bibfnamefont {C.}~\bibnamefont
  {Meng}}, \bibinfo {author} {\bibfnamefont {X.}~\bibnamefont {Yang}}, \bibinfo
  {author} {\bibfnamefont {T.}~\bibnamefont {Lan}},\ and\ \bibinfo {author}
  {\bibfnamefont {Z.}~\bibnamefont {Gu}},\ }\href
  {https://doi.org/10.48550/arXiv.2412.20546} {\bibinfo {title}
  {{Non-invertible SPTs: an on-site realization of (1+1)d anomaly-free fusion
  category symmetry}}} (\bibinfo {year} {2024})\BibitemShut {NoStop}%
\bibitem [{\citenamefont {Evans}\ and\ \citenamefont
  {Jones}(2025)}]{Evans:2025msy}%
  \BibitemOpen
  \bibfield  {author} {\bibinfo {author} {\bibfnamefont {D.~E.}\ \bibnamefont
  {Evans}}\ and\ \bibinfo {author} {\bibfnamefont {C.}~\bibnamefont {Jones}},\
  }\href {https://doi.org/10.48550/arXiv.2507.05185} {\bibinfo {title} {{An
  operator algebraic approach to fusion category symmetry on the lattice}}}
  (\bibinfo {year} {2025})\BibitemShut {NoStop}%
\bibitem [{\citenamefont {Tantivasadakarn}\ \emph {et~al.}(2026)\citenamefont
  {Tantivasadakarn}, \citenamefont {Liu},\ and\ \citenamefont
  {Chen}}]{Tantivasadakarn:2025txn}%
  \BibitemOpen
  \bibfield  {author} {\bibinfo {author} {\bibfnamefont {N.}~\bibnamefont
  {Tantivasadakarn}}, \bibinfo {author} {\bibfnamefont {X.}~\bibnamefont
  {Liu}},\ and\ \bibinfo {author} {\bibfnamefont {X.}~\bibnamefont {Chen}},\
  }\href {https://doi.org/10.1103/y6fr-g1l8} {\bibfield  {journal} {\bibinfo
  {journal} {Phys. Rev. B}\ }\textbf {\bibinfo {volume} {114}},\ \bibinfo
  {pages} {225101} (\bibinfo {year} {2026})}\BibitemShut {NoStop}%
\bibitem [{\citenamefont {Chung}\ \emph {et~al.}(2026)\citenamefont {Chung},
  \citenamefont {Borla}, \citenamefont {Nevidomskyy},\ and\ \citenamefont
  {Moroz}}]{Chung:2025ulc}%
  \BibitemOpen
  \bibfield  {author} {\bibinfo {author} {\bibfnamefont {K.~T.~K.}\
  \bibnamefont {Chung}}, \bibinfo {author} {\bibfnamefont {U.}~\bibnamefont
  {Borla}}, \bibinfo {author} {\bibfnamefont {A.~H.}\ \bibnamefont
  {Nevidomskyy}},\ and\ \bibinfo {author} {\bibfnamefont {S.}~\bibnamefont
  {Moroz}},\ }\href {https://doi.org/10.1103/ng8b-sdt4} {\bibfield  {journal}
  {\bibinfo  {journal} {Phys. Rev. Lett.}\ }\textbf {\bibinfo {volume} {136}},\
  \bibinfo {pages} {216601} (\bibinfo {year} {2026})}\BibitemShut {NoStop}%
\bibitem [{\citenamefont {Vancraeynest-De~Cuiper}\ \emph
  {et~al.}(2026)\citenamefont {Vancraeynest-De~Cuiper}, \citenamefont
  {Garre-Rubio}, \citenamefont {Verstraete}, \citenamefont {Vervoort},
  \citenamefont {Williamson},\ and\ \citenamefont
  {Lootens}}]{Vancraeynest-DeCuiper:2025fpn}%
  \BibitemOpen
  \bibfield  {author} {\bibinfo {author} {\bibfnamefont {B.}~\bibnamefont
  {Vancraeynest-De~Cuiper}}, \bibinfo {author} {\bibfnamefont {J.}~\bibnamefont
  {Garre-Rubio}}, \bibinfo {author} {\bibfnamefont {F.}~\bibnamefont
  {Verstraete}}, \bibinfo {author} {\bibfnamefont {K.}~\bibnamefont
  {Vervoort}}, \bibinfo {author} {\bibfnamefont {D.~J.}\ \bibnamefont
  {Williamson}},\ and\ \bibinfo {author} {\bibfnamefont {L.}~\bibnamefont
  {Lootens}},\ }\href {https://doi.org/10.21468/SciPostPhys.20.4.113}
  {\bibfield  {journal} {\bibinfo  {journal} {SciPost Phys.}\ }\textbf
  {\bibinfo {volume} {20}},\ \bibinfo {pages} {113} (\bibinfo {year}
  {2026})}\BibitemShut {NoStop}%
\bibitem [{\citenamefont {Lu}\ \emph {et~al.}(2026)\citenamefont {Lu},
  \citenamefont {Chatterjee},\ and\ \citenamefont
  {Tantivasadakarn}}]{Lu:2026rhb}%
  \BibitemOpen
  \bibfield  {author} {\bibinfo {author} {\bibfnamefont {D.-C.}\ \bibnamefont
  {Lu}}, \bibinfo {author} {\bibfnamefont {A.}~\bibnamefont {Chatterjee}},\
  and\ \bibinfo {author} {\bibfnamefont {N.}~\bibnamefont {Tantivasadakarn}},\
  }\href {https://doi.org/10.1103/hwh8-vwqs} {\bibinfo {title} {{Generalized
  Kramers-Wannier Self-Duality in Hopf-Ising Models}}} (\bibinfo {year}
  {2026})\BibitemShut {NoStop}%
\bibitem [{\citenamefont {Jones}\ and\ \citenamefont
  {Yang}(2026)}]{Jones:2026dcb}%
  \BibitemOpen
  \bibfield  {author} {\bibinfo {author} {\bibfnamefont {C.}~\bibnamefont
  {Jones}}\ and\ \bibinfo {author} {\bibfnamefont {X.}~\bibnamefont {Yang}},\
  }\href {https://doi.org/10.48550/arXiv.2603.09949} {\bibinfo {title} {{On the
  structure of categorical duality operators}}} (\bibinfo {year}
  {2026})\BibitemShut {NoStop}%
\bibitem [{\citenamefont {Wen}\ \emph {et~al.}(2026)\citenamefont {Wen},
  \citenamefont {Inamura},\ and\ \citenamefont
  {Sch{\"a}fer-Nameki}}]{Wen:2026ncw}%
  \BibitemOpen
  \bibfield  {author} {\bibinfo {author} {\bibfnamefont {R.}~\bibnamefont
  {Wen}}, \bibinfo {author} {\bibfnamefont {K.}~\bibnamefont {Inamura}},\ and\
  \bibinfo {author} {\bibfnamefont {S.}~\bibnamefont {Sch{\"a}fer-Nameki}},\
  }\href {https://doi.org/10.48550/arXiv.2605.15194} {\bibinfo {title}
  {{Non-Invertible Symmetries on Tensor-Product Hilbert Spaces and Quantum
  Cellular Automata}}} (\bibinfo {year} {2026})\BibitemShut {NoStop}%
\bibitem [{\citenamefont {Chen}\ \emph {et~al.}(2026)\citenamefont {Chen},
  \citenamefont {Liu}, \citenamefont {Lu},\ and\ \citenamefont
  {Tantivasadakarn}}]{Chen2026Spontaneous}%
  \BibitemOpen
  \bibfield  {author} {\bibinfo {author} {\bibfnamefont {X.}~\bibnamefont
  {Chen}}, \bibinfo {author} {\bibfnamefont {S.}~\bibnamefont {Liu}}, \bibinfo
  {author} {\bibfnamefont {D.-C.}\ \bibnamefont {Lu}},\ and\ \bibinfo {author}
  {\bibfnamefont {N.}~\bibnamefont {Tantivasadakarn}},\ }\href
  {https://doi.org/10.48550/arXiv.2605.27672} {\bibinfo {title} {Spontaneous
  breaking of non-invertible symmetries and duality to beyond-{Landau}
  transitions}} (\bibinfo {year} {2026})\BibitemShut {NoStop}%
\bibitem [{\citenamefont {Becker}\ \emph {et~al.}(2017)\citenamefont {Becker},
  \citenamefont {Cabrera},\ and\ \citenamefont {Robbins}}]{Becker2017Orbifold}%
  \BibitemOpen
  \bibfield  {author} {\bibinfo {author} {\bibfnamefont {M.}~\bibnamefont
  {Becker}}, \bibinfo {author} {\bibfnamefont {Y.}~\bibnamefont {Cabrera}},\
  and\ \bibinfo {author} {\bibfnamefont {D.}~\bibnamefont {Robbins}},\ }\href
  {https://doi.org/10.1007/JHEP09(2017)148} {\bibfield  {journal} {\bibinfo
  {journal} {JHEP}\ }\textbf {\bibinfo {volume} {2017}}\bibinfo  {number} {
  (09)},\ \bibinfo {pages} {148}}\BibitemShut {NoStop}%
\bibitem [{\citenamefont {Chang}\ and\ \citenamefont
  {Lin}(2021)}]{Chang:2020imq}%
  \BibitemOpen
\bibfield  {number} {  }\bibfield  {author} {\bibinfo {author} {\bibfnamefont
  {C.-M.}\ \bibnamefont {Chang}}\ and\ \bibinfo {author} {\bibfnamefont
  {Y.-H.}\ \bibnamefont {Lin}},\ }\href
  {https://doi.org/10.1007/JHEP10(2021)125} {\bibfield  {journal} {\bibinfo
  {journal} {JHEP}\ }\textbf {\bibinfo {volume} {10}},\ \bibinfo {pages}
  {125}}\BibitemShut {NoStop}%
\bibitem [{\citenamefont {Jacobson}(2025)}]{Jacobson:2024muj}%
  \BibitemOpen
  \bibfield  {author} {\bibinfo {author} {\bibfnamefont {T.}~\bibnamefont
  {Jacobson}},\ }\href {https://doi.org/10.1007/JHEP05(2025)138} {\bibfield
  {journal} {\bibinfo  {journal} {JHEP}\ }\textbf {\bibinfo {volume} {05}},\
  \bibinfo {pages} {138}}\BibitemShut {NoStop}%
\bibitem [{\citenamefont {Seifnashri}\ \emph {et~al.}(2025)\citenamefont
  {Seifnashri}, \citenamefont {Shao},\ and\ \citenamefont
  {Yang}}]{Seifnashri:2025fgd}%
  \BibitemOpen
  \bibfield  {author} {\bibinfo {author} {\bibfnamefont {S.}~\bibnamefont
  {Seifnashri}}, \bibinfo {author} {\bibfnamefont {S.-H.}\ \bibnamefont
  {Shao}},\ and\ \bibinfo {author} {\bibfnamefont {X.}~\bibnamefont {Yang}},\
  }\href {https://doi.org/10.21468/SciPostPhys.19.2.063} {\bibfield  {journal}
  {\bibinfo  {journal} {SciPost Phys.}\ }\textbf {\bibinfo {volume} {19}},\
  \bibinfo {pages} {063} (\bibinfo {year} {2025})}\BibitemShut {NoStop}%
\bibitem [{\citenamefont {Hsin}\ \emph {et~al.}(2024)\citenamefont {Hsin},
  \citenamefont {Kobayashi},\ and\ \citenamefont {Zhang}}]{Hsin:2024aqb}%
  \BibitemOpen
  \bibfield  {author} {\bibinfo {author} {\bibfnamefont {P.-S.}\ \bibnamefont
  {Hsin}}, \bibinfo {author} {\bibfnamefont {R.}~\bibnamefont {Kobayashi}},\
  and\ \bibinfo {author} {\bibfnamefont {C.}~\bibnamefont {Zhang}},\ }\href
  {https://doi.org/10.21468/SciPostPhys.17.3.095} {\bibfield  {journal}
  {\bibinfo  {journal} {SciPost Phys.}\ }\textbf {\bibinfo {volume} {17}},\
  \bibinfo {pages} {095} (\bibinfo {year} {2024})}\BibitemShut {NoStop}%
\bibitem [{\citenamefont {Hsin}\ \emph {et~al.}(2026)\citenamefont {Hsin},
  \citenamefont {Kobayashi},\ and\ \citenamefont {Zhang}}]{Hsin:2025ria}%
  \BibitemOpen
  \bibfield  {author} {\bibinfo {author} {\bibfnamefont {P.-S.}\ \bibnamefont
  {Hsin}}, \bibinfo {author} {\bibfnamefont {R.}~\bibnamefont {Kobayashi}},\
  and\ \bibinfo {author} {\bibfnamefont {C.}~\bibnamefont {Zhang}},\ }\href
  {https://doi.org/10.21468/SciPostPhys.20.1.006} {\bibfield  {journal}
  {\bibinfo  {journal} {SciPost Phys.}\ }\textbf {\bibinfo {volume} {20}},\
  \bibinfo {pages} {006} (\bibinfo {year} {2026})}\BibitemShut {NoStop}%
\bibitem [{\citenamefont {Delmastro}\ \emph {et~al.}(2025)\citenamefont
  {Delmastro}, \citenamefont {Sharon},\ and\ \citenamefont
  {Zheng}}]{Delmastro:2025nlc}%
  \BibitemOpen
  \bibfield  {author} {\bibinfo {author} {\bibfnamefont {D.}~\bibnamefont
  {Delmastro}}, \bibinfo {author} {\bibfnamefont {A.}~\bibnamefont {Sharon}},\
  and\ \bibinfo {author} {\bibfnamefont {Y.}~\bibnamefont {Zheng}},\ }\href
  {https://doi.org/10.1007/JHEP11(2025)072} {\bibfield  {journal} {\bibinfo
  {journal} {JHEP}\ }\textbf {\bibinfo {volume} {11}},\ \bibinfo {pages}
  {072}}\BibitemShut {NoStop}%
\bibitem [{\citenamefont {Eck}\ and\ \citenamefont
  {Fendley}(2024)}]{EckFendley2024XXZ}%
  \BibitemOpen
  \bibfield  {author} {\bibinfo {author} {\bibfnamefont {L.}~\bibnamefont
  {Eck}}\ and\ \bibinfo {author} {\bibfnamefont {P.}~\bibnamefont {Fendley}},\
  }\href {https://doi.org/10.21468/SciPostPhys.16.5.127} {\bibfield  {journal}
  {\bibinfo  {journal} {SciPost Phys.}\ }\textbf {\bibinfo {volume} {16}},\
  \bibinfo {pages} {127} (\bibinfo {year} {2024})}\BibitemShut {NoStop}%
\bibitem [{\citenamefont {Cao}\ \emph {et~al.}(2025)\citenamefont {Cao},
  \citenamefont {Miao},\ and\ \citenamefont {Yamazaki}}]{Cao:2025qnc}%
  \BibitemOpen
  \bibfield  {author} {\bibinfo {author} {\bibfnamefont {W.}~\bibnamefont
  {Cao}}, \bibinfo {author} {\bibfnamefont {Y.}~\bibnamefont {Miao}},\ and\
  \bibinfo {author} {\bibfnamefont {M.}~\bibnamefont {Yamazaki}},\ }\href
  {https://doi.org/10.21468/SciPostPhysCore.8.4.070} {\bibfield  {journal}
  {\bibinfo  {journal} {SciPost Phys. Core}\ }\textbf {\bibinfo {volume} {8}},\
  \bibinfo {pages} {070} (\bibinfo {year} {2025})}\BibitemShut {NoStop}%
\bibitem [{\citenamefont {Potts}(1952)}]{Potts_1952}%
  \BibitemOpen
  \bibfield  {author} {\bibinfo {author} {\bibfnamefont {R.~B.}\ \bibnamefont
  {Potts}},\ }\href {https://doi.org/10.1017/S0305004100027419} {\bibfield
  {journal} {\bibinfo  {journal} {Mathematical Proceedings of the Cambridge
  Philosophical Society}\ }\textbf {\bibinfo {volume} {48}},\ \bibinfo {pages}
  {106–109} (\bibinfo {year} {1952})}\BibitemShut {NoStop}%
\bibitem [{\citenamefont {Wang}(1998)}]{Wang1998QuantumSymmetry}%
  \BibitemOpen
  \bibfield  {author} {\bibinfo {author} {\bibfnamefont {S.}~\bibnamefont
  {Wang}},\ }\href {https://doi.org/10.1007/s002200050385} {\bibfield
  {journal} {\bibinfo  {journal} {Communications in Mathematical Physics}\
  }\textbf {\bibinfo {volume} {195}},\ \bibinfo {pages} {195} (\bibinfo {year}
  {1998})}\BibitemShut {NoStop}%
\bibitem [{\citenamefont {Banica}\ \emph
  {et~al.}(2007{\natexlab{a}})\citenamefont {Banica}, \citenamefont {Bichon},\
  and\ \citenamefont {Collins}}]{BanicaBichonCollins2007Survey}%
  \BibitemOpen
  \bibfield  {author} {\bibinfo {author} {\bibfnamefont {T.}~\bibnamefont
  {Banica}}, \bibinfo {author} {\bibfnamefont {J.}~\bibnamefont {Bichon}},\
  and\ \bibinfo {author} {\bibfnamefont {B.}~\bibnamefont {Collins}},\
  }\href@noop {} {\bibfield  {journal} {\bibinfo  {journal} {Banach Center
  Publications}\ }\textbf {\bibinfo {volume} {78}},\ \bibinfo {pages} {13}
  (\bibinfo {year} {2007}{\natexlab{a}})},\ \Eprint
  {https://arxiv.org/abs/math/0612724} {arXiv:math/0612724 [math.CO]}
  \BibitemShut {NoStop}%
\bibitem [{\citenamefont {Sala}\ \emph {et~al.}(2020)\citenamefont {Sala},
  \citenamefont {Rakovszky}, \citenamefont {Verresen}, \citenamefont {Knap},\
  and\ \citenamefont {Pollmann}}]{Sala2020Fragmentation}%
  \BibitemOpen
  \bibfield  {author} {\bibinfo {author} {\bibfnamefont {P.}~\bibnamefont
  {Sala}}, \bibinfo {author} {\bibfnamefont {T.}~\bibnamefont {Rakovszky}},
  \bibinfo {author} {\bibfnamefont {R.}~\bibnamefont {Verresen}}, \bibinfo
  {author} {\bibfnamefont {M.}~\bibnamefont {Knap}},\ and\ \bibinfo {author}
  {\bibfnamefont {F.}~\bibnamefont {Pollmann}},\ }\href
  {https://doi.org/10.1103/PhysRevX.10.011047} {\bibfield  {journal} {\bibinfo
  {journal} {Phys. Rev. X}\ }\textbf {\bibinfo {volume} {10}},\ \bibinfo
  {pages} {011047} (\bibinfo {year} {2020})}\BibitemShut {NoStop}%
\bibitem [{\citenamefont {Khemani}\ \emph {et~al.}(2020)\citenamefont
  {Khemani}, \citenamefont {Hermele},\ and\ \citenamefont
  {Nandkishore}}]{Khemani2020Shattering}%
  \BibitemOpen
  \bibfield  {author} {\bibinfo {author} {\bibfnamefont {V.}~\bibnamefont
  {Khemani}}, \bibinfo {author} {\bibfnamefont {M.}~\bibnamefont {Hermele}},\
  and\ \bibinfo {author} {\bibfnamefont {R.}~\bibnamefont {Nandkishore}},\
  }\href {https://doi.org/10.1103/PhysRevB.101.174204} {\bibfield  {journal}
  {\bibinfo  {journal} {Phys. Rev. B}\ }\textbf {\bibinfo {volume} {101}},\
  \bibinfo {pages} {174204} (\bibinfo {year} {2020})}\BibitemShut {NoStop}%
\bibitem [{\citenamefont {Moudgalya}\ and\ \citenamefont
  {Motrunich}(2022)}]{MoudgalyaMotrunich2022}%
  \BibitemOpen
  \bibfield  {author} {\bibinfo {author} {\bibfnamefont {S.}~\bibnamefont
  {Moudgalya}}\ and\ \bibinfo {author} {\bibfnamefont {O.~I.}\ \bibnamefont
  {Motrunich}},\ }\href {https://doi.org/10.1103/PhysRevX.12.011050} {\bibfield
   {journal} {\bibinfo  {journal} {Physical Review X}\ }\textbf {\bibinfo
  {volume} {12}},\ \bibinfo {pages} {011050} (\bibinfo {year}
  {2022})}\BibitemShut {NoStop}%
\bibitem [{\citenamefont {Moudgalya}\ \emph {et~al.}(2022)\citenamefont
  {Moudgalya}, \citenamefont {Bernevig},\ and\ \citenamefont
  {Regnault}}]{Moudgalya2022Review}%
  \BibitemOpen
  \bibfield  {author} {\bibinfo {author} {\bibfnamefont {S.}~\bibnamefont
  {Moudgalya}}, \bibinfo {author} {\bibfnamefont {B.~A.}\ \bibnamefont
  {Bernevig}},\ and\ \bibinfo {author} {\bibfnamefont {N.}~\bibnamefont
  {Regnault}},\ }\href {https://doi.org/10.1088/1361-6633/ac73a0} {\bibfield
  {journal} {\bibinfo  {journal} {Rep. Prog. Phys.}\ }\textbf {\bibinfo
  {volume} {85}},\ \bibinfo {pages} {086501} (\bibinfo {year}
  {2022})}\BibitemShut {NoStop}%
\bibitem [{\citenamefont {Banica}(1999)}]{Banica1999Generic}%
  \BibitemOpen
  \bibfield  {author} {\bibinfo {author} {\bibfnamefont {T.}~\bibnamefont
  {Banica}},\ }\href {https://doi.org/10.1007/s002080050315} {\bibfield
  {journal} {\bibinfo  {journal} {Mathematische Annalen}\ }\textbf {\bibinfo
  {volume} {314}},\ \bibinfo {pages} {763} (\bibinfo {year}
  {1999})}\BibitemShut {NoStop}%
\bibitem [{\citenamefont {Atserias}\ \emph {et~al.}(2019)\citenamefont
  {Atserias}, \citenamefont {Man{\v{c}}inska}, \citenamefont {Roberson},
  \citenamefont {{\v{S}}{\'a}mal}, \citenamefont {Severini},\ and\
  \citenamefont {Varvitsiotis}}]{atserias2019quantum}%
  \BibitemOpen
  \bibfield  {author} {\bibinfo {author} {\bibfnamefont {A.}~\bibnamefont
  {Atserias}}, \bibinfo {author} {\bibfnamefont {L.}~\bibnamefont
  {Man{\v{c}}inska}}, \bibinfo {author} {\bibfnamefont {D.~E.}\ \bibnamefont
  {Roberson}}, \bibinfo {author} {\bibfnamefont {R.}~\bibnamefont
  {{\v{S}}{\'a}mal}}, \bibinfo {author} {\bibfnamefont {S.}~\bibnamefont
  {Severini}},\ and\ \bibinfo {author} {\bibfnamefont {A.}~\bibnamefont
  {Varvitsiotis}},\ }\href {https://doi.org/10.1016/j.jctb.2018.11.002}
  {\bibfield  {journal} {\bibinfo  {journal} {Journal of Combinatorial Theory,
  Series B}\ }\textbf {\bibinfo {volume} {136}},\ \bibinfo {pages} {289}
  (\bibinfo {year} {2019})}\BibitemShut {NoStop}%
\bibitem [{\citenamefont {Musto}\ \emph {et~al.}(2018)\citenamefont {Musto},
  \citenamefont {Reutter},\ and\ \citenamefont
  {Verdon}}]{MustoReutterVerdon2018}%
  \BibitemOpen
  \bibfield  {author} {\bibinfo {author} {\bibfnamefont {B.}~\bibnamefont
  {Musto}}, \bibinfo {author} {\bibfnamefont {D.}~\bibnamefont {Reutter}},\
  and\ \bibinfo {author} {\bibfnamefont {D.}~\bibnamefont {Verdon}},\ }\href
  {https://doi.org/10.1063/1.5020566} {\bibfield  {journal} {\bibinfo
  {journal} {Journal of Mathematical Physics}\ }\textbf {\bibinfo {volume}
  {59}},\ \bibinfo {pages} {081706} (\bibinfo {year} {2018})}\BibitemShut
  {NoStop}%
\bibitem [{\citenamefont {Lupini}\ \emph {et~al.}(2020)\citenamefont {Lupini},
  \citenamefont {Man{\v c}inska},\ and\ \citenamefont {Roberson}}]{Lupini20}%
  \BibitemOpen
  \bibfield  {author} {\bibinfo {author} {\bibfnamefont {M.}~\bibnamefont
  {Lupini}}, \bibinfo {author} {\bibfnamefont {L.}~\bibnamefont {Man{\v
  c}inska}},\ and\ \bibinfo {author} {\bibfnamefont {D.~E.}\ \bibnamefont
  {Roberson}},\ }\href {https://doi.org/10.1016/j.jfa.2020.108592} {\bibfield
  {journal} {\bibinfo  {journal} {Journal of Functional Analysis}\ }\textbf
  {\bibinfo {volume} {279}},\ \bibinfo {pages} {108592} (\bibinfo {year}
  {2020})}\BibitemShut {NoStop}%
\bibitem [{Note1()}]{Note1}%
  \BibitemOpen
  \bibinfo {note} {This should not be confused with various other uses of the
  term ``quantum symmetry'' in physics.}\BibitemShut {Stop}%
\bibitem [{\citenamefont {Banica}\ and\ \citenamefont
  {Collins}(2008)}]{Banica08}%
  \BibitemOpen
  \bibfield  {author} {\bibinfo {author} {\bibfnamefont {T.}~\bibnamefont
  {Banica}}\ and\ \bibinfo {author} {\bibfnamefont {B.}~\bibnamefont
  {Collins}},\ }\href {https://doi.org/10.1016/j.geomphys.2008.03.002}
  {\bibfield  {journal} {\bibinfo  {journal} {Journal of Geometry and Physics}\
  }\textbf {\bibinfo {volume} {58}},\ \bibinfo {pages} {942} (\bibinfo {year}
  {2008})}\BibitemShut {NoStop}%
\bibitem [{\citenamefont {Chatterjee}\ and\ \citenamefont
  {Tantivasadakarn}()}]{longpaper}%
  \BibitemOpen
  \bibfield  {author} {\bibinfo {author} {\bibfnamefont {A.}~\bibnamefont
  {Chatterjee}}\ and\ \bibinfo {author} {\bibfnamefont {N.}~\bibnamefont
  {Tantivasadakarn}},\ }\href@noop {} {}\bibinfo {note}
  {Forthcoming}\BibitemShut {NoStop}%
\bibitem [{Sho()}]{ShortSupplement}%
  \BibitemOpen
  \href@noop {} {}\bibinfo {note} {See Supplemental Material for a review of
  magic unitaries and the Hopf algebra of $S_Q^+$, explicit matrix elements
  illustrating the mixing of inequivalent $S_4$ multiplets by non-invertible
  symmetries, a proof of the topological nature of the corresponding defects in
  the classical Potts model, and a derivation of Hilbert space fragmentation in
  the $Q$-state Potts chain for $Q\geq 5$ and the $N$-component cubic chain for
  $N\geq 3$.}\BibitemShut {Stop}%
\bibitem [{\citenamefont {Read}\ and\ \citenamefont
  {Saleur}(2007)}]{Read:2007ti}%
  \BibitemOpen
  \bibfield  {author} {\bibinfo {author} {\bibfnamefont {N.}~\bibnamefont
  {Read}}\ and\ \bibinfo {author} {\bibfnamefont {H.}~\bibnamefont {Saleur}},\
  }\href {https://doi.org/10.1016/j.nuclphysb.2007.03.007} {\bibfield
  {journal} {\bibinfo  {journal} {Nucl. Phys. B}\ }\textbf {\bibinfo {volume}
  {777}},\ \bibinfo {pages} {263} (\bibinfo {year} {2007})}\BibitemShut
  {NoStop}%
\bibitem [{\citenamefont {Jacobsen}\ \emph {et~al.}(2023)\citenamefont
  {Jacobsen}, \citenamefont {Ribault},\ and\ \citenamefont
  {Saleur}}]{Jacobsen:2022nxs}%
  \BibitemOpen
  \bibfield  {author} {\bibinfo {author} {\bibfnamefont {J.~L.}\ \bibnamefont
  {Jacobsen}}, \bibinfo {author} {\bibfnamefont {S.}~\bibnamefont {Ribault}},\
  and\ \bibinfo {author} {\bibfnamefont {H.}~\bibnamefont {Saleur}},\ }\href
  {https://doi.org/10.21468/SciPostPhys.14.5.092} {\bibfield  {journal}
  {\bibinfo  {journal} {SciPost Phys.}\ }\textbf {\bibinfo {volume} {14}},\
  \bibinfo {pages} {092} (\bibinfo {year} {2023})}\BibitemShut {NoStop}%
\bibitem [{\citenamefont {Brannan}\ \emph {et~al.}(2020)\citenamefont
  {Brannan}, \citenamefont {Chirvasitu},\ and\ \citenamefont
  {Freslon}}]{BrannanChirvasituFreslon2020TopologicalGeneration}%
  \BibitemOpen
  \bibfield  {author} {\bibinfo {author} {\bibfnamefont {M.}~\bibnamefont
  {Brannan}}, \bibinfo {author} {\bibfnamefont {A.}~\bibnamefont
  {Chirvasitu}},\ and\ \bibinfo {author} {\bibfnamefont {A.}~\bibnamefont
  {Freslon}},\ }\href {https://doi.org/10.1016/j.aim.2020.106982} {\bibfield
  {journal} {\bibinfo  {journal} {Advances in Mathematics}\ }\textbf {\bibinfo
  {volume} {363}},\ \bibinfo {pages} {106982} (\bibinfo {year}
  {2020})}\BibitemShut {NoStop}%
\bibitem [{\citenamefont {Gorbenko}\ \emph
  {et~al.}(2018{\natexlab{a}})\citenamefont {Gorbenko}, \citenamefont
  {Rychkov},\ and\ \citenamefont {Zan}}]{Gorbenko18_1}%
  \BibitemOpen
  \bibfield  {author} {\bibinfo {author} {\bibfnamefont {V.}~\bibnamefont
  {Gorbenko}}, \bibinfo {author} {\bibfnamefont {S.}~\bibnamefont {Rychkov}},\
  and\ \bibinfo {author} {\bibfnamefont {B.}~\bibnamefont {Zan}},\ }\href
  {https://doi.org/10.1007/JHEP10(2018)108} {\bibfield  {journal} {\bibinfo
  {journal} {Journal of High Energy Physics}\ }\textbf {\bibinfo {volume}
  {2018}},\ \bibinfo {pages} {108} (\bibinfo {year}
  {2018}{\natexlab{a}})}\BibitemShut {NoStop}%
\bibitem [{\citenamefont {Gorbenko}\ \emph
  {et~al.}(2018{\natexlab{b}})\citenamefont {Gorbenko}, \citenamefont
  {Rychkov},\ and\ \citenamefont {Zan}}]{Gorbenko18_2}%
  \BibitemOpen
  \bibfield  {author} {\bibinfo {author} {\bibfnamefont {V.}~\bibnamefont
  {Gorbenko}}, \bibinfo {author} {\bibfnamefont {S.}~\bibnamefont {Rychkov}},\
  and\ \bibinfo {author} {\bibfnamefont {B.}~\bibnamefont {Zan}},\ }\href
  {https://doi.org/10.21468/SciPostPhys.5.5.050} {\bibfield  {journal}
  {\bibinfo  {journal} {SciPost Phys.}\ ,\ \bibinfo {pages} {050}} (\bibinfo
  {year} {2018}{\natexlab{b}})}\BibitemShut {NoStop}%
\bibitem [{\citenamefont {Ma}\ and\ \citenamefont {He}(2019)}]{MaHe19}%
  \BibitemOpen
  \bibfield  {author} {\bibinfo {author} {\bibfnamefont {H.}~\bibnamefont
  {Ma}}\ and\ \bibinfo {author} {\bibfnamefont {Y.-C.}\ \bibnamefont {He}},\
  }\href {https://doi.org/10.1103/PhysRevB.99.195130} {\bibfield  {journal}
  {\bibinfo  {journal} {Phys. Rev. B}\ }\textbf {\bibinfo {volume} {99}},\
  \bibinfo {pages} {195130} (\bibinfo {year} {2019})}\BibitemShut {NoStop}%
\bibitem [{\citenamefont {Tang}\ \emph {et~al.}(2024)\citenamefont {Tang},
  \citenamefont {Ma}, \citenamefont {Tang}, \citenamefont {He},\ and\
  \citenamefont {Zhu}}]{Tang:2024blm}%
  \BibitemOpen
  \bibfield  {author} {\bibinfo {author} {\bibfnamefont {Y.}~\bibnamefont
  {Tang}}, \bibinfo {author} {\bibfnamefont {H.}~\bibnamefont {Ma}}, \bibinfo
  {author} {\bibfnamefont {Q.}~\bibnamefont {Tang}}, \bibinfo {author}
  {\bibfnamefont {Y.-C.}\ \bibnamefont {He}},\ and\ \bibinfo {author}
  {\bibfnamefont {W.}~\bibnamefont {Zhu}},\ }\href
  {https://doi.org/10.1103/PhysRevLett.133.076504} {\bibfield  {journal}
  {\bibinfo  {journal} {Phys. Rev. Lett.}\ }\textbf {\bibinfo {volume} {133}},\
  \bibinfo {pages} {076504} (\bibinfo {year} {2024})}\BibitemShut {NoStop}%
\bibitem [{\citenamefont {Balasubramanian}\ \emph {et~al.}(2024)\citenamefont
  {Balasubramanian}, \citenamefont {Gopalakrishnan}, \citenamefont
  {Khudorozhkov},\ and\ \citenamefont {Lake}}]{GlassyWords2024}%
  \BibitemOpen
  \bibfield  {author} {\bibinfo {author} {\bibfnamefont {S.}~\bibnamefont
  {Balasubramanian}}, \bibinfo {author} {\bibfnamefont {S.}~\bibnamefont
  {Gopalakrishnan}}, \bibinfo {author} {\bibfnamefont {A.}~\bibnamefont
  {Khudorozhkov}},\ and\ \bibinfo {author} {\bibfnamefont {E.}~\bibnamefont
  {Lake}},\ }\href {https://doi.org/10.1103/PhysRevX.14.021034} {\bibfield
  {journal} {\bibinfo  {journal} {Physical Review X}\ }\textbf {\bibinfo
  {volume} {14}},\ \bibinfo {pages} {021034} (\bibinfo {year}
  {2024})}\BibitemShut {NoStop}%
\bibitem [{\citenamefont {Khudorozhkov}\ \emph {et~al.}(2025)\citenamefont
  {Khudorozhkov}, \citenamefont {Stahl}, \citenamefont {Hart},\ and\
  \citenamefont {Nandkishore}}]{Khudorozhkov2025GroupValuedLoops}%
  \BibitemOpen
  \bibfield  {author} {\bibinfo {author} {\bibfnamefont {A.}~\bibnamefont
  {Khudorozhkov}}, \bibinfo {author} {\bibfnamefont {C.}~\bibnamefont {Stahl}},
  \bibinfo {author} {\bibfnamefont {O.}~\bibnamefont {Hart}},\ and\ \bibinfo
  {author} {\bibfnamefont {R.}~\bibnamefont {Nandkishore}},\ }\href
  {https://doi.org/10.1103/PhysRevB.111.024310} {\bibfield  {journal} {\bibinfo
   {journal} {Physical Review B}\ }\textbf {\bibinfo {volume} {111}},\ \bibinfo
  {pages} {024310} (\bibinfo {year} {2025})}\BibitemShut {NoStop}%
\bibitem [{Note2()}]{Note2}%
  \BibitemOpen
  \bibinfo {note} {More generally, they are projectors into conjugacy classes
  when they are larger than one dimension}\BibitemShut {NoStop}%
\bibitem [{\citenamefont {Budde}\ \emph {et~al.}(2026)\citenamefont {Budde},
  \citenamefont {Krist{\ifmmode \acute{c}\else \'{c}\fi{}}~Marinkovi{\ifmmode
  \acute{c}\else \'{c}\fi{}}},\ and\ \citenamefont {Pinto~Barros}}]{Budde26}%
  \BibitemOpen
  \bibfield  {author} {\bibinfo {author} {\bibfnamefont {T.}~\bibnamefont
  {Budde}}, \bibinfo {author} {\bibfnamefont {M.}~\bibnamefont {Krist{\ifmmode
  \acute{c}\else \'{c}\fi{}}~Marinkovi{\ifmmode \acute{c}\else \'{c}\fi{}}}},\
  and\ \bibinfo {author} {\bibfnamefont {J.~C.}\ \bibnamefont {Pinto~Barros}},\
  }\href {https://doi.org/10.1103/9h5h-cglm} {\bibfield  {journal} {\bibinfo
  {journal} {Phys. Rev. Lett.}\ }\textbf {\bibinfo {volume} {137}},\ \bibinfo
  {pages} {200402} (\bibinfo {year} {2026})}\BibitemShut {NoStop}%
\bibitem [{Note3()}]{Note3}%
  \BibitemOpen
  \bibinfo {note} {The hyperoctahedral group ${H_N = \protect \mathbb
  {Z}_2^{N}\rtimes S_N}$ coincides with the dihedral group $D_8$ with 8
  elements for ${N=2}$.}\BibitemShut {Stop}%
\bibitem [{\citenamefont {Banica}\ \emph
  {et~al.}(2007{\natexlab{b}})\citenamefont {Banica}, \citenamefont {Bichon},\
  and\ \citenamefont {Collins}}]{BanicaBichonCollins2007Hyperoctahedral}%
  \BibitemOpen
  \bibfield  {author} {\bibinfo {author} {\bibfnamefont {T.}~\bibnamefont
  {Banica}}, \bibinfo {author} {\bibfnamefont {J.}~\bibnamefont {Bichon}},\
  and\ \bibinfo {author} {\bibfnamefont {B.}~\bibnamefont {Collins}},\
  }\href@noop {} {\bibfield  {journal} {\bibinfo  {journal} {Journal of the
  Ramanujan Mathematical Society}\ }\textbf {\bibinfo {volume} {22}},\ \bibinfo
  {pages} {345} (\bibinfo {year} {2007}{\natexlab{b}})},\ \Eprint
  {https://arxiv.org/abs/math/0701859} {arXiv:math/0701859 [math.RT]}
  \BibitemShut {NoStop}%
\bibitem [{\citenamefont {Kohmoto}\ \emph {et~al.}(1981)\citenamefont
  {Kohmoto}, \citenamefont {den Nijs},\ and\ \citenamefont
  {Kadanoff}}]{kohmoto1981hamiltonian}%
  \BibitemOpen
  \bibfield  {author} {\bibinfo {author} {\bibfnamefont {M.}~\bibnamefont
  {Kohmoto}}, \bibinfo {author} {\bibfnamefont {M.}~\bibnamefont {den Nijs}},\
  and\ \bibinfo {author} {\bibfnamefont {L.~P.}\ \bibnamefont {Kadanoff}},\
  }\href {https://doi.org/10.1103/PhysRevB.24.5229} {\bibfield  {journal}
  {\bibinfo  {journal} {Physical Review B}\ }\textbf {\bibinfo {volume} {24}},\
  \bibinfo {pages} {5229} (\bibinfo {year} {1981})}\BibitemShut {NoStop}%
\bibitem [{Note4()}]{Note4}%
  \BibitemOpen
  \bibinfo {note} {A reparameterization of the same family of Ashkin--Teller
  Hamiltonians can be obtained from the complementary graph, $2K_2$, which is
  the graph on $4$ vertices with two disjoint edges. Its adjacency matrix is
  ${A(K_4)-A=\sigma ^x\tau ^x}$. The two graphs have the same classical and
  quantum automorphism groups by construction.}\BibitemShut {Stop}%
\bibitem [{\citenamefont {Eck}\ and\ \citenamefont
  {Fendley}(2023)}]{Eck:2023fqo}%
  \BibitemOpen
  \bibfield  {author} {\bibinfo {author} {\bibfnamefont {L.}~\bibnamefont
  {Eck}}\ and\ \bibinfo {author} {\bibfnamefont {P.}~\bibnamefont {Fendley}},\
  }\href {https://doi.org/10.1103/PhysRevB.108.125135} {\bibfield  {journal}
  {\bibinfo  {journal} {Phys. Rev. B}\ }\textbf {\bibinfo {volume} {108}},\
  \bibinfo {pages} {125135} (\bibinfo {year} {2023})}\BibitemShut {NoStop}%
\bibitem [{\citenamefont {Igl{\'o}i}(1986)}]{Igloi1986Cubic}%
  \BibitemOpen
  \bibfield  {author} {\bibinfo {author} {\bibfnamefont {F.}~\bibnamefont
  {Igl{\'o}i}},\ }\href {https://doi.org/10.1088/0305-4470/19/4/017} {\bibfield
   {journal} {\bibinfo  {journal} {Journal of Physics A: Mathematical and
  General}\ }\textbf {\bibinfo {volume} {19}},\ \bibinfo {pages} {563}
  (\bibinfo {year} {1986})}\BibitemShut {NoStop}%
\bibitem [{\citenamefont {Ostrovsky{\u\i}}\ and\ \citenamefont
  {Samo{\u\i}lenko}(1999)}]{OstrovskyiSamoilenko1999}%
  \BibitemOpen
  \bibfield  {author} {\bibinfo {author} {\bibfnamefont {V.~L.}\ \bibnamefont
  {Ostrovsky{\u\i}}}\ and\ \bibinfo {author} {\bibfnamefont {Y.~S.}\
  \bibnamefont {Samo{\u\i}lenko}},\ }\href@noop {} {\emph {\bibinfo {title}
  {Introduction to the Theory of Representations of Finitely Presented
  {$*$}-Algebras. {I}. Representations by Bounded Operators}}},\ \bibinfo
  {series} {Reviews in Mathematics and Mathematical Physics}, Vol.~\bibinfo
  {volume} {11}\ (\bibinfo  {publisher} {Harwood Academic Publishers},\
  \bibinfo {address} {Amsterdam},\ \bibinfo {year} {1999})\ pp.\ \bibinfo
  {pages} {iv+261}\BibitemShut {NoStop}%
\bibitem [{\citenamefont {Inamura}(2026)}]{Inamura:2026hif}%
  \BibitemOpen
  \bibfield  {author} {\bibinfo {author} {\bibfnamefont {K.}~\bibnamefont
  {Inamura}},\ }\href {https://doi.org/10.21468/scipostphys.21.4.088}
  {\bibfield  {journal} {\bibinfo  {journal} {SciPost Phys.}\ }\textbf
  {\bibinfo {volume} {21}},\ \bibinfo {pages} {088} (\bibinfo {year}
  {2026})}\BibitemShut {NoStop}%
\bibitem [{\citenamefont {Seifnashri}\ and\ \citenamefont
  {Shao}(2026)}]{Seifnashri:2026xoq}%
  \BibitemOpen
  \bibfield  {author} {\bibinfo {author} {\bibfnamefont {S.}~\bibnamefont
  {Seifnashri}}\ and\ \bibinfo {author} {\bibfnamefont {S.-H.}\ \bibnamefont
  {Shao}},\ }\href {https://doi.org/10.48550/arXiv.2611.22928} {\bibinfo
  {title} {{Non-Invertible Quantum Cellular Automata I: Microscopic Definition
  of Non-Invertible Symmetries}}} (\bibinfo {year} {2026})\BibitemShut
  {NoStop}%
\bibitem [{\citenamefont {Gromada}(2022)}]{Gromada22}%
  \BibitemOpen
  \bibfield  {author} {\bibinfo {author} {\bibfnamefont {D.}~\bibnamefont
  {Gromada}},\ }\href {https://doi.org/10.5802/crmath.353} {\bibfield
  {journal} {\bibinfo  {journal} {Comptes Rendus. Math\'ematique}\ }\textbf
  {\bibinfo {volume} {360}},\ \bibinfo {pages} {899} (\bibinfo {year}
  {2022})}\BibitemShut {NoStop}%
\bibitem [{\citenamefont {Affleck}(1990)}]{affleck1990exact}%
  \BibitemOpen
  \bibfield  {author} {\bibinfo {author} {\bibfnamefont {I.}~\bibnamefont
  {Affleck}},\ }\href {https://doi.org/10.1088/0953-8984/2/2/016} {\bibfield
  {journal} {\bibinfo  {journal} {Journal of Physics: Condensed Matter}\
  }\textbf {\bibinfo {volume} {2}},\ \bibinfo {pages} {405} (\bibinfo {year}
  {1990})}\BibitemShut {NoStop}%
\bibitem [{\citenamefont {Zhou}\ \emph {et~al.}(2026)\citenamefont {Zhou},
  \citenamefont {Yang},\ and\ \citenamefont {Chen}}]{ZhouYangChen2026}%
  \BibitemOpen
  \bibfield  {author} {\bibinfo {author} {\bibfnamefont {Z.}~\bibnamefont
  {Zhou}}, \bibinfo {author} {\bibfnamefont {T.-H.}\ \bibnamefont {Yang}},\
  and\ \bibinfo {author} {\bibfnamefont {B.-T.}\ \bibnamefont {Chen}},\ }\href
  {https://doi.org/10.48550/arXiv.2604.05218} {\bibinfo {title} {Quantum
  {Hilbert} space fragmentation and entangled frozen states}} (\bibinfo {year}
  {2026})\BibitemShut {NoStop}%
\bibitem [{\citenamefont {Li}\ \emph {et~al.}(2023)\citenamefont {Li},
  \citenamefont {Sala},\ and\ \citenamefont {Pollmann}}]{LiSalaPollmann2023}%
  \BibitemOpen
  \bibfield  {author} {\bibinfo {author} {\bibfnamefont {Y.}~\bibnamefont
  {Li}}, \bibinfo {author} {\bibfnamefont {P.}~\bibnamefont {Sala}},\ and\
  \bibinfo {author} {\bibfnamefont {F.}~\bibnamefont {Pollmann}},\ }\href
  {https://doi.org/10.1103/PhysRevResearch.5.043239} {\bibfield  {journal}
  {\bibinfo  {journal} {Phys. Rev. Research}\ }\textbf {\bibinfo {volume}
  {5}},\ \bibinfo {pages} {043239} (\bibinfo {year} {2023})}\BibitemShut
  {NoStop}%
\bibitem [{\citenamefont {Klocke}\ \emph {et~al.}(2024)\citenamefont {Klocke},
  \citenamefont {Moore},\ and\ \citenamefont
  {Buchhold}}]{KlockeMooreBuchhold2024}%
  \BibitemOpen
  \bibfield  {author} {\bibinfo {author} {\bibfnamefont {K.}~\bibnamefont
  {Klocke}}, \bibinfo {author} {\bibfnamefont {J.~E.}\ \bibnamefont {Moore}},\
  and\ \bibinfo {author} {\bibfnamefont {M.}~\bibnamefont {Buchhold}},\ }\href
  {https://doi.org/10.1103/PhysRevLett.133.070401} {\bibfield  {journal}
  {\bibinfo  {journal} {Phys. Rev. Lett.}\ }\textbf {\bibinfo {volume} {133}},\
  \bibinfo {pages} {070401} (\bibinfo {year} {2024})}\BibitemShut {NoStop}%
\bibitem [{\citenamefont {Eck}\ and\ \citenamefont
  {Fendley}(2026)}]{eck2026field}%
  \BibitemOpen
  \bibfield  {author} {\bibinfo {author} {\bibfnamefont {L.}~\bibnamefont
  {Eck}}\ and\ \bibinfo {author} {\bibfnamefont {P.}~\bibnamefont {Fendley}},\
  }\href {https://doi.org/10.48550/arXiv.2611.26610} {\bibinfo {title} {{Field
  theory and the biquadratic spin-1 chain}}} (\bibinfo {year}
  {2026})\BibitemShut {NoStop}%
\bibitem [{Note5()}]{Note5}%
  \BibitemOpen
  \bibinfo {note} {Note that repeated indices are not summed over.}\BibitemShut
  {Stop}%
\bibitem [{\citenamefont {Banica}\ and\ \citenamefont
  {Bichon}(2009)}]{BanicaBichon2009FourPoints}%
  \BibitemOpen
  \bibfield  {author} {\bibinfo {author} {\bibfnamefont {T.}~\bibnamefont
  {Banica}}\ and\ \bibinfo {author} {\bibfnamefont {J.}~\bibnamefont
  {Bichon}},\ }\href {https://doi.org/10.1515/CRELLE.2009.003} {\bibfield
  {journal} {\bibinfo  {journal} {Journal f{\"u}r die reine und angewandte
  Mathematik}\ }\textbf {\bibinfo {volume} {626}},\ \bibinfo {pages} {75}
  (\bibinfo {year} {2009})}\BibitemShut {NoStop}%
\bibitem [{\citenamefont {Franz}\ \emph {et~al.}(2017)\citenamefont {Franz},
  \citenamefont {Skalski},\ and\ \citenamefont {Sołtan}}]{Franz_2017}%
  \BibitemOpen
  \bibfield  {author} {\bibinfo {author} {\bibfnamefont {U.}~\bibnamefont
  {Franz}}, \bibinfo {author} {\bibfnamefont {A.}~\bibnamefont {Skalski}},\
  and\ \bibinfo {author} {\bibfnamefont {P.~M.}\ \bibnamefont {Sołtan}},\
  }\href {https://doi.org/10.4064/bc111-0-1} {\bibfield  {journal} {\bibinfo
  {journal} {Banach Center Publications}\ }\textbf {\bibinfo {volume} {111}},\
  \bibinfo {pages} {9} (\bibinfo {year} {2017})}\BibitemShut {NoStop}%
\bibitem [{Note6()}]{Note6}%
  \BibitemOpen
  \bibinfo {note} {This is also denoted $ {\protect \cal A} (S_Q^+)$, $
  {\protect \cal O} (S_Q^+)$, or $\protect \mathbb {C}[S_Q^+]$ in the
  literature.}\BibitemShut {Stop}%
\bibitem [{\citenamefont {Neshveyev}\ and\ \citenamefont
  {Tuset}(2013)}]{NeshveyevTuset2013}%
  \BibitemOpen
  \bibfield  {author} {\bibinfo {author} {\bibfnamefont {S.}~\bibnamefont
  {Neshveyev}}\ and\ \bibinfo {author} {\bibfnamefont {L.}~\bibnamefont
  {Tuset}},\ }\href@noop {} {\emph {\bibinfo {title} {Compact Quantum Groups
  and Their Representation Categories}}},\ \bibinfo {series} {Cours
  Sp{\'e}cialis{\'e}s}, Vol.~\bibinfo {volume} {20}\ (\bibinfo  {publisher}
  {Soci{\'e}t{\'e} Math{\'e}matique de France},\ \bibinfo {address} {Paris},\
  \bibinfo {year} {2013})\BibitemShut {NoStop}%
\bibitem [{Note7()}]{Note7}%
  \BibitemOpen
  \bibinfo {note} {Throughout this subsection, all representations of $
  {\protect \cal A} _Q$ are assumed to be finite-dimensional, unital
  $*$-representations.}\BibitemShut {Stop}%
\bibitem [{\citenamefont {Etingof}\ \emph {et~al.}(2011)\citenamefont
  {Etingof}, \citenamefont {Golberg}, \citenamefont {Hensel}, \citenamefont
  {Liu}, \citenamefont {Schwendner}, \citenamefont {Vaintrob},\ and\
  \citenamefont {Yudovina}}]{EtingofEtAl2011}%
  \BibitemOpen
  \bibfield  {author} {\bibinfo {author} {\bibfnamefont {P.}~\bibnamefont
  {Etingof}}, \bibinfo {author} {\bibfnamefont {O.}~\bibnamefont {Golberg}},
  \bibinfo {author} {\bibfnamefont {S.}~\bibnamefont {Hensel}}, \bibinfo
  {author} {\bibfnamefont {T.}~\bibnamefont {Liu}}, \bibinfo {author}
  {\bibfnamefont {A.}~\bibnamefont {Schwendner}}, \bibinfo {author}
  {\bibfnamefont {D.}~\bibnamefont {Vaintrob}},\ and\ \bibinfo {author}
  {\bibfnamefont {E.}~\bibnamefont {Yudovina}},\ }\href
  {https://doi.org/10.1090/stml/059} {\emph {\bibinfo {title} {Introduction to
  Representation Theory}}},\ \bibinfo {series} {Student Mathematical Library},
  Vol.~\bibinfo {volume} {59}\ (\bibinfo  {publisher} {American Mathematical
  Society},\ \bibinfo {address} {Providence, RI},\ \bibinfo {year}
  {2011})\BibitemShut {NoStop}%
\bibitem [{\citenamefont {Cirac}\ \emph {et~al.}(2021)\citenamefont {Cirac},
  \citenamefont {Perez-Garcia}, \citenamefont {Schuch},\ and\ \citenamefont
  {Verstraete}}]{Cirac:2020obd}%
  \BibitemOpen
  \bibfield  {author} {\bibinfo {author} {\bibfnamefont {J.~I.}\ \bibnamefont
  {Cirac}}, \bibinfo {author} {\bibfnamefont {D.}~\bibnamefont {Perez-Garcia}},
  \bibinfo {author} {\bibfnamefont {N.}~\bibnamefont {Schuch}},\ and\ \bibinfo
  {author} {\bibfnamefont {F.}~\bibnamefont {Verstraete}},\ }\href
  {https://doi.org/10.1103/RevModPhys.93.045003} {\bibfield  {journal}
  {\bibinfo  {journal} {Rev. Mod. Phys.}\ }\textbf {\bibinfo {volume} {93}},\
  \bibinfo {pages} {045003} (\bibinfo {year} {2021})}\BibitemShut {NoStop}%
\bibitem [{Note8()}]{Note8}%
  \BibitemOpen
  \bibinfo {note} {The blocked tensor $(\protect \mathbb P^\pi
  _{n_1m_1}\protect \cdots \protect \mathbb P^\pi _{n_\ell m_\ell })_{v_L w_R}$
  defines a linear map from virtual matrices ${X\in {\protect \rm End}(V_\pi
  )}$ to physical operators by ${\Gamma _\ell (X) =\DOTSB \sum@ \slimits@
  _{\protect \boldsymbol n,\protect \boldsymbol m} {\protect \rm Tr}_{V_\pi }
  \left ( X \protect \mathbb P^\pi _{n_1m_1}\protect \cdots \protect \mathbb
  P^\pi _{n_\ell m_\ell } \right )\left |\protect \boldsymbol n\right \rangle
  \protect \hspace {-4.25pt}\left \langle \protect \boldsymbol m\right |}$. If
  ${\Gamma _\ell (X)=0}$, every coefficient in the sum must vanish. By \protect
  \cref {eq:MPO-blocked-injectivity}, this implies ${{\protect \rm Tr}_{V_\pi
  }(XY)=0}$ for every ${Y\in {\protect \rm End}(V_\pi )}$. Taking ${Y=X^\dagger
  }$ gives ${{\protect \rm Tr}_{V_\pi }(XX^\dagger )=0}$, hence ${X=0}$. Thus,
  ${\ker \Gamma _\ell =0}$, so the $\ell $-fold blocked MPO tensor is
  injective.}\BibitemShut {Stop}%
\bibitem [{Note9()}]{Note9}%
  \BibitemOpen
  \bibinfo {note} {Take ${L=2\ell }$ and cut the chain into two arcs of $\ell $
  sites each. Since the $\ell $-fold blocked tensor is injective, the $D_\pi
  ^2$ operators on each arc given by the entries of the blocked tensor are
  linearly independent, so $O_{\protect \mathbb P^\pi }^{(2\ell )}$ has
  operator Schmidt rank $D_\pi ^2$ across this cut. A periodic MPO of bond
  dimension $D$ has rank at most $D^2$ across the same cut, hence ${D\geq D_\pi
  }$.}\BibitemShut {Stop}%
\bibitem [{Note10()}]{Note10}%
  \BibitemOpen
  \bibinfo {note} {See e.g.~Refs.~\cite
  {Tantivasadakarn:2025txn,Inamura:2026hif,Seifnashri:2026xoq} for recent
  progress on axiomatic treatment of generalized symmetries in quantum lattice
  models.}\BibitemShut {Stop}%
\bibitem [{\citenamefont {Dyer}(1980)}]{Dyer1980Conjugacy}%
  \BibitemOpen
  \bibfield  {author} {\bibinfo {author} {\bibfnamefont {J.~L.}\ \bibnamefont
  {Dyer}},\ }\href {https://doi.org/10.1017/S1446788700020917} {\bibfield
  {journal} {\bibinfo  {journal} {J. Austral. Math. Soc. Ser. A}\ }\textbf
  {\bibinfo {volume} {29}},\ \bibinfo {pages} {35} (\bibinfo {year}
  {1980})}\BibitemShut {NoStop}%
\bibitem [{\citenamefont {Kim}\ \emph {et~al.}(1975)\citenamefont {Kim},
  \citenamefont {Levy},\ and\ \citenamefont {Uffer}}]{KimLevyUffer1975}%
  \BibitemOpen
  \bibfield  {author} {\bibinfo {author} {\bibfnamefont {D.}~\bibnamefont
  {Kim}}, \bibinfo {author} {\bibfnamefont {P.~M.}\ \bibnamefont {Levy}},\ and\
  \bibinfo {author} {\bibfnamefont {L.~F.}\ \bibnamefont {Uffer}},\ }\href
  {https://doi.org/10.1103/PhysRevB.12.989} {\bibfield  {journal} {\bibinfo
  {journal} {Phys. Rev. B}\ }\textbf {\bibinfo {volume} {12}},\ \bibinfo
  {pages} {989} (\bibinfo {year} {1975})}\BibitemShut {NoStop}%
\bibitem [{\citenamefont {Kim}\ and\ \citenamefont {Levy}(1975)}]{KimLevy1975}%
  \BibitemOpen
  \bibfield  {author} {\bibinfo {author} {\bibfnamefont {D.}~\bibnamefont
  {Kim}}\ and\ \bibinfo {author} {\bibfnamefont {P.~M.}\ \bibnamefont {Levy}},\
  }\href {https://doi.org/10.1103/PhysRevB.12.5105} {\bibfield  {journal}
  {\bibinfo  {journal} {Phys. Rev. B}\ }\textbf {\bibinfo {volume} {12}},\
  \bibinfo {pages} {5105} (\bibinfo {year} {1975})}\BibitemShut {NoStop}%
\bibitem [{\citenamefont {Caha}\ and\ \citenamefont
  {Nagaj}(2018)}]{caha2018pair}%
  \BibitemOpen
  \bibfield  {author} {\bibinfo {author} {\bibfnamefont {L.}~\bibnamefont
  {Caha}}\ and\ \bibinfo {author} {\bibfnamefont {D.}~\bibnamefont {Nagaj}},\
  }\href {https://doi.org/10.48550/arXiv.1805.07168} {\bibinfo {title} {The
  pair-flip model: a very entangled translationally invariant spin chain}}
  (\bibinfo {year} {2018})\BibitemShut {NoStop}%
\bibitem [{\citenamefont {Stahl}\ \emph {et~al.}(2025)\citenamefont {Stahl},
  \citenamefont {Hart}, \citenamefont {Khudorozhkov},\ and\ \citenamefont
  {Nandkishore}}]{Stahl25}%
  \BibitemOpen
  \bibfield  {author} {\bibinfo {author} {\bibfnamefont {C.}~\bibnamefont
  {Stahl}}, \bibinfo {author} {\bibfnamefont {O.}~\bibnamefont {Hart}},
  \bibinfo {author} {\bibfnamefont {A.}~\bibnamefont {Khudorozhkov}},\ and\
  \bibinfo {author} {\bibfnamefont {R.}~\bibnamefont {Nandkishore}},\ }\href
  {https://doi.org/10.1103/gp2w-mlkk} {\bibfield  {journal} {\bibinfo
  {journal} {Phys. Rev. B}\ }\textbf {\bibinfo {volume} {112}},\ \bibinfo
  {pages} {104316} (\bibinfo {year} {2025})}\BibitemShut {NoStop}%
\end{thebibliography}%
\let\addtocontents\savedaddtocontents

% ========================== END MATTER ==========================
\onecolumngrid
\vspace{2em}
\begin{center}\large \textbf{End Matter}\end{center}
\twocolumngrid

We provide two generalizations of the Potts model with non-invertible symmetries. The first is a construction that replaces the completely connected graph in the Potts model to an arbitrary connected graph $\sG$ with $\Qut(\sG)$ symmetry. The second replaces quantum permutation groups to free unitary quantum groups on an SU($Q$) spin chain.

\textit{Graph distance-based Hamiltonians.---}
We can construct a family of Hamiltonians for any graph based on graph distance, generalizing the discussion in the main text. Here, we assume the graph is connected. For a disconnected graph, we use instead its complement, which is connected.

For two vertices $a,b$, their graph distance $d_{\sG}(a,b)$ is the length of the shortest sequence of edges connecting them. The diameter of a graph is $D = \max_{a,b} d_{\sG}(a,b)$.
Let us consider such a graph $\sG$ on $Q$ vertices and define the distance matrices $A^{(r)}$, which connect vertices that are distance $r$ apart: ${A^{(r)}_{ab}=\delta_{d_{\sG}(a,b),r}}$. This plays the role of the transverse field. Note that they satisfy $A^{(0)} = \one_Q $, $A^{(1)}=A$, and $\sum_{r=0}^D A^{(r)} = \sJ_Q$.

We may similarly use the graph distance to define the interaction terms 
${\mathsf{\Pi}^{(r)} \ket{n,n'}=A^{(r)}_{nn'}\ket{n,n'}}$. They satisfy the relations
${\mathsf{\Pi}^{(0)}=\sE}$, ${\sum_{r=0}^D \mathsf{\Pi}^{(r)} = \one_{Q^2}}$, and ${\sE^A=\one_{Q^2}-\mathsf{\Pi}^{(1)} =\sE + \sum_{r=2}^D\mathsf{\Pi}^{(r)}} $. 
Assigning a coupling strength for each distance, we have a family of nearest-neighbor interacting Hamiltonians
\begin{equation}
 \sH_{\sG}=-\sum_j\left[
 \sum_{r=1}^D \lambda_{j}^{(r)} A^{(r)}_j+
 \sum_{r=0}^D \kappa^{(r)}_{j}(\mathsf{\Pi}^{(r)})_{j,j+1}\right].
 \label{eq:graph-distance}
\end{equation}
An important property of quantum automorphisms is that they also preserve graph distance~\cite{Lupini20}, which means that $[\PP, A^{(r)} \otimes \one_V]=0$. In particular, one can show that $\Qut(\sG)$ MPOs commute with each term separately.

For the complete graph $K_Q$, which has $D=1$, we recover the Potts Hamiltonian \eqref{eq:potts-short} by taking ${\lambda^{(1)}_{j}=h_j/Q}$ and ${\kappa^{(r)}_{j}=J_j\delta_{r,0}}$. 
For $C_4$, which has ${D=2}$, the two hopping amplitudes and two independent bond energies translate to the four couplings in \cref{eq:AT-short}.
For the $N$-dimensional hypercube $Q_N$, the $Q=2^N$ vertices label configurations of $N$ Ising spins.
Its adjacency matrix is given by ${A = \sum_{a=1}^{N} \sigma^x_{a}}$.
The Hamiltonian \eqref{eq:graph-distance} in this case describes $N$ coupled Ising chains. Independent global spin flips and permutations of the chains realize ${\Aut(Q_N)\cong(\ZZ_2)^N\rtimes S_N=H_N}$. The MPO symmetries are described by ${\Qut(Q_N)\cong {\rm O}_{-1}(N)}$~\cite{BanicaBichonCollins2007Hyperoctahedral}.

\textit{Unitary groups and alternating SU($Q$) spin chains.---}
The construction of quantum permutations admits a generalization from permutation to complex unitary matrices. The rows and columns of a matrix ${u\in {\rm U}(Q)}$ are orthonormal. These ``classical'' unitaries can be made ``quantum'' by upgrading the $\CC$-valued entries $u_{ab}$ to matrices $\mathbb M_{ab}$ acting on a virtual space $V$. 
The generalized counterpart of the orthonormality of rows and columns takes the form,
\ie
\sum_k\mathbb M_{nk}(\mathbb M_{mk})^\dagger
&=\sum_k(\mathbb M_{kn})^\dagger\mathbb M_{km}=\delta_{nm}\mathbf1_V\\
\sum_k(\mathbb M_{nk})^\dagger\mathbb M_{mk}
&=\sum_k\mathbb M_{kn}(\mathbb M_{km})^\dagger
=\delta_{nm}\mathbf1_V.
\fe
 These are the defining relations of the free unitary quantum group ${\rm U}_Q^+$. The matrices ${\MM = (\MM_{nm})}$ and ${\overline{\MM} = ({\MM}_{nm})^\dagger}$ are both unitary.

On a periodic chain of $2L$ sites, with the tensors alternating between $\MM$ and $\overline{\MM}$ on odd and even sites, respectively, we can construct an MPO,
\ie \label{eq:UQ+:MPO}
O_{\MM}
=\operatorname{Tr}_V \left(
\MM_1\overline{\MM}_2
\cdots
\MM_{2L-1}\overline{\MM}_{2L}
\right).
\fe
For ${\dim V=1}$, this reduces to the ordinary ${\rm U}(Q)$ rotation, $(u\otimes\bar u)^{\otimes L}$. Since the center of $\SU(Q)$ acts trivially in such an alternating representation, the faithful global symmetry generated by the $(u\otimes\bar u)^{\otimes L}$ operators forms the group ${\PSU(Q)\cong \SU(Q)/\ZZ_Q}$. Noncommuting auxiliary matrices extend the invertible symmetries to those coming from the projective quantum group ${\rm PU}_Q^+$, which is nonclassical for $Q \ge 3$~\cite{Gromada22}.

A Hamiltonian that commutes with both the invertible $\PSU(Q)$ and the more general non-invertible symmetries \eqref{eq:UQ+:MPO} is an alternating antiferromagnetic $\SU(Q)$ spin chain~\cite{affleck1990exact}. The odd and even sites carry $Q$-dimensional fundamental and anti-fundamental representations. 
Defining $t^\mu$, ${\mu=1,\ldots,Q^2-1}$, as the $\su(Q)$ generators in the fundamental, normalized by ${\Tr(t^\mu t^\nu)=\delta^{\mu\nu}/2}$. Then, ${\bar t^\mu=-(t^\mu)^{\mathsf T}}$ are the antifundamental generators. 
The Hamiltonian is given by
\ie
\sH_{\PSU(Q)}
={}&\sum_{j=1}^{L}\sum_{\mu=1}^{Q^2-1}
\left[
h_jt^\mu_{2j-1}\bar t^\mu_{2j}
+J_j\bar t^\mu_{2j}t^\mu_{2j+1}
\right]
\fe
The ordinary $\SU(Q)$ invertible symmetry is generated by
\ie
T^\mu=\sum_{j=1}^{L}
\left(t^\mu_{2j-1}+\bar t^\mu_{2j}\right),
\quad [\sH_{\PSU(Q)},T^\mu]=0 \, .
\fe
The Hamiltonian can also be expressed in terms of singlet projectors up to a constant
\ie
\sH_{\PSU(Q)}
&=-\frac{Q}{2}\sum_{j=1}^{L}
\left[h_j\Pi_{2j-1,2j}+J_j\Pi_{2j,2j+1}\right],\\
\Pi&=|\Omega_Q\rangle\langle\Omega_Q|,
\qquad
|\Omega_Q\rangle=\frac1{\sqrt Q}\sum_{n=0}^{Q-1}|nn\rangle \,.
\fe
The equivalence follows from the $\SU(Q)$ Fierz identity,
${\Pi = \frac1{Q^2} \one -\frac2Q \sum_\mu t^\mu\otimes\bar t^\mu}$.

Note that the rescaled projectors satisfy the Temperley--Lieb relations with loop weight $Q$. The enlarged commutant for $Q\ge 3$ has been observed in Ref.~\cite{Read:2007ti} and quantum fragmentation was identified in Refs.~\cite{MoudgalyaMotrunich2022,ZhouYangChen2026}, as well as in dissipative and measurement analogues of the Temperley-Lieb model~\cite{LiSalaPollmann2023,KlockeMooreBuchhold2024}.
$Q=2$ is the usual Heisenberg chain with SU$(2)$ symmetry and no additional non-invertible symmetries.  The new non-invertible symmetries for $Q\ge 3$ can be used to explain HSF found previously.  Continuum descriptions of these chains have also been recently explored~\cite{eck2026field}.

\onecolumngrid
\clearpage

%=======Supp==========
\setcounter{section}{0}
\setcounter{equation}{0}
\renewcommand{\theequation}{S\arabic{equation}}
\renewcommand{\theHequation}{S\arabic{equation}}
\setcounter{figure}{0}
\setcounter{table}{0}
\setcounter{page}{1}

\setcounter{secnumdepth}{3}
\renewcommand{\theHfigure}{S\arabic{figure}}

%%%%%disable subsection or subsubsection in table of contents%%%%%%
\makeatletter
\def\l@subsection#1#2{}
\def\l@subsubsection#1#2{}
\makeatother
%%%%%%%%%%%%%%%%%%%%%%%%%%%%%%%%%%%%%%%%%%%%%%%%%%%%%%%%%%%%%%%%%%%%

\begin{center}
    \textbf{\large Supplemental Material\\for\\
Continuous non-invertible symmetries in the Potts model} \\
\end{center}

% \onecolumngrid
\setcounter{tocdepth}{2} % Re-enables ToC entries for the Supplemental sections

\twocolumngrid

\tableofcontents

\section{Magic unitaries}
\label{app:magic-unitaries}

We give a more detailed review of magic unitaries~\cite{BanicaBichonCollins2007Survey}. A classical permutation matrix on $Q$ objects $u^g$ is a $Q\times Q$ real orthogonal matrix containing exactly one non-zero entry in each row and column, which is equal to $1$. Denoting the matrix elements of $u^g$ as ${u^g_{nm} = \bra{n}u^g\ket{m}} = \delta_{n,g(m)}$, where $g(m)$ is the image of ${g \in S_Q}$ acting on the element ${m \in \{0,1,\dots,Q-1\}}$. The defining properties of such a permutation matrix can be expressed as\footnote{Note that repeated indices are not summed over.}
\ie \label{eq:permutation-matrix-relations}
\overline{u^g_{nm}} &= u^g_{nm},
&
u^g_{nm}u^g_{n m'}&=\delta_{m m'}u^g_{nm},
\\
u^g_{nm}u^g_{n' m}&=\delta_{n n'}u^g_{nm},
&
\sum_{m'}u^g_{n m'}&=\sum_{n'}u^g_{n' m}=1 \,.
\fe
The above relations can be generalized so that the quantities $u^g_{nm}$, which are binary numbers in the above discussion, are replaced with projection operators. Define $\PP$ to be a collection of $Q^2$ projection operators, labelled $\PP_{nm}$, each acting on a virtual space $V$ of dimension ${\dim V>1}$. They satisfy the condition that each row and column is a resolution of the identity matrix $\one_V$. In equations:
\ie \label{eq:quantum-permutation-relations}
(\PP_{nm})^\dagger&=\PP_{nm},
&
\PP_{nm}\PP_{n m'}&=\delta_{m m'}\PP_{nm},
\\
\PP_{nm}\PP_{n' m}&=\delta_{n n'}\PP_{nm},
&
\sum_{m'}\PP_{n m'}&=\sum_{n'}\PP_{n' m}=\one_V \,.
\fe

One can show that the block matrix
\ie
\PP = \begin{pmatrix}
    \PP_{00} & \PP_{01} & \cdots & \PP_{0(Q-1)}\\
    \PP_{10} & \PP_{11} &  \cdots & \PP_{1(Q-1)}\\
    \hdots  & \hdots & \ddots & \hdots\\
    \PP_{(Q-1)0} & \PP_{(Q-1)1} & \cdots&  \PP_{(Q-1)(Q-1)}
\end{pmatrix}
,
\fe
viewed as a Kronecker product of dimensions ${Q \dim(V)  \times  Q \dim(V)}$, is a unitary matrix. Such a unitary is called a \emph{magic unitary}.
A magic unitary is called ``classical" if all the projectors $\PP_{nm}$ commute. That is because, if that were the case, we may simultaneously diagonalize all the projectors. In such a basis, the entries are either one or zero, and the above equations guarantee that there is only a single one in each row or column. Thus, one concludes that $\PP$ is a direct sum of $\dim(V)$ permutation matrices. In conclusion, the resulting symmetry $O_\PP$ is a sum of $\dim(V)$ invertible $S_Q$ symmetries.

We now review why magic unitaries are ``classical" for ${Q=2,3}$, in the sense that the projectors $\PP_{nm}$ all commute. This means that the Ising and three-state Potts models do not have additional non-invertible symmetries at arbitrary coupling or disorder. On the other hand ``quantum" magic unitaries exist for ${Q \ge 4}$, thus giving rise to non-invertible symmetries in such Potts models.

\subsection{$Q=2,3$ are classical}
For $Q=2$, every magic unitary is of the form
\ie
\PP=\begin{pmatrix}
P & \one_V -P\\ 
\one_V-P & P
\end{pmatrix} \,,
\fe
for some projector $P$, so all $\PP_{nm}$ commute.

For ${Q=3}$, \Rf{Lupini20} gives a simple proof that the projection relations~\eqref{eq:quantum-permutation-relations} also force commutativity, which we reproduce here. The projectors sharing the same rows and columns are orthogonal so they automatically commute. Thus, it suffices to show that $[\PP_{00},\PP_{11}]=0$. Using the sum of row $1$, we obtain
\ie
\PP_{00}\PP_{11}\PP_{02}
=\PP_{00}(\one_V-\PP_{10}-\PP_{12})\PP_{02}=0.
\fe
Indeed, the three terms vanish by orthogonality in row $0$,
column $0$, and column $2$, respectively. Therefore, using
the sum of row $0$,
\ie
\PP_{00}\PP_{11}
=\PP_{00}\PP_{11}(\PP_{00}+\PP_{01}+\PP_{02})
=\PP_{00}\PP_{11}\PP_{00}.
\fe
Since the right-hand side is self-adjoint, taking adjoints on both sides gives
\ie
\PP_{11}\PP_{00}
=\PP_{00}\PP_{11}\PP_{00}
=\PP_{00}\PP_{11}.
\fe

\subsection{$Q=4$}

For ${Q=4}$, a simple example of a magic unitary which is intrinsically quantum is
\begin{align}
\label{eq:22magic}
    \PP = \begin{pmatrix}
       P&\one_V-P & 0 &0\\
       \one_V-P&P & 0 &0\\
       0 &0 &  P'&\one_V-P'\\
        0 &0  & \one_V-P'&P'
    \end{pmatrix}
\end{align}
for any non-commuting projectors $P,P'$. In fact, for ${\dim V=2}$ this is nothing but the cosine symmetry~\cite{Thorngren:2021yso,Hsin:2024aqb}, since the symmetry category of the corresponding MPOs is $\Rep(\ZZ_2*\ZZ_2) = \Rep(D_\infty)$. To see this, note that the corresponding MPOs $O_{\PP}$ only depend on the relative angle between the states that make up the projectors $P$ and $P'$. Thus, denoting the corresponding symmetries $O_{\PP} :=\mathsf D_\theta = \mathsf D_{-\theta}$ where $\cos \frac{\theta}{2} = \sqrt{\Tr[PP']}$, they have cosine fusion rules:
\begin{align}
    \mathsf D_{\theta_1} \times \mathsf D_{\theta_2} = \mathsf D_{\theta_1 + \theta_2} + \mathsf D_{\theta_1 - \theta_2}
\end{align}
Descriptions of the cosine symmetry in other lattice models have been given in~\cite{Cao:2025qnc,Seifnashri:2025fgd,Seifnashri:2026xoq}.

A convenient parametrization of magic unitaries that produces all symmetries is given by~\cite{Banica08,BanicaBichon2009FourPoints}
\begin{align}
\label{eq:PP-U-def}
 \PP^{(U)}_{nm}  =   \kket{\sigma^{(n)} U \sigma^{(m)}} \bbra{\sigma^{(n)} U \sigma^{(m)}}
\end{align}
Here, $\kket{\mathcal O} = (\mathcal O \otimes \one )  (\ket{00}+ \ket{11})/\sqrt{2}$ is the Choi-state corresponding to the operator $\mathcal O$. In fact, it is more convenient to work in the space of $2\times2$ matrices $V = \text{Mat}_2(\CC)$ directly, where basis vectors are Pauli matrices and the inner product is given by the Hilbert-Schmidt inner product $\braket{A,B} = \langle \! \braket{A|B} \! \rangle = \frac{1}{2} \Tr[A^\dagger B]$. We use these two notations interchangeably as they are related by contracting with the Bell state. 

\subsubsection{Dimension one (invertible) simples}

First, consider the case where $U$ is a Clifford operator. Then we may commute $\sigma^{(n)}$ through $U$ (up to a phase which does not affect the projector). The resulting states are of the form $ \kket {U \sigma^{(a)}}$ for $a=0,1,2,3$ and are mutually orthogonal $\braket{ U \sigma^{(a)}, U \sigma^{(b)}} =\braket{\sigma^{(a)} ,\sigma^{(b)} } = \delta_{ab}$. Therefore the resulting symmetries are sums of invertible symmetries. Indeed the double cover of $S_4$ (the octahedral group $O$) is the Clifford group, $2O$. Therefore, the invertible symmetries that appear correspond to the elements $ \sigma^{(a)}U$ for $a=0,1,2,3$ restricted to $S_4$ by ignoring the global sign. 

\subsubsection{Dimension two simples}
$\SU(2)$ rotations that send exactly one Pauli axis to another Pauli axis correspond to dimension $2$ non-invertible symmetries. There is a continuum of such rotations. For simplicity, up to the Clifford operators, which correspond to $S_4$ invertible symmetries, we may assume that $U$ is a rotation around the $x$ axis, i.e., $U_\phi=e^{-i\frac{\phi}{2} X}$. In this case, the virtual space splits into the diagonal and off-diagonal $2\times 2$ matrices (in the $X$-eigenbasis)
\[
 V_+=\operatorname{span}\{\one,X\},\qquad V_-=\operatorname{span}\{Y,Z\}.
\]
since $\sigma^{(n)} U_\phi \sigma^{(m)}$ only acts on one or the other.

Restricting to $V_+$, this gives the block diagonal form \eqref{eq:22magic} with $P$ projecting into the matrix $ U_\phi$ and $P'$ projecting into the matrix $YU_\phi Y =ZU_\phi Z = U_\phi^\dagger$. Their relative angle is $\tfrac{1}{2} \Tr[(U^\dagger)^2] = \cos \phi$. Thus, the corresponding symmetry is $\sD_{2\phi}$.

On $V_-$, we instead get the block off-diagonal form 
\begin{align}
\label{eq:22magic-offdiag}
    \PP = \begin{pmatrix}
       0 &0 &P'&\one_V-P'\\
       0 &0 &\one_V-P'&P'\\
       P&\one_V-P&  0 &0   \\
       \one_V-P&P & 0 &0 
    \end{pmatrix}
\end{align}
with $P$ projecting into $YU_\phi$ and $P'$ projecting into $U_\phi Y$. This gives $\widetilde{\mathsf D}_{2\phi} = \mathsf D_{2\phi} U^{(02)(13)} $ with graded fusion rules
\begin{align}
     \mathsf D_\theta\widetilde{\mathsf D}_{\theta'} &=
    \widetilde{\mathsf D}_{\theta+\theta'}+\widetilde{\mathsf D}_{\theta-\theta'},\\
 \widetilde{\mathsf D}_\theta\widetilde{\mathsf D}_{\theta'} &=
    \mathsf D_{\theta+\theta'}+\mathsf D_{\theta-\theta'} .
\end{align}
To conclude
\begin{align}
 O_{\PP^{(U_\phi)}}=\mathsf D_{2\phi}+\widetilde{\mathsf D}_{2\phi}.
\end{align}

\subsubsection{General fusion rules of $O_\PP$}
\label{app:fusion-rules}

We now work out the general fusion rules of the MPOs $O_\PP$ defined by the magic unitaries $\PP$ in \cref{eq:PP-U-def}.

The local tensor of the product MPO has bond dimension $4^2$ and can be written as
\begin{align}
 T_{nm}&=\sum_{k=0}^3\PP^U_{nk}\otimes\PP^{U'}_{km}
       =\sum_{k=0}^3 \kket{W_k}\bbra{W_k}, \notag\\
 W_k&=\sigma^{(n)}U\sigma^{(k)}\otimes\sigma^{(k)}U'\sigma^{(m)}.
 \label{eq:short-stacked-Pauli}
\end{align}
To block diagonalize the matrix $W_k$, we define the map ${\mathcal U:V\otimes V\longrightarrow V^{\oplus4}}$. For ${M,N\in V = \text{Mat}_2(\CC)}$, it acts as
\begin{equation}
 \mathcal U(M\otimes N)
 =\tfrac12\big(MN \oplus MXN \oplus MYN\oplus MZN\big).
 \label{eq:short-matrix-basis}
\end{equation}
One can show that this is a unitary by checking that it preserves inner products. On the left we have
\begin{align*}
\langle M \otimes N, M' \otimes N'\rangle &= \langle M, M' \rangle \times \langle N,N'\rangle \\
&= \tfrac{1}{4} \Tr[M^\dagger M']  \Tr[N^\dagger N']
\end{align*}
which matches the inner product on the right
\begin{align*}
\tfrac14\sum_{a=0}^3
   \braket{M\sigma^{(a)}N,M'\sigma^{(a)}N'}&=\tfrac18\sum_{a=0}^3
   \Tr [N^\dagger\sigma^{(a)}M^\dagger M'\sigma^{(a)}N']\\
 &=
\tfrac14\Tr[M^\dagger M']  \Tr[N^\dagger N']
\end{align*}
where in the second equality, we used the Pauli twirling identity on one qubit
\begin{align}
    \sum_{a=0}^3 \sigma^{(a)}\mathcal O\sigma^{(a)} = 2 \Tr[\mathcal O] \one \,.
\end{align}
Now we apply this to $W_k$ where $M=\sigma^{(n)}U\sigma^{(k)}$ and $N=\sigma^{(k)}U'\sigma^{(m)}$. In the block where we insert $\sigma^{(a)}$ we have
\begin{align*}
\tfrac12(\sigma^{(n)}U\sigma^{(k)})\sigma^{(a)}(\sigma^{(k)}U'\sigma^{(m)})=\tfrac12\zeta_{ka}\,\sigma^{(n)}U\sigma^{(a)}U'\sigma^{(m)}
\end{align*}
where $\zeta_{ab} \one = \sigma^{(a)}  \sigma^{(b)}  \sigma^{(a)}  \sigma^{(b)}$ is the sign obtained from the group commutator of Paulis. Explicitly,
 $$\zeta=
 \begin{pmatrix}
 1&1&1&1\\1&1&-1&-1\\1&-1&1&-1\\1&-1&-1&1
 \end{pmatrix}$$
and it satisfies the property ${\sum_{k=0}^3\zeta_{ka}\zeta_{kb}=4\delta_{ab}}$.
Now we may compute $T_{nm}$ in the new transformed virtual basis. In the block $a,b$:
\begin{align*}
&(\mathcal U T_{nm}  \mathcal U^\dagger)_{ab}\\
 &=\tfrac14\sum_{k=0}^3\zeta_{ka}\zeta_{kb}     \kket{ \sigma^{(n)}U\sigma^{(a)}U'\sigma^{(m)}} \bbra{\sigma^{(n)}U\sigma^{(b)}U'\sigma^{(m)}}\\
 &=\delta_{ab}\PP^{U\sigma^{(a)}U'}_{nm}.
\end{align*}
Thus $T_{nm}$ is block diagonal in the new basis and we conclude that the fusion rules of the corresponding MPO are
\begin{align}
    O_{\PP^U} \times O_{\PP^{U'}} = \sum_{n=0}^3   O_{\PP^{U\sigma^{(n)}U'}} \,.
\end{align}
Note that each summand on the right might further split, if $U\sigma^{(a)}U'$ is Clifford or maps at least one axis to another, as explained earlier.

\section{Hopf algebra structure}
\label{app:Hopf}

In order to further elucidate the properties of the MPOs $O_\PP$ in the main text, it is helpful to view the tensors $\PP$ as representations of an abstract algebra.
Define ${\cA_Q = {\rm Pol}(S_Q^+)}$ to be the universal unital complex $*$-algebra generated by $Q^2$ abstract symbols $u_{nm}$ (for ${n,m \in \{0,1,\dots,Q-1\}}$) that satisfy the following relations
\ie \label{eq:abstract-quantum-permutation-relations}
(u_{nm})^* &= u_{nm},
&
u_{nm}u_{n m'}&=\delta_{m m'}u_{nm},
\\
u_{nm}u_{n'm}&=\delta_{n n'}u_{nm},
&
\sum_{m'}u_{n m'}&=\sum_{n'}u_{n' m}=1 \,.
\fe
Here, $1$ denotes the algebra unit and $*$ denotes its antilinear involution. These are the magic unitary relations in \cref{eq:quantum-permutation-relations}, with the projectors $\PP_{nm}$ replaced by abstract symbols.
The algebra $\cA_Q$ contains polynomial functions on the quantum permutation group $S_Q^+$ \cite[Definition~1.29(b)]{Franz_2017},\footnote{This is also denoted $\cA(S_Q^+)$, $\cO(S_Q^+)$, or $\CC[S_Q^+]$ in the literature.} and its universal $C^*$-completion $C(S_Q^+)$ is the quantum permutation algebra of \Rf{Wang1998QuantumSymmetry}.

By the universal property of $\cA_Q$, magic unitaries $\PP$ acting on $V$ are the same as unital $*$-representations,
\ie
\pi:\cA_Q\longrightarrow \End(V), \ \ \pi(u_{nm})=\PP_{nm},
\ \ \pi(1)=\one_{V} \,.
\fe
We can see that the familiar invertible symmetries $U^g$ arise as one-dimensional representations,
\ie \label{eq:onsite-algebra-representation}
\ev^g:\cA_Q\longrightarrow\CC,
\ \ 
\ev^g(u_{nm})=\delta_{n,g(m)},
\ \ 
\ev^g(1)=1 \,.
\fe
Indeed, these scalars satisfy \cref{eq:abstract-quantum-permutation-relations}, and the corresponding MPO with bond dimension $1$ is precisely the usual $S_Q$ symmetry operator $U^g$, with matrix elements
\ie \label{eq:onsite-permutation-tensor}
\bra{\boldsymbol n}U^g\ket{\boldsymbol m}
=\prod_{j=1}^L\delta_{n_j,g(m_j)}
=\prod_{j=1}^L\ev^g(u_{n_jm_j})
\,.
\fe
Conversely, every one-dimensional representation is of this form, since its values on the generators satisfy \cref{eq:permutation-matrix-relations}, i.e., they are the entries of a permutation matrix.
More generally, any unital finite-dimensional $*$-representation ${\pi:\cA_Q\to\End(V_\pi)}$ defines an MPO $O_{\PP^\pi}$ through
\ie \label{eq:MPO-from-representation}
\PP^\pi_{nm}:=&\pi(u_{nm}),
\\
\bra{\boldsymbol n}O_{\PP^\pi}\ket{\boldsymbol m}
=& \Tr_{V_\pi}\left(\PP^\pi_{n_1m_1} \PP^\pi_{n_2m_2}
\cdots \PP^\pi_{n_Lm_L}\right).
\fe
They commute with $\Hqp$ as explained in the main text.

The algebra $\cA_Q$ carries a Hopf $*$-algebra structure \cite[Theorem~1.6.4]{NeshveyevTuset2013},
whose coproduct, counit, antipode, and involution are
\ie \label{eq:Potts-Hopf-structure}
\Delta(u_{nm}) & =\sum_{m'}u_{n m'}\otimes u_{m' m} \,,
\ \ & \varepsilon(u_{nm}) & = \delta_{nm} \,,
\\ 
S(u_{nm}) & =u_{mn} \,,
\ \
& (u_{nm})^* & = u_{nm}
\,.
\fe
Here, the maps ${\Delta:\cA_Q\to\cA_Q\otimes\cA_Q}$ and ${\varepsilon:\cA_Q\to\CC}$ are unital $*$-homomorphisms, and ${S:\cA_Q\to\cA_Q}$ is an anti-homomorphism, ${S(ab)=S(b)S(a)}$, satisfying ${S^2=\mathrm{id}}$. 

These structure maps encode the multiplication, identity, and Hermitian conjugation of the MPOs \eqref{eq:MPO-from-representation}.
Indeed, multiplying two MPOs contracts their intermediate physical indices, giving the tensor
\ie \label{eq:MPO-fusion-coproduct}
\PP^{\pi\star\rho}_{nm} &=\sum_{m'}\PP^\pi_{n m'}\otimes \PP^\rho_{m' m},
\ \
\pi\star\rho:=(\pi\otimes\rho)\circ\Delta \,.
\fe
Thus ${\pi\star\rho}$ is a representation on the virtual space ${V_\pi\otimes V_\rho}$, and the product of MPOs is ${O_{\PP^\pi} O_{\PP^\rho} = O_{\PP^{\pi\star\rho}}}$.
The counit $\veps$ gives the tensor ${\PP^\veps_{nm}=\delta_{nm}}$, and hence ${O_{\PP^\veps}=\one}$.
Finally, the antipode defines the dual representation for any representation $\pi$ of $\cA_Q$:
\ie \label{eq:MPO-dual-representation}
\pi^\vee(a):=\pi(S(a))^{\sT}, \ \ a\in\cA_Q,
\fe
where ${(\cdot)}^{\sT}$ denotes the transpose on $V_\pi$ in a fixed basis.
Its local tensors satisfy
${\PP^{\pi^\vee}_{nm} =(\PP^\pi_{mn})^{\sT} =\overline{\PP^\pi_{mn}}}$ 
using the Hermiticity of $\PP^\pi_{mn}$, i.e., $\PP^{\pi^\vee}$ is the full transpose of $\PP^\pi$ viewed as an operator on $\CC[\ZZ_Q]\otimes V_\pi$. 
Consequently, we have ${O_{\PP^{\pi^\vee}}=O_{\PP^\pi}^\dagger}$.

For the one-dimensional representations \eqref{eq:onsite-algebra-representation}, these structure maps reproduce the structure of the group $S_Q$,
\ie \label{eq:classical-Hopf}
(\ev^g\star\ev^h)(u_{nm})
  &=\sum_{m'}\delta_{n,g(m')}\,\delta_{m',h(m)}
  =\ev^{gh}(u_{nm}) \,,
\\
\veps(u_{nm})
  &=\delta_{nm}=\ev^{e}(u_{nm}) \,,
\\
(\ev^g)^\vee(u_{nm})
  &=\delta_{m,g(n)}=\ev^{g^{-1}}(u_{nm}) \,,
\fe
where ${e\in S_Q}$ is the identity element.
In this sense, the coproduct, counit, and antipode of $\cA_Q$ generalize the multiplication, identity, and inverse of the classical permutation group ${S_Q\subset S_Q^+}$.
Moreover, a representation in which all the $\PP^\pi_{nm}$ commute is a direct sum of the $\ev^g$ (see \cref{app:magic-unitaries}), so symmetries beyond $S_Q$ require noncommuting projectors.

\subsection{Injective MPOs from irreps of \texorpdfstring{$\cA_Q$}{AQ}}
\label{app:simple-MPOs}

We now relate irreducible finite-dimensional representations of $\cA_Q$ to
injective MPOs.\footnote{Throughout this subsection, all representations of $\cA_Q$ are assumed to be finite-dimensional, unital $*$-representations.}
Throughout this discussion, an MPO denotes the operator family $\{O_{\PP^{\pi}}^{(L)}\}_{L}$ on periodic chains of all lengths $L$, and injectivity is understood after blocking a finite number of physical sites.
We show that $\pi$ is irreducible precisely when its MPO tensor is injective, and that inequivalent irreducible representations give distinct MPO families.

First, let us suppose that $\pi$ is an irreducible finite-dimensional representation of $\cA_Q$. By the density theorem~\cite{EtingofEtAl2011},
${\pi(\cA_Q)=\End(V_\pi)}$.
Since $\cA_Q$ is generated by the $u_{nm}$, we can choose a basis of $\End(V_\pi)$ consisting of words in $\PP^\pi_{nm}$ of length at most some ${\ell\geq1}$.
For any fixed $n_0$, the row-sum relation ${\sum_{m'}\PP^\pi_{n_0m'}=\one_{V_\pi}}$ allows a word $W$ of length ${k\leq \ell}$ to be written as ${W=W\left(\sum_{m'}\PP^\pi_{n_0m'}\right)^{\ell-k}}$, i.e., as a linear combination of words of length exactly $\ell$. Consequently,
\ie \label{eq:MPO-blocked-injectivity}
\operatorname{span}_{\CC}
\left\{
\PP^\pi_{n_1m_1}\cdots \PP^\pi_{n_\ell m_\ell}
\right\}
=\End(V_\pi) \,,
\fe
where all physical indices vary independently. This is precisely the injectivity of the MPO tensor after blocking $\ell$ sites~\cite{Cirac:2020obd}.\footnote{The blocked tensor $(\PP^\pi_{n_1m_1}\cdots \PP^\pi_{n_\ell m_\ell})_{v_L w_R}$ defines a linear map from virtual matrices ${X\in\End(V_\pi)}$ to physical operators by ${\Gamma_\ell(X) =\sum_{\boldsymbol n,\boldsymbol m} \Tr_{V_\pi} \left( X \PP^\pi_{n_1m_1}\cdots \PP^\pi_{n_\ell m_\ell} \right)\ketbra{\boldsymbol n}{\boldsymbol m}}$. If ${\Gamma_\ell(X)=0}$, every coefficient in the sum must vanish. By \cref{eq:MPO-blocked-injectivity}, this implies ${\Tr_{V_\pi}(XY)=0}$ for every ${Y\in\End(V_\pi)}$.
Taking ${Y=X^\dagger}$ gives ${\Tr_{V_\pi}(XX^\dagger)=0}$, hence ${X=0}$. Thus, ${\ker\Gamma_\ell=0}$, so the $\ell$-fold blocked MPO tensor is injective.
}
It follows that ${D_\pi=\dim V_\pi}$ is the smallest bond dimension of any periodic MPO representing $\{O_{\PP^\pi}^{(L)}\}_L$.\footnote{Take ${L=2\ell}$ and cut the chain into two arcs of $\ell$ sites each. Since the $\ell$-fold blocked tensor is injective, the $D_\pi^2$ operators on each arc given by the entries of the blocked tensor are linearly independent, so $O_{\PP^\pi}^{(2\ell)}$ has operator Schmidt rank $D_\pi^2$ across this cut. A periodic MPO of bond dimension $D$ has rank at most $D^2$ across the same cut, hence ${D\geq D_\pi}$.}

Conversely, if $\pi$ is a reducible representation, it has a nonzero proper invariant subspace ${W\subset V_\pi}$. Since $\pi$ is a $*$-representation, $W^\perp$ is also invariant.
Thus, all $\PP^\pi_{nm}$ are simultaneously block diagonal with respect to ${V_\pi=W\oplus W^\perp}$.
Products of these matrices retain this block structure, so their span cannot equal $\End(V_\pi)$ after any finite blocking. We conclude that the MPO tensor $\PP^\pi$ must be non-injective.

\begin{figure*}[t]
\centering
\begin{tikzpicture}[
  font=\small, line width=.5pt, line cap=round,
  map/.style={draw=black,fill=yellow!30,inner sep=1mm,outer sep=0pt},
  physical/.style={draw=red},
  virtual/.style={draw=blue,preaction={draw=white,line width=1.8pt}},
  algebra/.style={draw=black,preaction={draw=white,line width=1.8pt},
    postaction={decorate},
    decoration={markings,mark=at position .83 with
      {\arrow{Stealth[length=1.25mm,width=.9mm]}}}},
  product/.style={circle,draw=black,fill=red!47,inner sep=0pt,
    minimum size=2.5mm,outer sep=0pt}
]
% The red physical wires run from bottom to top. Each coaction
% sends its algebra leg up and to the left into the row above it.
\foreach \paneloffset in {0,4.95,9.65}{
  \begin{scope}[xshift=\paneloffset cm]
    \foreach \sitepos in {0,1.1,2.75}{
      \draw[physical] ({\sitepos+.36},-.55) -- ({\sitepos+.36},1.92);
      \draw[algebra] ({\sitepos+.36},0)
        .. controls ({\sitepos+.94},.45) and (\sitepos,.73) ..
        (\sitepos,1.25);
      \node[map] at ({\sitepos+.36},0) {$\delta$};
    }
    \node at (1.93,1.25) {$\cdots$};
  \end{scope}
}

\node at (-1.11,.9) {$O_{\PP^\pi}=$};
\node at (3.94,.9) {$=$};
\node at (8.28,.9) {$=$};

% Periodic contraction of the on-site representation actions.
\draw[virtual] (-.20,1.25) -- (1.70,1.25)
  (2.16,1.25) -- (2.97,1.25);
\draw[virtual] (-.20,1.25)
  .. controls (-.90,1.25) and (-.90,2.05) .. (-.20,2.05)
  -- (2.97,2.05)
  .. controls (3.65,2.05) and (3.65,1.25) .. (2.97,1.25);
\foreach \sitepos in {0,1.1,2.75}{
  \node[map] at (\sitepos,1.25) {$\pi$};
}

% The multiplication at each pink node prepends its on-site factor.
\foreach \paneloffset/\mapname/\maplabel in
  {4.95/trace/\pi,9.65/character/\chi_\pi}{
  \begin{scope}[xshift=\paneloffset cm]
    \draw (2.75,1.25) -- (2.16,1.25) (1.70,1.25) -- (0,1.25);
    \node[map] (\mapname) at (-.62,1.92) {$\maplabel$};
    \draw[algebra] (0,1.25) to[out=170,in=280] (\mapname.south);
    \foreach \sitepos in {0,1.1}{
      \node[product] at (\sitepos,1.25) {};
    }
  \end{scope}
}
\draw[virtual] (trace.west)
  .. controls +(-.58,.65) and +(.58,.65) .. (trace.east);
\end{tikzpicture}
\caption{The comodule formulation of the Potts symmetry MPOs in the graphical convention of Ref.~\cite{Lu:2026rhb}.
The red wires carry $\CC^Q$ and are read from bottom to top.
The black legs carry $\cA_Q$, and the blue bond carries $V_\pi$.
The red nodes represent the multiplication in $\cA_Q$.}
\label{fig:comodule-mpo}
\end{figure*}
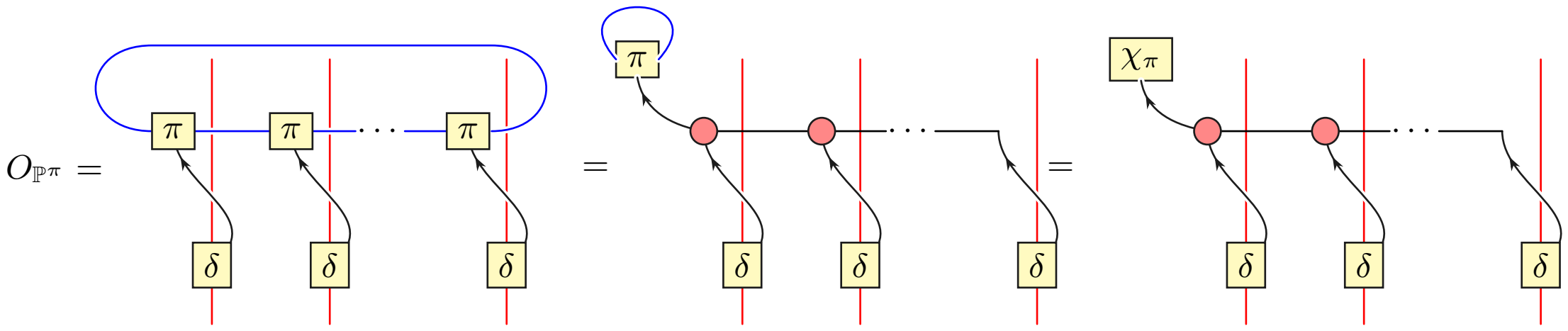

Since $O_{\PP^\pi}$ can be implemented by a sequential circuit (see Fig.~\ref{fig:seq}), these MPOs also fall within the framework of \Rf{Tantivasadakarn:2025txn}, which argues that sequential MPOs (sMPOs) form a semisimple tensor category, with simple objects represented by injective, suitably normalized sMPO tensors~\cite[Sec.~IV and App.~A]{Tantivasadakarn:2025txn}.
The normalization used there holds automatically for our tensors: since each $\PP^\pi_{nm}$ is a Hermitian projector, the row-sum relation gives
\ie 
\label{eq:MPO-sequential-normalization}
\sum_{n,m}\PP^\pi_{nm}(\PP^\pi_{nm})^\dagger = \sum_{n,m}\PP^\pi_{nm}=Q\,\one_{V_\pi} \,.
\fe
Combined with the injectivity shown above, every irreducible $\pi$ therefore gives an injective, correctly normalized sMPO, which is precisely the setting of Claims~1--4 of \Rf{Tantivasadakarn:2025txn}.
We stress that the sequential-circuit structure is essential here, since injectivity alone does not make an MPO a symmetry with well-defined topological defects.
In the rest of this subsection, we derive these properties for our MPOs directly from the representation theory of $\cA_Q$, to keep the presentation self-contained.

We next show that the MPO families on arbitrary system sizes $L$ distinguish inequivalent irreducible representations.
Let us define the character ${\chi_\pi(a):=\Tr_{V_\pi}\pi(a)}$.
If ${O_{\PP^{\pi}}^{(L)}=O_{\PP^{\rho}}^{(L)}}$ for every system size $L$,
then \cref{eq:MPO-from-representation} gives
\ie \label{eq:MPO-equality-characters}
\chi_\pi(u_{n_1m_1}\cdots u_{n_Lm_L})
=\chi_\rho(u_{n_1m_1}\cdots u_{n_Lm_L})
\fe
for every length-$L$ word in the generators.
Due to the fact that these words span all of $\cA_Q$ (the empty word being ${1=\sum_{m'}u_{n m'}}$), we have ${\chi_\pi(a)=\chi_\rho(a)}$ for every ${a\in \cA_Q}$.
By linear independence of the characters of inequivalent finite-dimensional irreducible representations \cite[Theorem~3.6.2(i)]{EtingofEtAl2011}, $\pi$ and $\rho$ must be equivalent.
Conversely, equivalent $*$-representations are related by a unitary change of basis, i.e., ${\PP^\rho_{nm}=U \PP^\pi_{nm}U^\dagger}$.
Such a virtual basis transformation leaves the overall MPO invariant, therefore ${O_{\PP^{\pi}}^{(L)} = O_{\PP^{\rho}}^{(L)}}$ for all $L$.

Finally, we show that for any finite set of pairwise inequivalent irreducible representations $\{\pi_\alpha\}$, the corresponding MPO families $\{O_{\PP^{\pi_\alpha}}^{(L)}\}$ are linearly independent. Indeed, if we have 
${\sum_\alpha c_\alpha O_{\PP^{\pi_\alpha}}^{(L)} = 0}$
for every system size $L$, then by a similar argument as in the paragraph above we have
${\sum_\alpha c_\alpha \chi_{\pi_\alpha}(a) = 0}$
for every ${a\in \cA_Q}$.
The linear independence of irreducible characters then gives ${c_\alpha=0}$, showing that the operators $O_{\PP^{\pi_\alpha}}^{(L)}$ are linearly independent.

This allows us to consider the MPOs $O_{\PP^\pi}$ for irreducible representations $\pi$ of $\cA_Q$ as indecomposable symmetry operators.
We note the following properties of symmetry operators, although a full formal treatment lies beyond the scope of this paper~\footnote{See e.g.~\Rfs{Tantivasadakarn:2025txn,Inamura:2026hif,Seifnashri:2026xoq} for recent progress on axiomatic treatment of generalized symmetries in quantum lattice models.}.
The identity operator $\one$ is the only trivially-acting symmetry operator, up to multiplication by positive integers.
The set of symmetry operators is closed under products, positive integer linear combinations, and Hermitian conjugation.
We call a symmetry operator \emph{indecomposable} if it cannot be written as the sum of two (non-zero) symmetry operators.
Every symmetry operator $S$ decomposes uniquely as ${S=\sum_\al m_\al X_\al}$, with positive integer $m_\al$ and linearly independent, indecomposable symmetry operators $X_\al$.
The set of indecomposable symmetry operators is closed under Hermitian conjugation and, for any two of them, $X_\al$ and $X_\bt$, the product $X_\al^\dagger X_\bt$ contains the identity operator $\one$ exactly $\delta_{\al,\bt}$ times.
For symmetry operators realized as sMPOs, closure under products and the last property correspond to Claims~1, 3 and~4 of \Rf{Tantivasadakarn:2025txn}.

  Using the fact that every finite-dimensional representation $\pi$ is completely reducible, we can decompose it into a direct sum of irreducible representations, i.e.,
\ie
\pi\cong \bigoplus_\alpha\pi_\alpha^{\oplus m_\alpha} \implies  O_{\PP^{\pi}}^{(L)} = \sum_\alpha m_\alpha O_{\PP^{\pi_\alpha}}^{(L)} \,.
\fe
The linear independence of the MPOs $O_{\PP^{\pi_\alpha}}^{(L)}$ then ensures that this decomposition is unique.

The above conclusion also tells us that, for an irreducible representation $\rho$, the MPO $O_{\PP^{\rho}}$ cannot be decomposed further into a nontrivial sum of other MPOs. Hence, $O_{\PP^{\rho}}$ is an indecomposable symmetry operator.
Such operators also satisfy the other properties of indecomposable symmetry operators listed above.
The Hermitian conjugate ${O_{\PP^{\rho}}^\dagger=O_{\PP^{\rho^\vee}}}$ is again indecomposable since $\rho^\vee$ is irreducible. 
The number of times ${\one=O_{\PP^{\veps}}}$ appears in ${O_{\PP^{\pi}}^\dagger O_{\PP^{\rho}}=O_{\PP^{\pi^\vee\star\rho}}}$ is the dimension of the space of invariant vectors of $\pi^\vee\star\rho$.
Viewing the vectors in $\pi^\vee\star\rho$ as matrices ${F:V_\pi\to V_\rho}$, the tensor $\PP^{\pi^\vee\star\rho}_{nm}$ acts as ${F\mapsto\sum_k\PP^\rho_{km}F\PP^\pi_{kn}}$, so $F$ is invariant if ${\sum_k\PP^\rho_{km}F\PP^\pi_{kn}=\delta_{nm}F}$.
Multiplying on the left by $\PP^\rho_{rm}$ and summing over $m$ shows that such $F$ satisfy
\ie \label{eq:intertwiner}
F\,\PP^\pi_{nm} = \PP^\rho_{nm}\,F \quad \text{for all } n,m \,,
\fe
i.e., they are intertwiners. Conversely, every intertwiner is invariant, since ${\sum_k\PP^\rho_{km}\PP^\rho_{kn}=\delta_{nm}\one}$.
Hence, by Schur's lemma, for irreducible $\pi_\alpha$ and $\pi_\beta$,
\begin{equation*}
\dim{\rm Hom}_{\cA_Q}\big(\veps,\pi_\alpha^\vee\star\pi_\beta\big)
=\dim{\rm Hom}_{\cA_Q}(\pi_\alpha,\pi_\beta)
=\delta_{\alpha\beta} \,.
\end{equation*}
The fusion rules of the injective MPOs $O_{\PP^\pi}$ parallel the tensor product of the corresponding representations $\pi$,
${O_{\PP^{\pi_\alpha}}O_{\PP^{\pi_\beta}} =\sum_\gamma N_{\alpha\beta}^{\gamma}\,O_{\PP^{\pi_\gamma}}}$, where $N_{\alpha\beta}^{\gamma}$ is the multiplicity of $\pi_\gamma$ in
${\pi_\alpha \otimes \pi_\beta}$.

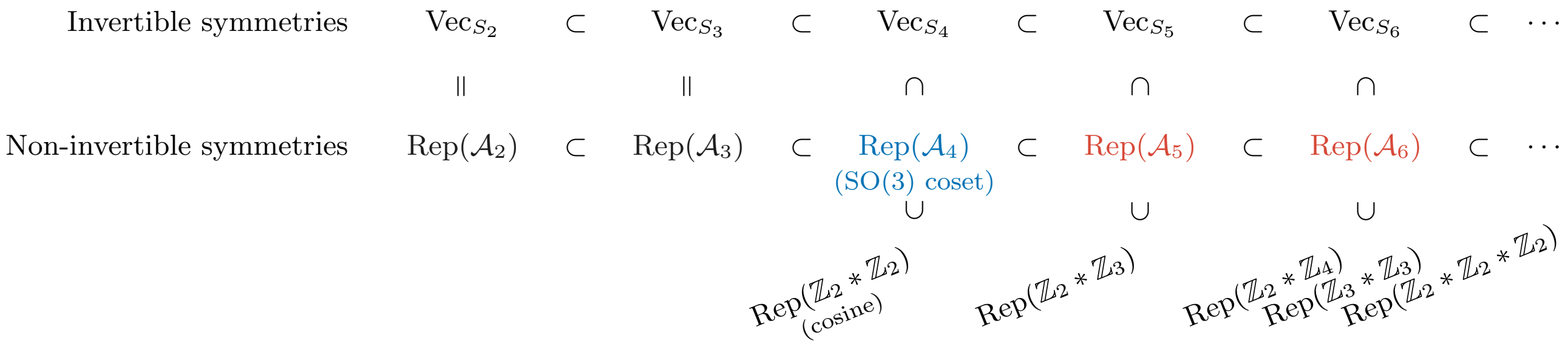
\begin{figure*}
\begingroup
\providecommand{\Rep}{\mathrm{Rep}}
\providecommand{\cA}{\mathcal{A}}
\providecommand{\ZZ}{\mathbb{Z}}
\definecolor{fourstateblue}{RGB}{0,114,181}
\definecolor{manycolorcoral}{RGB}{215,71,54}
\begin{tikzpicture}[
  x=2.46cm, y=1cm, font=\small,
  every node/.style={inner sep=1pt},
  row label/.style={anchor=east},
  slanted/.style={rotate=22},
  example/.style={slanted,anchor=base west,font=\small}
]
  \node[row label] at (-.49,0)     {Invertible symmetries};
  \node[row label] at (-.49,-1.35) {Non-invertible symmetries};
  \foreach \q/\ink in {2/black,3/black,4/fourstateblue,
                        5/manycolorcoral,6/manycolorcoral} {
    \node at ({\q-2},0) {$\mathrm{Vec}_{S_{\q}}$};
    \node[text=\ink] (rep\q) at ({\q-2},-1.35) {$\Rep(\cA_{\q})$};
    \foreach \y in {0,-1.35}
      \node at ({\q-1.5},\y) {$\subset$};
    \ifnum\q<4
      \node[rotate=90] at ({\q-2},-.68) {$=$};
    \else
      \node[rotate=-90] at ({\q-2},-.68) {$\subset$};
    \fi
  }
  \foreach \y in {0,-1.35}
    \node at (4.80,\y) {$\cdots$};

  \node[anchor=north,text=fourstateblue,font=\footnotesize]
    at (rep4.south) {($\mathrm{SO}(3)$ coset)};
  \node[rotate=90] at (2,-2.03) {$\subset$};
  \foreach \x in {3,4}
    \node[rotate=90] at (\x,-2.04) {$\subset$};

  % The first letter of every slanted Rep starts at the same height.
  \begin{scope}[yshift=-3.32cm]
    \node[example] (cosinerep) at (1.28,0) {$\Rep(\ZZ_2 * \ZZ_2)$};
    \node[example] at (2.28,0) {$\Rep(\ZZ_2 * \ZZ_3)$};
    \node[example] at (3.20,0) {$\Rep(\ZZ_2 * \ZZ_4)$};
    \node[example] at (3.55,0) {$\Rep(\ZZ_3 * \ZZ_3)$};
    \node[example] at (3.90,0) {$\Rep(\ZZ_2 * \ZZ_2 * \ZZ_2)$};
    \node[slanted,anchor=north,font=\scriptsize,inner sep=0pt]
      at (cosinerep.south) {(cosine)};
  \end{scope}
\end{tikzpicture}
\endgroup

\caption{Invertible and non-invertible symmetries of the Potts model and their inclusions as subcategories. Here, $\cA_Q = \mathrm{Pol}(S_Q^+)$.}
\label{fig:symmetry-inclusions}
\end{figure*}

Collecting these results, the indecomposable MPO symmetries $O_{\PP^{\pi_\alpha}}$ are labeled by the irreducible representations of $\cA_Q$, with the identity, fusion, and Hermitian conjugation given by the counit $\veps$, the tensor product $\star$, and the dual $\pi^\vee$, respectively.
These are the simple objects, unit, tensor product, and duals of the category $\Rep(\cA_Q)$ of finite-dimensional unital $*$-representations of the Hopf $*$-algebra $\cA_Q$, whose morphisms are the intertwiners \eqref{eq:intertwiner}.
Note that $\Rep(\cA_Q)$ consists of representations of the function algebra $\cA_Q$, not of its comodules, which are the usual representations of the compact quantum group $S_Q^+$~\cite{NeshveyevTuset2013}.
For the classical permutation group these two categories are $\Vec_{S_Q} = \Rep(\mathrm{Pol}(S_Q))$ and $\Rep(S_Q)$, respectively. 
By \cref{eq:classical-Hopf} the one-dimensional representations $\ev^g$ generate a $\Vec_{S_Q}$ subcategory of $\Rep(\cA_Q)$, describing the invertible $S_Q$ subsymmetry. See Fig.~\ref{fig:symmetry-inclusions}.

\subsection{Symmetry operators from the \texorpdfstring{$\cA_Q$}{AQ}-comodule \texorpdfstring{$\CC^Q$}{CQ}}
\label{app:comodule}

The MPOs \eqref{eq:MPO-from-representation} are an instance of a general construction of $\Rep(H)$ symmetry operators, for a Hopf algebra $H$, on a periodic chain with local Hilbert space given by a right $H$-comodule~\cite{Inamura:2021wuo,Molnar:2022nmh,Lu:2026rhb}.
In our case ${H=\cA_Q}$, and the local Hilbert space $\CC^Q$ carries the coaction
\ie \label{eq:CQ-coaction}
\delta:\CC^Q\longrightarrow\CC^Q\otimes\cA_Q \,,
\ \
\delta\ket{m}=\sum_{n}\ket{n}\otimes u_{nm} \,.
\fe
By \cref{eq:Potts-Hopf-structure}, it satisfies ${(\delta\otimes\mathrm{id})\circ\delta=(\mathrm{id}\otimes\Delta)\circ\delta}$ and ${(\mathrm{id}\otimes\veps)\circ\delta=\mathrm{id}}$.
Thus $\CC^Q$ carries the structure of a right $\cA_Q$-comodule. Equivalently, $(\CC^Q,\delta)$ defines a representation of the quantum group $S_Q^+$, namely the fundamental representation~\cite{NeshveyevTuset2013}.

Composing $\delta$ with a representation $\pi$ on the $\cA_Q$ factor gives ${\ket m\mapsto\sum_n\ket n\otimes\PP^\pi_{nm}}$, which is the MPO tensor $\PP^\pi$.
On $L$ sites, the tensor product comodule $(\CC^Q)^{\otimes L}$ has the coaction obtained by multiplying the $\cA_Q$ factors in order,
\ie \label{eq:CQL-coaction}
\delta_L\ket{\boldsymbol m} 
=
\sum_{\boldsymbol n} \ket{\boldsymbol n}\otimes
u_{n_1m_1}u_{n_2m_2}\cdots u_{n_Lm_L} \,.
\fe
Contracting the virtual bonds around the ring evaluates the character $\chi_\pi$ on the product of the $u_{n_jm_j}$, giving
\ie \label{eq:MPO-from-comodule}
O_{\PP^\pi}=(\mathrm{id}\otimes\chi_\pi)\circ\delta_L \,,
\fe
which is \cref{eq:MPO-from-representation}. 
In this presentation of the symmetry MPOs, the fusion rule \eqref{eq:MPO-fusion-coproduct} follows from coassociativity of $\delta_L$.
Likewise, an operator $W$ on $k$ consecutive sites commutes with every $O_{\PP^\pi}$ whenever it is a morphism of comodules, ${(W\otimes\mathrm{id})\circ\delta_k=\delta_k\circ W}$.
Then, \cref{eq:MPO-from-comodule} gives $[O_{\PP^\pi},W]=0$.
The cyclicity of $\chi_\pi$ accounts for periodic boundary conditions in this discussion.
This presentation of $O_{\PP^\pi}$ is shown graphically in \cref{fig:comodule-mpo}.

\section{4-state Potts: matrix elements of \texorpdfstring{$\La$ and $O_{\PP^{(U_2)}}$}{Lambda and OU2} in degenerate levels}

We display below the (numerically obtained) matrix elements of the symmetry operators $\La$ and $O_{\PP^{(U_2)}}$ of the 4-state Potts Hamiltonian in the degenerate levels of types 2--4, for the sake of completeness.
The degenerate levels of type 2 appear in two inequivalent representations of the extended symmetry algebra, as evidenced by the matrix elements below. In each of these matrices, the basis vectors are ordered as $\one$, then $\two$, then $\overline\one$, with each doublet's ${D_8}$-invariant state first. Here, $D_8$ is the subgroup of $S_4$ generated by $(0,1,2,3)$ and $(1,3)$.

% type (2a)
For the first kind of type 2 degenerate levels, the matrix elements of $\Lambda$ are
\begin{equation*}
    \frac{1}{8}
    \begin{pmatrix}
      11 & 9\sqrt7  \\
      9\sqrt7 & 5 
    \end{pmatrix} 
    \oplus \mathbf{0}_{2\times2}
    % \begin{pmatrix}
    %   1.375 & 2.976 & 0 & 0 \\
    %   2.976 & 0.6250 & 0 & 0 \\
    %   0 & 0 & 0 & 0 \\
    %   0 & 0 & 0 & 0
    % \end{pmatrix} 
    .
\end{equation*}
The matrix elements of $O_{\PP^{(U_2)}}$ are all non-zero; in particular, they are given by
\begin{equation*}
\scalebox{0.95}{$\displaystyle
    \frac{1}{512}
    \begin{pmatrix}
      -325 & 153\sqrt7 & -30\sqrt{42} & -14\sqrt{2310} \\
      153\sqrt7 & 1109 & 90\sqrt6 & 42\sqrt{330} \\
      30\sqrt{42} & -90\sqrt6 & -436 & -84\sqrt{55} \\
      14\sqrt{2310} & -42\sqrt{330} & -84\sqrt{55} & -364
    \end{pmatrix}
    $}
    % \begin{pmatrix}
    %   -0.6348 & 0.7906 & -0.3797 & -1.314 \\
    %   0.7906 & 2.166 & 0.4306 & 1.490 \\
    %   0.3797 & -0.4306 & -0.8516 & -1.217 \\
    %   1.314 & -1.490 & -1.217 & -0.7109
    % \end{pmatrix}  
.
\end{equation*}
% type (2b)
For the second kind of type 2 degenerate levels, we find the matrix elements for $\Lambda$ are
\begin{equation*}
    \frac{1}{24}
    \begin{pmatrix}
    -23 & 5\sqrt{119} \\
    5\sqrt{119} & 71
    \end{pmatrix}\oplus \mathbf{0}_{2\times2}
    % \begin{pmatrix}
    %   -0.9583 & 2.273 & 0 & 0 \\
    %   2.273 & 2.958 & 0 & 0 \\
    %   0 & 0 & 0 & 0 \\
    %   0 & 0 & 0 & 0
    % \end{pmatrix} 
    , 
\end{equation*}
while for the operator $O_{\PP^{(U_2)}}$, they are
\begin{equation*}
    \scalebox{0.95}{$\displaystyle
    \frac{1}{2048}
    \begin{pmatrix}
      -852 & -260\sqrt{119} & -2\sqrt{714} & -42\sqrt{3094} \\
      -260\sqrt{119} & 404 & 10\sqrt6 & 210\sqrt{26} \\
      2\sqrt{714} & -10\sqrt6 & 1945 & 399\sqrt{39} \\
      42\sqrt{3094} & -210\sqrt{26} & 399\sqrt{39} & -1057
    \end{pmatrix}
    $}
    % \begin{pmatrix}
    %   -0.4160 & -1.385 & -0.02609 & -1.141 \\
    %   -1.385 & 0.1973 & 0.01196 & 0.5228 \\
    %   0.02609 & -0.01196 & 0.9497 & 1.217 \\
    %   1.141 & -0.5228 & 1.217 & -0.5161
    % \end{pmatrix} 
    .
\end{equation*}
% type (3)
For the type 3 degenerate levels, ${\Lambda = \operatorname{diag}(-2,0,0)}$, while the matrix elements for $O_{\PP^{(U_2)}}$ are
\begin{equation*}
    \frac{1}{512}
    \begin{pmatrix}
      -256 & 300\sqrt6 & -28\sqrt{858} \\
      -300\sqrt6 & -555 & 7\sqrt{143} \\
      28\sqrt{858} & 7\sqrt{143} & -413
    \end{pmatrix}.
    % \begin{pmatrix}
    %   -0.5000 & 1.435 & -1.602 \\
    %   -1.435 & -1.084 & 0.1635 \\
    %   1.602 & 0.1635 & -0.8066
    % \end{pmatrix}
\end{equation*}
% type (4)
Finally, for the type 4 degenerate levels, the matrix elements of $\Lambda$ are
\begin{equation*}
\frac{1}{96}
\begin{pmatrix}
97 & 17\sqrt{287} \\
17\sqrt{287} & 95
\end{pmatrix}\oplus\operatorname{diag}(0,-2,0)
,
% \begin{pmatrix}
%   1.010 & 3.000 & 0 & 0 & 0 \\
%   3.000 & 0.9896 & 0 & 0 & 0 \\
%   0 & 0 & 0 & 0 & 0 \\
%   0 & 0 & 0 & -2 & 0 \\
%   0 & 0 & 0 & 0 & 0
% \end{pmatrix}
\end{equation*}
while those of $O_{\PP^{(U_2)}}$ are
\begin{equation*}
\scalebox{0.85}{$\displaystyle
% \begin{pmatrix}
%   -0.8698 & 0.3867 & 0.02471 & 0 & 0.8478 \\
%   0.3867 & 2.128 & -0.02480 & 0 & -0.8507 \\
%   -0.02471 & 0.02480 & 1.037 & -1.201 & -0.8581 \\
%   0 & 0 & 1.201 & -0.5000 & 1.037 \\
%   -0.8478 & 0.8507 & -0.8581 & -1.037 & 0.3219
% \end{pmatrix}
\begin{pmatrix}
  -\frac{7125}{8192} & \frac{187\sqrt{287}}{8192}
    & \frac{25\sqrt{1722}}{41984} & 0 & \frac{147\sqrt{58630}}{41984} \\
  \frac{187\sqrt{287}}{8192} & \frac{17429}{8192}
    & -\frac{425\sqrt6}{41984} & 0 & -\frac{357\sqrt{10010}}{41984} \\
  -\frac{25\sqrt{1722}}{41984} & \frac{425\sqrt6}{41984}
    & \frac{21779}{20992} & -\frac{63\sqrt{10010}}{5248}
    & -\frac{147\sqrt{15015}}{20992} \\
  0 & 0 & \frac{63\sqrt{10010}}{5248} & -\frac12
    & \frac{2221\sqrt6}{5248} \\
  -\frac{147\sqrt{58630}}{41984} & \frac{357\sqrt{10010}}{41984}
    & -\frac{147\sqrt{15015}}{20992} & -\frac{2221\sqrt6}{5248}
    & \frac{6757}{20992}
\end{pmatrix}
$}
.
\end{equation*}

\begin{figure*}[t]
\centering
% Vertex colors on the square lattice and auxiliary labels at face centers.
% All Boltzmann weights in this picture are scalar four-label weights.
% Vertex colors on the square lattice and auxiliary labels at face centers.
% All Boltzmann weights in this picture are scalar four-label weights.
% Vertex colors on the square lattice and auxiliary labels at face centers.
% All Boltzmann weights in this picture are scalar four-label weights.
\begingroup
\definecolor{pottsseam}{RGB}{207,104,24}
\definecolor{pottsline}{RGB}{24,74,184}
\begin{tikzpicture}[x=.95cm,y=.92cm,
 line cap=round,line join=round,
 spin/.style={circle,fill=black,inner sep=1.3pt},
 face/.style={circle,draw=pottsline!25,fill=white,
   line width=.45pt,inner sep=1.6pt},
 active/.style={circle,draw=pottsline,fill=blue!10,
   line width=.8pt,inner sep=2pt},
 diamond/.style={draw=pottsseam!80,line width=.6pt,
   fill=pottsseam!12},
 panel/.style={font=\small\bfseries},
 lab/.style={font=\small,inner sep=2pt},
 flab/.style={font=\scriptsize,text=pottsline,inner sep=2pt}
]
% (a) Preserve the bends and crossing pattern of the original Figure 1(a).
\node[panel] at (3,4.75) {(a) Modified weights for the defect};
\foreach \x in {0,...,6}{\draw[black!30,line width=.45pt] (\x,0)--(\x,4);}
\foreach \y in {0,...,4}{\draw[black!30,line width=.45pt] (0,\y)--(6,\y);}
% Crossed vertical edges: entry, top horizontal segment, and exit.
\foreach \x/\y in {0/1,1/1,2/3,3/3,4/3,5/0,6/0}{
 \path[diamond] (\x,\y)--({\x+.5},{\y+.5})--
    (\x,{\y+1})--({\x-.5},{\y+.5})--cycle;
 \draw[pottsseam,line width=.8pt] (\x,\y)--(\x,{\y+1});
}
% Crossed horizontal edges: the upward and downward parts of the path.
\foreach \x/\y in {1/2,1/3,4/1,4/2,4/3}{
 \path[diamond] (\x,\y)--({\x+.5},{\y+.5})--
    ({\x+1},\y)--({\x+.5},{\y-.5})--cycle;
 \draw[pottsseam,line width=.8pt] (\x,\y)--({\x+1},\y);
}
% Select an upward crossing, matching the orientation in panel (b).
\draw[pottsseam,line width=1.45pt]
 (1,2)--(1.5,2.5)--(2,2)--(1.5,1.5)--cycle;
\node[font=\scriptsize,text=pottsseam,fill=white,inner sep=.5pt]
 at (1.75,2.16) {\(e\)};
\foreach \x in {.5,1.5,2.5,3.5,4.5,5.5}{
 \foreach \y in {.5,1.5,2.5,3.5}{\node[face] at (\x,\y) {};}
}
\draw[pottsline,line width=1.25pt,rounded corners=2pt]
 (-.8,1.5)--(1.5,1.5)--(1.5,3.5)--
 (4.5,3.5)--(4.5,.5)--(6.8,.5);
\draw[pottsline,-{Stealth[length=1.8mm]},line width=1.25pt]
 (.65,1.5)--(.9,1.5);
\draw[pottsline,-{Stealth[length=1.8mm]},line width=1.25pt]
 (1.5,2.65)--(1.5,2.9);
\draw[pottsline,-{Stealth[length=1.8mm]},line width=1.25pt]
 (2.65,3.5)--(2.9,3.5);
\draw[pottsline,-{Stealth[length=1.8mm]},line width=1.25pt]
 (4.5,2.42)--(4.5,2.17);
\draw[pottsline,-{Stealth[length=1.8mm]},line width=1.25pt]
 (5.65,.5)--(5.9,.5);
\foreach \x in {0,...,6}{
 \foreach \y in {0,...,4}{\node[spin] at (\x,\y) {};}
}
\foreach \x/\y in {-.5/1.5,.5/1.5,1.5/1.5,1.5/2.5,1.5/3.5,
  2.5/3.5,3.5/3.5,4.5/3.5,4.5/2.5,4.5/1.5,4.5/.5,
  5.5/.5,6.5/.5}{
 \node[active] at (\x,\y) {};
}
%\node[flab,anchor=south] at (.5,1.64) {\(\nu_f\)};
\node[flab,anchor=west] at (1.64,2.58)
 {\(\nu_{f_{\rm out}(e)}\)};
\node[flab,anchor=west] at (1.64,1.32)
 {\(\nu_{f_{\rm in}(e)}\)};
\node[lab] at (2.35,2) {\(n_v\)};
\node[lab] at (.7,2) {\(n_{v'}\)};
\node[lab,text=pottsline,fill=white,inner sep=1pt]
 at (3.5,3.81) {\(\hat\gamma\)};

% (b) The four corners of one interaction diamond.
\begin{scope}[shift={(1.25,0)}]
\node[panel] at (9.25,4.75) {(b) The modified local weight};
\path[diamond] (7.65,2)--(9.25,3.6)--(10.85,2)--(9.25,.4)--cycle;
\draw[pottsseam,line width=1.1pt] (7.65,2)--(10.85,2);
\draw[pottsline,line width=1.25pt] (9.25,.4)--(9.25,3.6);
\draw[pottsline,-{Stealth[length=1.9mm]},line width=1.25pt]
 (9.25,1)--(9.25,1.45);
\draw[pottsline,-{Stealth[length=1.9mm]},line width=1.25pt]
 (9.25,2.55)--(9.25,3);
\node[spin] at (7.65,2) {};
\node[spin] at (10.85,2) {};
\node[active] at (9.25,.4) {};
\node[active] at (9.25,3.6) {};
\node[lab,anchor=east] at (7.48,2) {\(m=n_{v'}\)};
\node[lab,anchor=west] at (11.02,2) {\(n=n_v\)};
\node[flab,anchor=south] at (9.25,3.77)
 {\(\nu=\nu_{f_{\rm out}(e)}\)};
\node[flab,anchor=north] at (9.25,.25)
 {\(\mu=\nu_{f_{\rm in}(e)}\)};
\node[draw=pottsseam,fill=white,rounded corners=1pt,
 minimum width=9mm,minimum height=6mm,font=\small]
 at (9.25,2) {\(S_e\)};
\node[lab] at (9.25,-.72)
 {\(S_e(n,m;\nu,\mu)=(e^{K_e\PP_{nm}})_{\nu\mu}\)};
\end{scope}
\end{tikzpicture}
\endgroup

\caption{The classical Potts model with a defect inserted.
(a) Each black dot is labeled \(n_v\) and blue circles
carry active plaquette labels \(\nu_f\). Faint circles
are unused face labels that are trivially summed over. The blue line denotes part of the oriented loop \(\hat\gamma\) on the dual lattice. The weight on each edge on which $\hat\gamma$ passes carries a modified weight \(S_e\).
(b) The modified local weight $S_e$ of the defect.}
\label{fig:classical-square-lattice}
\end{figure*}
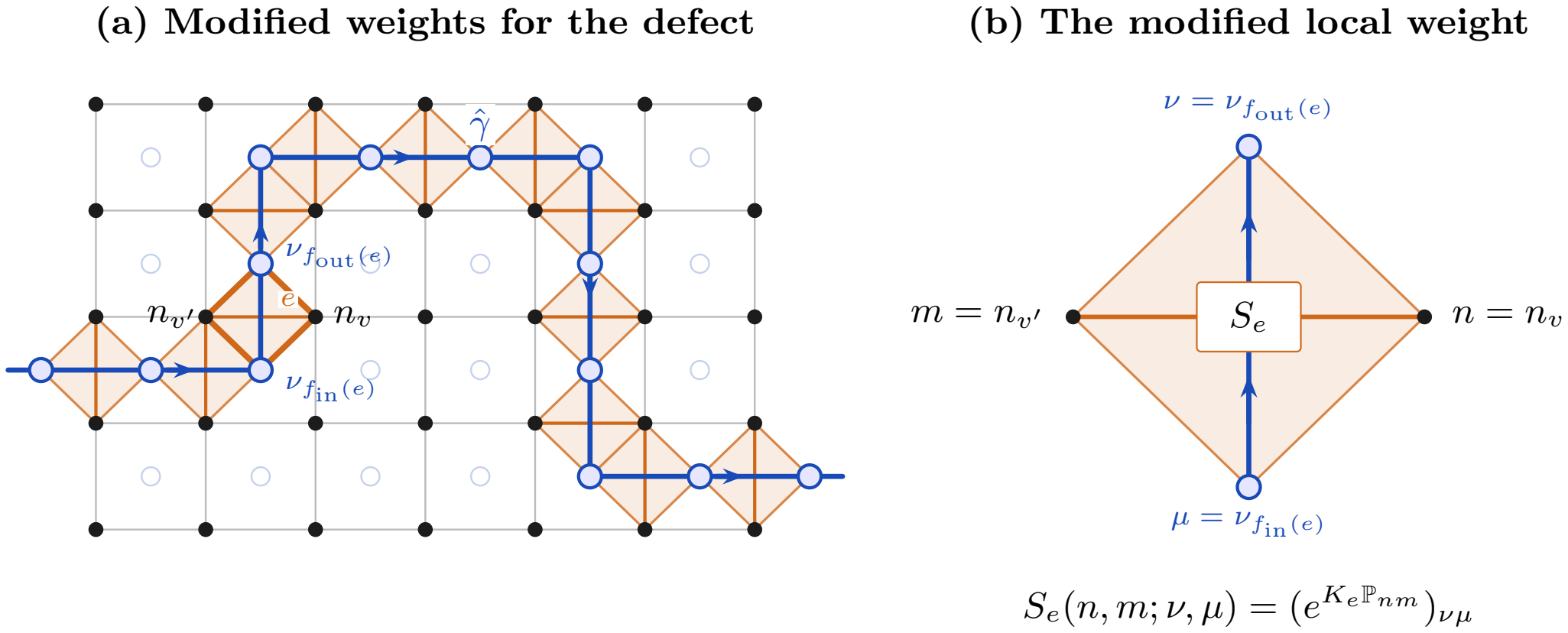

\section{Topological defects in the stat mech model}

In the main text, we argued that the non-invertible symmetry is topological by explicitly constructing the corresponding sequential circuit to move its defects. Here, we provide a complementary discussion by showing that one can also construct an analogous symmetry defect in the classical stat mech model, and show that the defect is topological.

The partition function for the classical Potts model on a two dimensional square lattice is

\begin{align}
 Z&=\sum_{\{n_v\}}\prod_{e}W_e(n_v,n_{v'})\\
 W_e(n,m) &= e^{K_e \delta_{n,m}}
\label{eq:classical-Potts-weights}
\end{align}
where $n\in\{0,\ldots,Q-1\}$ and $v,v' \in \partial e$. As in the quantum case, we may also assume that the bonds are disordered such that the $K_e$ need not be uniform.

A topological defect can be defined on a closed loop $\hat\gamma$ along the dual lattice. Usual invertible $S_Q$ symmetries correspond to modifying the weights along each edge along $\hat \gamma$ from $W_e$ to
\begin{align}
    S_e (n,m) = e^{K_e\delta_{n,g(m)}}
\end{align}
where $g(m)$ is the permutation according to the group element $g$.

To construct the non-invertible topological defects with dimension $D=\dim(V)$, we introduce degrees of freedom $\nu \in \{ 0, \ldots, D-1\}$ for every plaquette and modify the weight on each edge along $\hat \gamma$ to
\begin{align}
    S_e (n,m;\nu,\mu) = (e^{K_e\PP_{nm}})_{\nu\mu}
\end{align}

For concreteness, denote $E_{\hat \gamma}$ and $F_{\hat \gamma}$ the set of edges and faces passed by the loop $\hat\gamma$ respectively.
Since the defect is oriented, let \(f_{\rm in}(e)\) and \(f_{\rm out}(e)\) denote the incoming and outgoing plaquettes at a crossed edge, the
partition function is
\begin{equation}
 \begin{aligned}
 Z(\hat\gamma)
  =D^{|F_{\hat\gamma}|-|F|}\sum_{\{n_v\},\{\nu_f\}}&
       \left(\prod_{e\notin E_{\hat\gamma}}W_e(n_{v},n_{v'})\right)\\[-1mm]
     \times&
       \prod_{e\in E_{\hat\gamma}}
        S_e\bigl(n_v,n_{v'};
             \nu_{f_{\rm out}(e)},\nu_{f_{\rm in}(e)}\bigr).
 \end{aligned}
\label{eq:classical-defect-Z}
\end{equation}
Note that the extra factor $D^{|F_{\hat\gamma}|-|F|}$ is meant to cancel the trivial sum over faces that do not participate in the defect.

We now verify that this defect is indeed topological. Here, we verify this explicitly for the $2\leftrightarrow2$ moves.

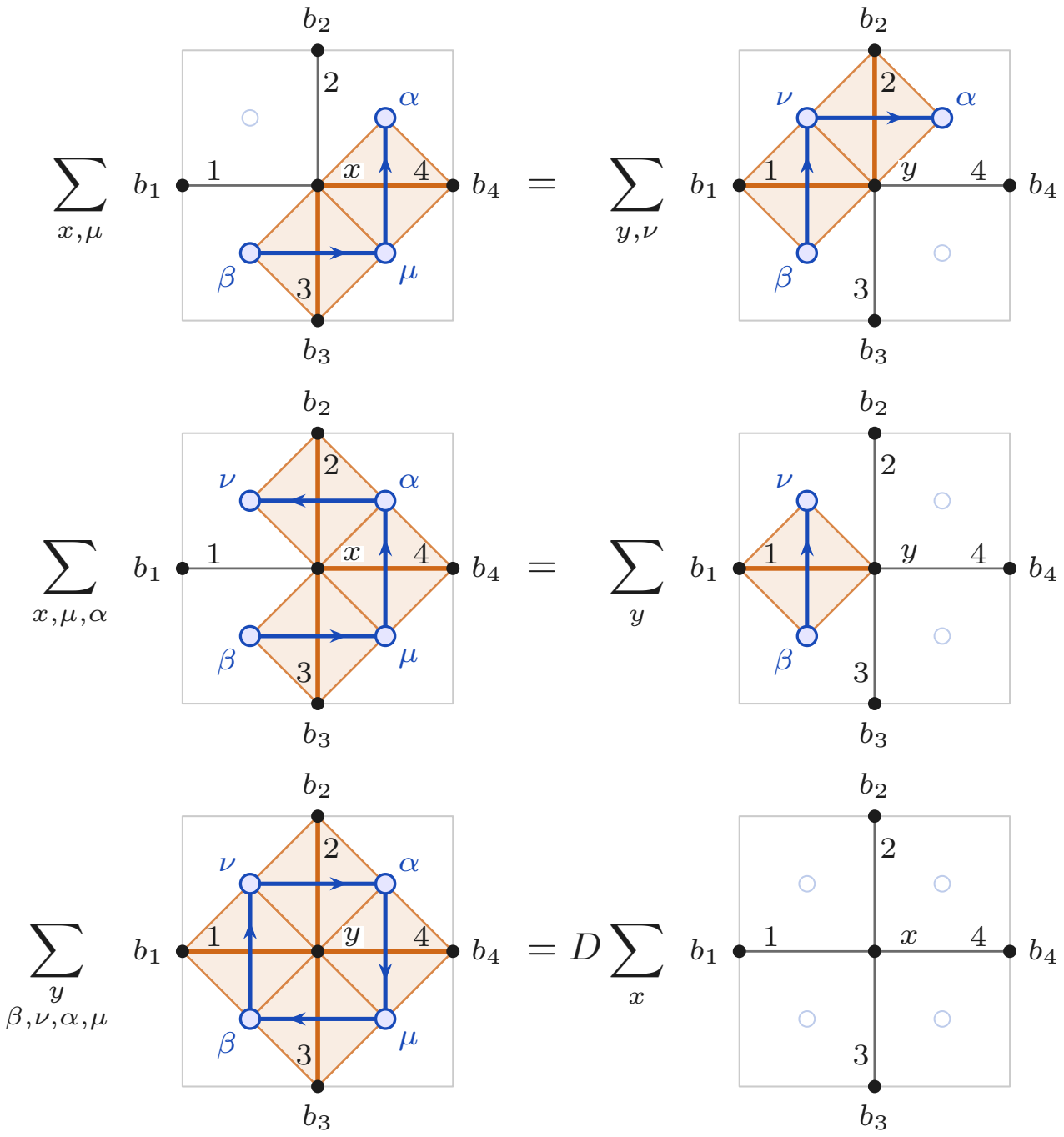
\begin{figure}[t]
\centering
\begingroup
\color{black}
\definecolor{pottsseam}{RGB}{207,104,24}
\definecolor{pottsline}{RGB}{24,74,184}
% Each crossing is specified by its physical endpoint and its two face
% labels in arrow order. The same triple draws the diamond and the arrow.
\newcommand{\pottsMovePatch}[3]{%
\begin{tikzpicture}[x=.62cm,y=.62cm,baseline=-.5ex,
  line cap=round,line join=round,font=\scriptsize,
  spin/.style={circle,fill=black,inner sep=1.1pt},
  face/.style={circle,draw=pottsline!28,fill=white,inner sep=1.3pt},
  active/.style={circle,draw=pottsline,fill=blue!10,
    line width=.65pt,inner sep=1.6pt},
  diamond/.style={draw=pottsseam!80,fill=pottsseam!12,line width=.5pt},
  flow/.style={draw=pottsline,line width=1pt,postaction={decorate},
    decoration={markings,mark=at position .72 with
      {\arrow{Stealth[length=1.45mm]}}}}]
  \coordinate (c) at (0,0);
  \coordinate (west) at (-1.8,0); \coordinate (north) at (0,1.8);
  \coordinate (south) at (0,-1.8); \coordinate (east) at (1.8,0);
  \coordinate (sw) at (-.9,-.9); \coordinate (se) at (.9,-.9);
  \coordinate (nw) at (-.9,.9);  \coordinate (ne) at (.9,.9);
  \draw[black!23,line width=.4pt] (-1.8,-1.8) rectangle (1.8,1.8);
  \draw[black!65,line width=.55pt] (west)--(east) (south)--(north);
  \def\moveEdges{#2}%
  \ifx\moveEdges\empty\else
    \foreach \bond/\src/\dst in {#2}{
      \path[diamond] (c)--(\src)--(\bond)--(\dst)--cycle;
      \draw[pottsseam,line width=1.1pt] (c)--(\bond);
    }
    \foreach \bond/\src/\dst in {#2}{\draw[flow] (\src)--(\dst);}
  \fi
  \foreach \site in {c,west,north,south,east}{\node[spin] at (\site) {};}
  \foreach \f in {sw,se,nw,ne}{\node[face] at (\f) {};}
  \def\moveFaces{#3}%
  \ifx\moveFaces\empty\else
    \foreach \f/\angle/\idx in {#3}{
      \node[active,label={[text=pottsline,inner sep=1pt]\angle:$\idx$}]
        at (\f) {};
    }
  \fi
  \node[left=1pt]  at (west)  {$b_1$}; \node[above=1pt] at (north) {$b_2$};
  \node[below=1pt] at (south) {$b_3$}; \node[right=1pt] at (east)  {$b_4$};
  \node[inner sep=.3pt,fill=white] at (.46,.19) {$#1$};
  \node[above,inner sep=1pt] at (-1.38,0) {$1$};
  \node[right,inner sep=1pt] at (0,1.38) {$2$};
  \node[left,inner sep=1pt]  at (0,-1.38) {$3$};
  \node[above,inner sep=1pt] at (1.38,0) {$4$};
\end{tikzpicture}}
\resizebox{.98\linewidth}{!}{%
$\begin{array}{@{}r@{\;}c@{\;}c@{\;}r@{\;}c@{}}
\displaystyle\sum_{x,\mu} &
\pottsMovePatch{x}{south/sw/se,east/se/ne}{sw/225/\beta,se/315/\mu,ne/45/\alpha}
&=& \displaystyle\sum_{y,\nu} &
\pottsMovePatch{y}{west/sw/nw,north/nw/ne}{sw/225/\beta,nw/135/\nu,ne/45/\alpha}
\\[1.2ex]
\displaystyle\sum_{x,\mu,\alpha} &
\pottsMovePatch{x}{south/sw/se,east/se/ne,north/ne/nw}
  {sw/225/\beta,se/315/\mu,ne/45/\alpha,nw/135/\nu}
&=& \displaystyle\sum_y &
\pottsMovePatch{y}{west/sw/nw}{sw/225/\beta,nw/135/\nu}
\\[1.2ex]
\displaystyle\sum_{\substack{y\\\beta,\nu,\alpha,\mu}} &
\pottsMovePatch{y}{west/sw/nw,north/nw/ne,east/ne/se,south/se/sw}
  {sw/225/\beta,nw/135/\nu,ne/45/\alpha,se/315/\mu}
&=& \displaystyle D\sum_x & \pottsMovePatch{x}{}{}
\end{array}$}
\endgroup
\caption{Local defect moves on the square lattice. From top to bottom:
the adjacent $2\leftrightarrow2$ slide
\eqref{eq:classical-square-slide}, the $1\leftrightarrow3$ slide
\eqref{eq:classical-13-slide}, and removal of a contractible loop
\eqref{eq:classical-04-closed-loop}. A shaded diamond carries $S_e$;
the blue arrows give the order of its virtual indices. The exterior
colors $b_i$ are fixed and each coupling stays on its numbered edge.}
\label{fig:classical-defect-move}
\end{figure}

Consider the two configurations in Fig.~\ref{fig:classical-defect-move}. We would like to prove that
\begin{align}
 &\sum_{x,\mu} W_1(x,b_1)W_2(x,b_2)\,
       S_3(b_3,x;\mu,\beta)
       S_4(b_4,x;\alpha,\mu)\notag\\
 &=
 \sum_{y,\nu}
       S_1(y,b_1;\nu,\beta)
       S_2(y,b_2;\alpha,\nu)\,
       W_3(y,b_3)W_4(y,b_4).
\label{eq:classical-square-slide}
\end{align}

Using the fact that the weights are made out of projectors, the exponents expand as
\begin{equation}
 \begin{aligned}
 W_i(n,m)&=1+v_i\delta_{nm},\\
 S_i(n,m;\nu,\mu)
 &=\bigl(e^{K_i\PP_{nm}}\bigr)_{\nu\mu}
   =\delta_{\nu\mu}
                       +v_i(\PP_{nm})_{\nu\mu},
 \end{aligned}
\label{eq:classical-proof-weight-definitions}
\end{equation}
where $v_i=e^{K_i}-1$.

We first evaluate the sum over $\mu$ on the left hand side:
\begin{align}
 &\sum_\mu S_3(b_3,x;\mu,\beta)
                   S_4(b_4,x;\alpha,\mu)\notag\\
 &=\sum_\mu
   [\delta_{\mu\beta}+v_3(\PP_{b_3x})_{\mu\beta}]
   [\delta_{\alpha\mu}+v_4(\PP_{b_4x})_{\alpha\mu}]
   \notag\\
 &=\delta_{\alpha\beta}
   +v_3(\PP_{b_3x})_{\alpha\beta}
   +v_4(\PP_{b_4x})_{\alpha\beta}
   +v_3v_4\delta_{b_3b_4}(\PP_{b_3x})_{\alpha\beta}
   \notag\\
 &=\sum_y
   [1+v_3\delta_{yb_3}+v_4\delta_{yb_4}
              +v_3v_4\delta_{yb_3}\delta_{yb_4}]
       (\PP_{yx})_{\alpha\beta}\notag\\
 &=\sum_yW_3(y,b_3)W_4(y,b_4)
                        (\PP_{yx})_{\alpha\beta}.
\label{eq:classical-22-left-pair}
\end{align}
where we used
\(\PP_{b_4x}\PP_{b_3x}
=\delta_{b_3b_4}\PP_{b_3x}\) on the third line and
\(\delta_{\alpha\beta}
=\sum_y(\PP_{yx})_{\alpha\beta}\) on the fourth line. Thus, the full left hand side evaluates to
\begin{equation}
\sum_{x,y}
W_1(x,b_1)W_2(x,b_2)
 W_3(y,b_3)W_4(y,b_4)
(\PP_{yx})_{\alpha\beta}.
\label{eq:classical-22-left-full}
\end{equation}

By symmetry of the configuration (i.e. a reflection in Fig.~\ref{fig:classical-defect-move}), the right hand side will also evaluate to the same expression, which proves \cref{eq:classical-square-slide}.

One can similarly show that the $1\leftrightarrow 3$ and $0\leftrightarrow4$ moves hold
\begin{align}
 &\sum_{x,\mu,\alpha}W_1(x,b_1)\,
       S_3(b_3,x;\mu,\beta)
       S_4(b_4,x;\alpha,\mu)
       S_2(b_2,x;\nu,\alpha)\notag\\
&=\sum_{x,y}W_1(x,b_1)W_2(y,b_2)W_3(y,b_3)W_4(y,b_4)
                       (\PP_{yx})_{\nu\beta} \notag\\ 
 &= \sum_y S_1(y,b_1;\nu,\beta)
         W_2(y,b_2)W_3(y,b_3)W_4(y,b_4).
\label{eq:classical-13-slide}
\end{align}
\begin{align}
 &\sum_{\substack{y,\beta\\\nu,\alpha,\mu}}
   S_1(y,b_1;\nu,\beta)\,S_2(y,b_2;\alpha,\nu) S_4(y,b_4;\mu,\alpha)\,S_3(y,b_3;\beta,\mu) \nonumber\\
   &=D\sum_x\prod_{i=1}^4 W_i(x,b_i).
\label{eq:classical-04-closed-loop}
\end{align}

\section{Hilbert space fragmentation from non-invertible symmetries}
We provide more details to show that HSF occurs for the 5-state Potts models. In the main text, we showed that the model admits a non-invertible symmetry given by the category of finite-dimensional unitary representations $\Rep(G)$ where $G=\ZZ_2 * \ZZ_3$. For $L=2\ell$, these give one-dimensional Krylov sectors of the form $ab^{\epsilon_1}\cdots ab^{\epsilon_\ell}$ with $\epsilon_j\in\{1,2\}$, which gives at least $2^\ell/\ell$ conjugacy classes.

We now would like to show that \emph{finite} dimensional irreps of $G$ distinguish enough of these conjugacy classes. That is, we have exponentially many linearly independent MPOs to serve as conserved quantities for HSF~\cite{MoudgalyaMotrunich2022}.

To do so, we use the fact that $G$ is conjugacy separable~\cite{Dyer1980Conjugacy}, which means that for elements $g,h \in G$ which belong to distinct conjugacy classes, there always exists a finite quotient group for which the images of $g,h$ under the projection remain distinct conjugacy classes.

Now fix a system size $L$. This fixes a finite number of possible conjugacy classes that can appear at that system size. Since $G$ is conjugacy separable, there exists a finite group $Q_L$ for which all conjugacy classes for this system size remain distinct in this quotient.  Since $Q_L$ is a finite group, the irreps of $Q_L$ can be used to distinguish all conjugacy classes of $Q_L$, and these pull back to finite dimensional irreps of $G$. Thus we are guaranteed that all conjugacy classes can be distinguished by finite dimensional irreps of $G$.

More specifically, the characters of $Q_L$ are orthogonal, which means that the MPOs formed from these characters that are pulled back to $G$ have rank at least $2^\ell/\ell$, which grows exponentially with $L$.

A similar argument holds for ${Q > 5}$, due to the fact that free products of Abelian groups are conjugacy separable. Note that interestingly, there are many distinct choices for non-invertible symmetries to choose from. For example, for $Q=6$ one has $\Rep(\ZZ_2* \ZZ_2 * \ZZ_2)$, $\Rep(\ZZ_2* \ZZ_4)$,  $\Rep(\ZZ_2* \ZZ_3)$, and $\Rep(\ZZ_3* \ZZ_3)$, all coexisting as subcategories of \Rep($\cA_6$).

\section{The \texorpdfstring{$N$}{N}-component cubic model}
\label{app:face-cubic-words}

\subsection{Hamiltonian}

The cubic model is a generalization of the Ashkin-Teller model. The original model dates back to a study of rare-earth magnets by Kim, Levy, and Uffer, in which a local moment could point in either direction along any of the three Cartesian axes~\cite{KimLevyUffer1975}. Kim and Levy generalized this six-state model to $N$ axes, called the $N$-component cubic model~\cite{KimLevy1975}, where a spin takes one of $2N$ values, labeled by the $2N$ faces of the $N$-dimensional hypercube. We call two spin states parallel/antiparallel if they are on the same/opposite face on the cube, and otherwise we say that they don't align.

We write down the corresponding one-dimensional quantum spin chain, first studied by Igl\'oi~\cite{Igloi1986Cubic} (up to reparametrization of the coupling constants).
Write the spin values as $\ket{i,s}$, where $i \in \ZZ_N$ denotes the $N$ axes, and $s \in \ZZ_2$ is orientation of the spin in that axes. Assign Pauli operators $X,Z$ acting on $s$, and $\ZZ_N$ shift and clock operators $\cX\ket{i}=\ket{i+1}$ cyclically and $\cZ\ket{i}=\omega^{i}\ket{i}$, with $\omega=e^{2\pi\ii/N}$. For $N\geq2$ the Hamiltonian is
\begin{align}
 &\sH_{\rm cub}=-\sum_j\Big[
 \lambda_j^{(1)}(\one+X_j)\sum_{r=1}^{N-1}\cX_j^r
 +\lambda_j^{(2)}X_j \\
& +\frac{1}{2N}((\kappa_j^{(0)}+ \kappa_j^{(2)})+(\kappa_j^{(0)}- \kappa_j^{(2)})Z_jZ_{j+1})\sum_{r=0}^{N-1}(\cZ_j^\dagger\cZ_{j+1})^r\Big], \nonumber
 \label{eq:face-clock-H}
\end{align}

This is the Hamiltonian obtained from the general construction \eqref{eq:graph-distance} in the End Matter using the complement of the graph $NK_2$ (it has graph distance ${D=2}$). In particular,
\begin{align}
\begin{aligned}
      A_j^{(1)}&=(\one+X_j)\sum_{r=1}^{N-1}\cX_j^r,\\
      A_j^{(2)}&=X_j,\\
     \mathsf{\Pi}^{(0)}&=\frac{1}{2N}\sum_{r=0}^{N-1}(\cZ_j^\dagger\cZ_{j+1})^r(\one+Z_j Z_{j+1}),\\
      \mathsf{\Pi}^{(1)}&=\one-\frac{1}{N}\sum_{r=0}^{N-1}(\cZ_j^\dagger\cZ_{j+1})^r,\\
 \mathsf{\Pi}^{(2)}&=\frac{1}{2N}\sum_{r=0}^{N-1}(\cZ_j^\dagger\cZ_{j+1})^r(\one-Z_j Z_{j+1}).   
\end{aligned}
\end{align}
Note that since $D=2$, $\mathsf{\Pi}^{(0)}+ \mathsf{\Pi}^{(1)} +\mathsf{\Pi}^{(2)}= \one$, so we have set $\kappa_j^{(1)}=0$ without loss of generality.

The $\lambda_j^{(1)}$ term permutes spins between different axes, while the  $\lambda_j^{(2)}$ term flips between parallel/antiparallel spins. Note that the first term does not flip between parallel/antiparallel spins since the sum starts from $r=1$. 
The nearest-neighbor interaction terms assign parallel and antiparallel spins with energies $-\kappa^{(0)}_j$, $-\kappa^{(2)}_j$, and otherwise zero if they don't align. The ${Q=2N}$-state Potts model is obtained in the limit $\lambda_j^{(1)}=\lambda_j^{(2)}$ and $\kappa^{(2)}_j=0$.

\subsection{Symmetries and HSF}

Flipping each axis independently gives $N$ independent $\ZZ_2$ symmetries, and  permuting the $N$ axes into each other gives an $S_N$ symmetry. The total invertible symmetry is therefore the hyperoctahedral group $H_N=(\ZZ_2)^N\rtimes S_N$. Its quantum counterpart is $H_N^+=\Qut(NK_2)$~\cite{BanicaBichonCollins2007Hyperoctahedral}.
The corresponding magic unitaries that result in symmetry operators that commute with the Hamiltonian are restricted to the following block form
\begin{equation}
 \PP=\begin{pmatrix}
 B_{0,0}&\cdots&B_{0,N-1}\\
 \vdots&\ddots&\vdots\\
 B_{N-1,0}&\cdots&B_{N-1,N-1}
 \end{pmatrix}, \quad
 B_{i,k}=\begin{pmatrix}P_{ik}&Q_{ik}\\Q_{ik}&P_{ik}\end{pmatrix}.
 \label{eq:face-full-magic}
\end{equation}

To demonstrate HSF, it suffices to consider a subclass of unitaries that is block diagonal of the form $\bigoplus_{i=0}^{N-1} \left(\begin{smallmatrix}P_{ii} &\one -P_{ii}\\\one -P_{ii}&P_{ii} \end{smallmatrix}\right)$. This generates a $\Rep(\ZZ_2^{* N})$ symmetry. By a similar argument to the Potts model, this free product gives an exponential number of conserved quantities for $N \ge 3$.

After performing the Fourier transform $\sF = \sF_2^{\oplus N}$, and renaming the states as $\ket{e_i} = \ket{i,0}$ and $\ket{a_i} = \ket{i,1}$, the Hamiltonian can be expressed as a group word model of the form
\begin{align}
\begin{aligned}
 &\sF \sH_{\rm cub}\sF ^\dagger =
 -\sum_j\Big[2\lambda_j^{(1)}
       \sum_{i\ne i'}\ketbra{e_i}{e_{i'}} \\
      & +\lambda_j^{(2)}\sum_i
       \big(\ketbra{e_i}{e_i}-\ketbra{a_i}{a_i}\big)\Big]_j \\
 &-\sum_{j,i}\Big[\frac{\kappa_j^{(0)}+\kappa_j^{(2)}}2
       P_i\otimes P_i +\frac{\kappa_j^{(0)}-\kappa_j^{(2)}}2
       \big(T_i+T_i^\dagger\big)\Big]_{j,j+1},
 \label{eq:face-word-H}
 \end{aligned}
\end{align}
where $P_i=\ketbra{e_i}{e_i}+\ketbra{a_i}{a_i}$ is the projector onto the axis $i$ and $T_i=\ketbra{a_i a_i}{e_i e_i}+\ketbra{a_i e_i}{e_i a_i}$.

We remark that similar group-word models based on $\ZZ_2^{*N}=\langle a_i\mid a_i^2=1\rangle$, where $i=0,\ldots,N-1$, have been discussed in the
literature. These include the conventional pair-flip model~\cite{caha2018pair,GlassyWords2024,
Khudorozhkov2025GroupValuedLoops}, with an alphabet $\mathbb A=\{a_i\}$ of $N$ letters, and a variant with an enlarged alphabet $\mathbb A=\{e,a_i\}$ of $N+1$ letters, including the identity element $e$ of the group~\cite{Stahl25}. The cubic model above has an alphabet $\mathbb A=\{e_i,a_i\}$ of $2N$ letters, where the identity element is represented
by $N$ distinct letters $e_i$.

Interestingly, \Rf{Khudorozhkov2025GroupValuedLoops} constructed a matrix-valued conserved quantity from a finite-dimensional representation of the group, but remarked that it is ``generically not locality preserving and cannot be interpreted as a global symmetry operator.'' Taking the trace over the virtual space, however, yields precisely the character MPO considered here. Our construction thus provides an interpretation of these conserved quantities in terms of a continuous non-invertible $\Rep(\ZZ_2^{*N})$ symmetry.

\end{document}